\documentclass[
aps, 
pra, 
reprint,
amsmath,
superscriptaddress,
amssymb,
nofootinbib,
twocolumn
]{revtex4-2}
\usepackage[final]{graphicx}
\usepackage[english]{babel}
\usepackage{mathtools}
\usepackage{physics}
\usepackage[caption=false]{subfig}
\usepackage{xcolor}
\usepackage{bm}
\usepackage[
colorlinks=true,
citecolor=personal_rose,
linkcolor=personal_blue,
urlcolor=blue
]{hyperref}

\allowdisplaybreaks
\definecolor{personal_blue}{RGB}{76, 144, 192}
\definecolor{personal_rose}{RGB}{224, 22, 102}

\makeatletter
\renewcommand*{\fnum@figure}{{\normalfont\bfseries \figurename~\thefigure}}
\renewcommand*{\@caption@fignum@sep}{\textbf{: }}
\makeatother

\makeatletter
\newsavebox{\@brx}
\newcommand{\llangle}[1][]{\savebox{\@brx}{\(\m@th{#1\langle}\)}%
  \mathopen{\copy\@brx\kern-0.5\wd\@brx\usebox{\@brx}}}
\newcommand{\rrangle}[1][]{\savebox{\@brx}{\(\m@th{#1\rangle}\)}%
  \mathclose{\copy\@brx\kern-0.5\wd\@brx\usebox{\@brx}}}
\makeatother

\newcommand\dbra[1]{\llangle{#1}\rvert}
\newcommand\dket[1]{\lvert{#1}\rrangle}
\newcommand\dbraket[2]{\llangle{#1}\rvert{#2}\rrangle}
\newcommand\dmel[3]{\llangle{#1}\rvert{#2}\rvert{#3}\rrangle}

\newcommand{\Op}{O}
\newcommand{\shortbar}[3]{\mkern#1mu\overline{\mkern-#1mu#3\mkern-#2mu}\mkern#2mu}
\newcommand{\Sbar}{\shortbar{3}{1}{S}}
\newcommand{\Mbar}{\shortbar{2.5}{1.5}{M}}



\begin{document}

\title{Non-ergodic operator dynamics in fully-connected quantum spin models}

\author{Nicolas De Ro}
\email{nicolas.dero@unige.ch}
\affiliation{%
Department of Theoretical Physics, University of Geneva, 24 Quai Ernest-Ansermet, 1211 Genève 4, Switzerland
}%

\author{Lorenzo Piroli}
\affiliation{%
Dipartimento di Fisica e Astronomia, Università di Bologna and INFN, Sezione di Bologna, via Irnerio 46, I-40126 Bologna, Italy
}%

\author{Alessio Lerose}
\affiliation{%
Institute for Theoretical Physics, KU Leuven, Celestijnenlaan 200D, 3001 Leuven, Belgium
}%

\begin{abstract}
The time evolution of quantum operators in the Heisenberg picture has been intensively investigated in recent years across quantum many-body physics: a rapid growth of operator complexity in time can be taken as a fundamental characterization of quantum many-body chaos and information scrambling. In this work, we address the complementary question of \textit{ergodicity} of long-time operator dynamics. We study this question in spin models with full permutation symmetry, exemplified by the periodically kicked fully-connected quantum Ising model. Conventional state (Schrödinger-picture) dynamics exhibits integrability-chaos  crossovers of classical Kolmogorov--Arnold--Moser (KAM) origin across the ``deep Hilbert space'' sectors with strongly broken permutation symmetry. By mapping operator evolution to an effective problem of a few interacting bosons, we perform a detailed analysis of the full counting statistics of the operator support size (\textit{Pauli weight}) for large systems and long times. We analytically identify a universal maximum-entropy component of the long-time  distributions as well as non-universal structures arising from ergodicity breaking across the deep Hilbert space. By analyzing the quantum Ruelle--Pollicott resonance spectrum, we relate these structures to an approximately conserved operator with finite average support in KAM regimes.
\end{abstract}

\maketitle

\section{\label{section1}Introduction}

While the study of quantum chaos has a long history~\cite{casati1980connection,bohigas1984characterization,berry1985semiclassical}, the past decade has witnessed renewed interest due to newly discovered connections with several areas of quantum many-body physics~\cite{polkovnikov2011colloquium, d2016quantum,bertini2018exact, bertini2021finite,parker2019universal,fisher2023random}. In particular, motivated by connections with the black-hole information paradox, an active field of research has focused on the implications of quantum chaos for quantum information scrambling~\cite{hayden2007black,sekino2008fast}. 
This phenomenon consists in the spreading of initially localized information over all of the system's degrees of freedom and it can be quantified through the growth of the support of local observables in the Heisenberg picture of time evolution~\cite{shenker_multiple_2014,shenker_black_2014,shenker_stringy_2015,roberts_localized_2015,maldacena2016bound,hosur_chaos_2016,roberts_operator_2018,nahum2018operator,vonKeyserlingk2018operator,rakovszky2018diffusive}.

Operator spreading can be quantitatively characterized by different metrics, including the so-called out-of-time-ordered correlators (OTOCs)~\cite{larkin1969quasiclassical, shenker_black_2014,shenker_multiple_2014,Kitaev_talk,swingle2016measuring, pappalardi2018scrambling}. In the context of high-energy physics, OTOCs are typically considered for systems with random all-to-all interactions, a prominent example being the Sachdev--Ye--Kitaev (SYK) model~\cite{sachdev1993gapless,Kitaev_talk,maldacena2016remarks}. Such systems represent the paradigm of ``fast scramblers'', defined by a complete delocalization of quantum information  over time scales growing only logarithmically with the number of degrees of freedom, a property conjectured to characterize black holes~\cite{sekino2008fast}.

OTOCs and more general scrambling quantifiers can be studied for arbitrary quantum many-body systems. Their qualitative features depend on spatial and dynamical properties, such as dimensionality, interaction range, and the integrability of the Hamiltonian, which also affect the relation between scrambling and chaos~\cite{xu2020does}. For systems with infinite-range interactions, in particular, very different features are expected in the presence of homogeneous, rather than random, couplings. In this case, the Hamiltonian is invariant under the full permutation group of local degrees of freedom, providing a straightforward semiclassical description~\cite{Sciolla_Biroli,defenu2023out,yin2021quantum, DeRo}. While, in general, one does not expect the system to be a conventional fast scrambler~\cite{yin2020bound,Lerose_Pappalardi,xu2020does}, it has been recently pointed out by Qi et al. that the early-time growth of operators can be super-exponentially fast even in the absence of classical chaos~\cite{qi2023surprises}. 
In this work, we take advantage of the relative structural simplicity of this class of quantum many-body systems to further study the complementary question of the long-time statistical properties of operator dynamics. In this context, a natural question is to what extent operator dynamics can explore the available operator space, and what restrictions, if any, it inherits from dynamical constraints such as conservation laws.

Our motivation is twofold. On the one hand, a number of atomic, molecular, and optical quantum-simulation platforms provide native realizations of homogeneous long-range interacting quantum systems~\cite{baumann2010dicke,britton2012engineered,blatt2012quantum,yan2013observation,richerme2014non,barredo2018synthetic,garttner2017measuring,li2023improving,Mivehvar02012021}. From this perspective, the study of uniform couplings is more natural than the random all-to-all interactions found in, e.g.,  the SYK model and its variants. On the other hand, we investigate how the features of operator dynamics are related to the conventional description of quantum chaos and its classical limit in these models. Indeed, the permutation-invariant limit provides a natural semiclassical framework for the conventional (Schr\"{o}dinger-picture) time evolution of quantum $N$-body states in terms of a few collective bosonic degrees of freedom and an effective Planck constant $\hbar_{\rm eff}=\hbar/N$~\cite{Sciolla_Biroli,sieberer2019digital,defenu2023out}. In this framework, the integrability or ergodicity of the quantum dynamics is largely interpreted in terms of the corresponding classical dynamics~\cite{casati1980connection,bohigas1984characterization,berry1985semiclassical}. How do these deep relations between classical and quantum state dynamics inform the long-time evolution of local quantum operators and their OTOCs?

To answer these questions, we study operator dynamics in general quantum spin-$1/2$ systems with uniform all-to-all interactions. Working within a super-operator formalism, where operators are mapped onto states whose dynamics are determined by a super-Hamiltonian, we describe an exact procedure, relying on permutation invariance, to express the super-Hamiltonians in terms of collective bosonic modes. We exploit this representation to perform exact large-$N$ numerical calculations in explicit cases, including the integrable Lipkin--Meshkov--Glick (LMG) model~\cite{lipkin1965validity, LMG_2, LMG_3} and its non-integrable kicked version. In this way, we obtain two main results. First, by analyzing the full counting statistics of the operator support size (or \textit{Pauli weight}) for large systems and long times, we identify a universal component of the distribution, independent of the underlying integrability of the model, for which we provide an analytical prediction based on a suitable refined ergodic hypothesis. This universal component coexists, in general, with additional non-universal structures localized at small support. Second, by studying the so-called quantum Ruelle--Pollicott resonance spectrum~\cite{Ruelle,Pollicott,manderfeld2001classical,prosen2004ruelle,znidaric2024momentum},  we provide  evidence for an approximately conserved operator with finite average support in the weak-integrability-breaking regime, which we relate to the non-ergodic structures.

It is important to compare our results with the recent related literature. In Ref.~\cite{qi2023surprises}, Qi et al. provide analytical predictions and numerical results for the transient growth of OTOCs and the so-called Krylov complexity in all-to-all permutationally invariant models, including the LMG model. While in this paper we confirm and extend the findings for the transient OTOC growth of Qi et al., the focus of our work is on how the features of the operator dynamics relate to structural dynamical properties such as integrability and ergodicity. This objective naturally leads us to study the long-time limit of operator dynamics. Furthermore, while sums of OTOCs coincide with the averaged operator size~\cite{qi2023surprises}, in this paper, we crucially consider the dynamics of the full probability distribution of the operator size, which contains information on all the higher moments~\cite{xu2025dynamics}. Long-time properties of operator distributions have also been investigated in Ref.~\cite{omanakuttan2023scrambling}, where, however, the analysis of collective spin models was restricted to the maximal-spin sector, effectively reducing the many-body system to a single particle.

The rest of the work is organized as follows. We begin in Sec.~\ref{sec:formalism} by introducing the technical tools and the models that we study. In Sec.~\ref{sec:spectrum_superhamiltonian}, we discuss the diagonalization of the super-Hamiltonians of permutation-invariant models. The heart of this paper is Sec.~\ref{sec:operator_spreading}, devoted to the study of operator spreading dynamics, where we present our results for the OTOCs and the full probability distribution of the operator size at short and long times. Lastly, in Sec.~\ref{sec:outlook}, we present our conclusions. Several technical derivations and complementary results are consigned to the appendices.

\section{Model and formalism}
\label{sec:formalism}

In this Section, we introduce the family of models we consider and our  approach to analyzing their operator dynamics. After briefly reviewing the general super-operator formalism in  Sec.~\ref{sec:math_preliminaries}, we introduce in Sec.~\ref{section2B} the class of permutation-invariant spin Hamiltonians and the paradigmatic fully-connected Ising model considered throughout this work. Then, in Sec.~\ref{sec:permutation_invariant_subspace}, we introduce a \textit{super-boson} formalism to study operator dynamics, which can be viewed as an extension to operator dynamics of the Sciolla--Biroli description of state dynamics~\cite{Sciolla_Biroli}. Leveraging this formalism, we map operator dynamics in a system of $N$ all-to-all interacting quantum spin-$1/2$ particles to the dynamics of four non-linear quantum oscillators with a (conserved) number $N$ of excitation quanta, which can be efficiently analyzed numerically and, furthermore, has an effective Planck constant suppressed with $N$, facilitating the analysis of the thermodynamic limit. 

We note that the recent Ref.~\cite{qi2023surprises} introduced a related semiclassical representation of operator dynamics in fully-connected spin models. In this work, however, we will not explicitly rely on semiclassical calculations.

\subsection{\label{sec:math_preliminaries}
Vectorization and super-operator formalism}

Let us start by briefly recalling the basic vectorization and super-operator formalism (see, e.g., Ref.~\cite{QM_Liouville_space}).

For an $n$-dimensional Hilbert space $\mathcal{H}$, linear operators span an $n^2$-dimensional vector space denoted $\mathrm{End}(\mathcal{H})$. We use a double-braket notation to represent vectors in this operator Hilbert space (``vectorized operators''), and write their inner product as
\begin{align}
\label{sec2:inner_product}
    & \dbraket{A}{B}=\frac{1}{n}{\rm Tr} \left(A^\dagger B \right) .
\end{align}

In this work we focus on spin-$1/2$ particles, whose Hilbert space is two-dimensional, $\mathcal{H}\cong \mathbb{C}^2$. An orthonormal operator basis is given by the Pauli operators $\left\{\dket{\sigma^0},\,\dket{\sigma^1},\,\dket{\sigma^2},\,\dket{\sigma^3} \right\}$, where $\sigma^0=\openone_2$. The Hilbert space associated with $N$ spin-$1/2$ particles is $\mathcal{H}^N=\bigotimes_{i=1}^N \mathcal{H}_i$ with $\mathcal{H}_i\cong\mathbb{C}^2$. An orthonormal basis in $\mathrm{End}(\mathcal{H}^N)$ is given by the so-called \textit{Pauli strings},  
\begin{equation}\label{sec2:op_space_basis}
    \Big\{\dket{\bm{\alpha}}=\dket{\alpha_1,\dots,\alpha_N}=\dket{\otimes_{i=1}^N \sigma_i^{\alpha_i}}\Big\},
\end{equation}
where $\bm{\alpha}$ is a shorthand for the string $(\alpha_1,\dots,\alpha_N)$ and $\alpha_i=0,\dots,3$. 
Any operator $O \in \mathrm{End}(\mathcal{H}^N)$ can be uniquely decomposed as $\dket{O}=O_{\bm{\alpha}} \dket{\bm{\alpha}}$ (summation of repeated indices understood) with complex coefficients $O_{\bm{\alpha}}\equiv O_{\alpha_1\cdots\alpha_N}={\rm Tr} \left(\sigma_1^{\alpha_1}\cdots\sigma_N^{\alpha_N}O\right)/2^N$. We will occasionally refer to the inner product in Eq.~\eqref{sec2:inner_product} as the ``infinite-temperature'' ensemble average, since it can be written as $\dbraket{A}{B}=\Tr \left(\rho A^\dagger B\right)$ where $\rho=\openone/2^N$ is the infinite-temperature density matrix of the $N$-spin system.

In the Heisenberg picture, operators evolve in time as 
\begin{equation}\label{sec2:Heisenberg_evolution}
    \dket{O_t}=\dket{U(t)^\dagger O U(t)}\, ,
\end{equation}
where $U(t)$ is the unitary time-evolution operator that satisfies the Schrödinger equation $\imath \partial_t U(t)=H(t) U(t)$
(throughout this paper we will choose units such that $\hbar=1$). For time-independent Hamiltonian operators $H$, one has $U(t)=e^{-\imath H t}$.

Linear operators acting on the operator Hilbert space are called super-operators; in this work we will denote  super-operators by a hat.
The \textit{Liouvillian} super-operator $\hat{L}_{H}$ associated with the Hamiltonian $H$,
\begin{align}\label{sec2:evolution_super_operator}
  \hat{L}_H\dket{O}=\imath \dket{\left[H, O\right]}\, ,
\end{align}
generates operator  time evolution,
\begin{equation}\label{sec2:evolution_equation}
    \partial_t \dket{ O_t}=\hat{L}_{H(t)}\dket{ O_t}\, ,
\end{equation}
where we have allowed for explicit time-dependence of~$H$.
It is  convenient to introduce a Hermitian \textit{super-Hamiltonian} $\hat{H}(t)\equiv \imath \hat{L}_H(t)$, such that the above equation takes the form of a Schrödinger equation in operator Hilbert space,
\begin{equation}
\label{eq_superH}
    \partial_t \dket{ O_t}=-\imath  \hat{H}(t)\dket{ O_t}\, .
\end{equation}

\subsection{\label{section2B}Permutation-invariant models}

We consider quantum spin-$1/2$ systems with uniform
all-to-all multi-spin interactions. A general model in this class is described by a Hamiltonian of the form
\begin{equation}\label{sec2:H_general_all}
    H=-\sum_{p=1}^K\;\sum_{a_1,\dots,a_p=1,2,3}J_{a_1\cdots a_p}\sum_{i_1, \dots, i_p=1}^N \sigma_{i_1}^{a_1}\cdots \sigma_{i_p}^{a_p} \, ,
\end{equation}
where the integer $p$ is the number of spins involved in individual interaction terms (interaction \textit{rank}),  and $J_{a_1\cdots a_p}$ are uniform $p$-spin coupling constants, fully symmetric under permutations of the set $a_1,\dots,a_p$.\footnote{Symmetry of the real tensor $J_{a_1\cdots a_p}$ under permutations of its indices ensures, in particular, Hermiticity of $H$.} The maximum rank $K$ is typically finite ($N$-independent) in physical models. Note that using the Pauli-matrix identity $\sigma^a_i \sigma^b_i = \delta^{ab}+ \imath  \varepsilon^{abc} \sigma^c_i$, we can always redefine $H$ with same-site interactions excluded, up to modifying lower-rank couplings.  

Hamiltonians of the form in Eq.~\eqref{sec2:H_general_all} can be written in terms of the collective spin of the system $S^a=\sum_{i=1}^N s_i^a$, with $s_i^a=\sigma^a_i/2$, $a=1,2,3$, as
\begin{equation}\label{sec2:H_general_all_collective}
        H=-\sum_{p= 1}^K\; 2^p\sum_{a_1,\dots,a_p=1,2,3}J_{a_1\cdots a_p} \, S^{a_1}\cdots S^{a_p} \, .
\end{equation}
Since the operators $S^{1,2,3}$ obey {the $\mathfrak{su}(2)$} Lie algebra, $[S^a,S^b]=\imath \varepsilon^{a b c} S^c$,
the Hamiltonians in Eq.~\eqref{sec2:H_general_all_collective} commute with the Casimir operator $\bm{S}^2=\sum_{a=1}^3\left(S^a\right)^2$, and their eigenstates can be labeled by the quantum number $S=N/2,N/2-1,\dots, \left(N \,\text{mod}\,2 \right)/2$ associated with the eigenvalues $S(S+1)$ of $\bm{S}^2$. The Hilbert space fragments into irreducible-representation subspaces of the global $\mathrm{SU}(2)$ symmetry, invariant under the action of collective spin operators $S^{a}$ and hence of time evolution governed by~$H$. Within each of these $(2S+1)$-dimensional invariant sectors, Eq.~\eqref{sec2:H_general_all_collective} acts as the Hamiltonian of a \textit{single} quantum spin of length $S$. (See Sec.~\ref{subsec_eigenoperators} for  spectral consequences.)    

For definiteness, in this paper we will focus on a paradigmatic model, the fully-connected quantum Ising model (also known as the LMG model~\cite{lipkin1965validity, LMG_2, LMG_3}), defined by the Hamiltonian
\begin{equation}\label{sec2:LMG_model}
    H=-\bar J \sum_{i,j=1}^N \sigma_i^1 \sigma_j^1-h\sum_{i=1}^N \sigma_i^3\, .
\end{equation}
In the notation of Eq.~\eqref{sec2:H_general_all}, $H$ has non-vanishing coupling constants $J_3=h$ (transverse magnetic field) and $J_{11}=\bar J$ (spin-spin Ising-type coupling). In terms of the collective spins, 
\begin{equation}\label{eq:LMG_collective}
    H= -4\bar J \left(S^1\right)^2-2h S^3\,.
\end{equation}
We note that this model is exactly solvable via Bethe ansatz \cite{LMGIntegrable1, LMGIntegrable2} for every finite $N$; however, this exact solution is not practically useful for the purpose of this work. Analogous higher-rank models can be similarly analyzed~\cite{munoz2021nonlinear}.

Let us denote by $d^N_S=(2S+1) m^N_S$ the total dimension of the spin-$S$ sector, where
\begin{equation}
\label{eq:towerdegeneracy}
m^N_{S} =  \binom{N}{\frac N 2 - S} - \binom{N}{\frac N 2 - S-1}\, ,
\end{equation}
is the number of identical copies of the spin-$S$ representation of $\mathrm{SU}(2)$ contained in  the sector with quantum number~$S$, see Appendix~\ref{app:deep_hilbert_space}. The quantity $p_N(S) = 2^{-N}d^N_S$ can be interpreted as the probability to find a spin-$S$ state in a system of $N$ spins at infinite temperature. As shown in Appendix~\ref{app:deep_hilbert_space}, this probability distribution is centered around the value 
\begin{equation}
S^*(N)=\sqrt{\frac{2N}{\pi}} \, ,
\end{equation} 
with a width also of order $\sqrt{N}$. Accordingly, for large $N$, infinite-temperature averages are dominated by the spin sectors with $S\propto \sqrt{N}$.
(Note that, in contrast, the ground state of these models is generally in the maximum-spin sector $S=N/2$, which is then the relevant one for conventional quantum quenches~\cite{defenu2023out}; typical finite-temperature states also generally have $S\propto N$.) Following Ref.~\cite{qi2023surprises}, we will refer to the sectors with $S\approx S^*(N)$ as the \textit{deep Hilbert space} (DHS). 

In the spin-$S$ subspace, the two terms in $H$ of Eq.~\eqref{eq:LMG_collective} have order of magnitude $\bar J S^2 $ and $h S$, respectively. For the purpose of studying operator-growth dynamics, then, it is convenient to rescale parameters in such a way that the two terms are comparable and in competition in the DHS, i.e., $\bar J  S^*(N) \sim h$. We thus keep $h$ finite and set
\begin{equation}
\label{eq:rescalingJ}
    \bar J \longrightarrow J_N \equiv \frac   J {\sqrt{N}} \, ,
\end{equation}
and from now on, we will interpret the model in Eqs.~\eqref{sec2:LMG_model} and~\eqref{eq:LMG_collective} with this rescaled coupling strength~$J_N$.\footnote{Note that with this choice, the thermodynamic and dynamical behavior of the LMG model is well posed at infinite temperature, which is the relevant one in this work, but not at finite temperatures, where the conventional Kac rescaling $\bar J \longrightarrow J/N$ would be required~\cite{defenu2023out}.}

With this rescaled coupling, the Hamiltonian in Eq.~\eqref{eq:LMG_collective} takes the form $H = \sqrt{N} \mathcal{H}_{\mathrm{cl}}( \bm{S}/\sqrt{N} )$, where $\mathcal{H}_{\mathrm{cl}}(x,y,z)=-4Jx^2-2hz$ is an $N$-independent polynomial function of its argument, and, crucially, the rescaled collective spin $\bm{\widetilde{S}}\equiv \bm{S}/\sqrt{N}$ has finite length $|\bm{\widetilde{S}}|$ as $N\to\infty$, with probability $1$ in the infinite-temperature ensemble. Since the rescaled spin variables  satisfy $[\widetilde{S}^a,\widetilde{S}^b]=\imath \hbar_{\rm eff}\, \varepsilon^{a b c} \widetilde{S}^c$ and the time-evolution operator satisfies $e^{-\imath H t} = e^{- \imath  \mathcal{H}_{\mathrm{cl}} t / \hbar_{\rm eff}}$, with a suppressed effective Planck constant $\hbar_{\rm eff}=1/\sqrt{N}$ replacing the original one $\hbar=1$ everywhere, we conclude that the system's DHS dynamics is equivalent to that of a single \textit{semiclassical} spin for large $N$. Note that for any nonzero values of $h$ and $J$, these limiting classical trajectories vary with the considered spin sector $S$, always approaching a simple paramagnetic linear precession for small $S =\mathcal{O}(N^0)$ and a simple ferromagnetic non-linear precession (or ``one-axis twisting'' dynamics) for large $S=\mathcal{O}(N^1)$.

For all $|\bm{\widetilde{S}}|$, the classical limit is trivially integrable due to energy conservation. Thus, phase spaces (i.e., the spheres of radii $|\bm{\widetilde{S}}|$) are foliated with regular trajectories topologically equivalent to tori, with the possible exception of saddle points of $\mathcal{H}_{\mathrm{cl}}$, i.e., unstable equilibrium points where open-ended classical trajectories called  \textit{separatrices} terminate or depart. In the fully-connected Ising model we consider, a saddle point occurs at the north or south pole $\bm{\widetilde{S}} = (0,0,\pm|\widetilde{S}|)$ in spin sectors with   $ |\bm{\widetilde{S}}| > |h/(4J)|$.

In order to investigate the effects of the onset of chaos on operator dynamics, we will consider the periodically kicked version of Hamiltonian dynamics in Eq.~\eqref{eq:LMG_collective}, defined by the time-dependent Hamiltonian
\begin{equation}\label{secII:LMG_kicked}
    H(t) =  - 4 J_N \tau \sum_{n=-\infty}^\infty \delta(t - n \tau) \left(S^1\right)^2 -2h S^3 \,,
\end{equation}
where $\tau$ is the driving period. The dynamics are thus determined by the dimensionless parameters $J\tau$ and $h\tau$.
In each sector with fixed spin length $S$, the dynamics maps to the so-called quantum kicked top model, a well-studied testbed of (single-body) quantum chaos theory~\cite{HaakeBook}. 

Dynamical features are encoded in the time-evolution operator over one period,
\begin{equation}
\label{eq:kickedsuperH}
    F = e^{2 \imath h \tau S^3} e^{4\imath J_N \tau \left(S^1\right)^2} \,,
\end{equation}
known as the \textit{Floquet operator}, which generates stroboscopic time evolution at integer multiples of $\tau$. The static-Hamiltonian dynamics is recovered in the high-frequency driving or Trotter limit $\tau\to0$, where, asymptotically, $F \sim e^{-\imath \tau H}$~\cite{Kuwahara2016,sieberer2019digital,heyl2019quantum,chinni2022trotterz}. 
For large $N$, dynamics governed by $H(t)$ approach a semiclassical limit in spin sectors with fixed $|\bm{\widetilde{S}}|$, described by classical stroboscopic maps derived in Appendix~\ref{app:state_stroboscopic_dynamics}.

\begin{figure*}
    \centering
    \subfloat[\label{fig:classical_KAM} KAM regime ($J\tau = 0.1$)]{\includegraphics[scale=0.36]{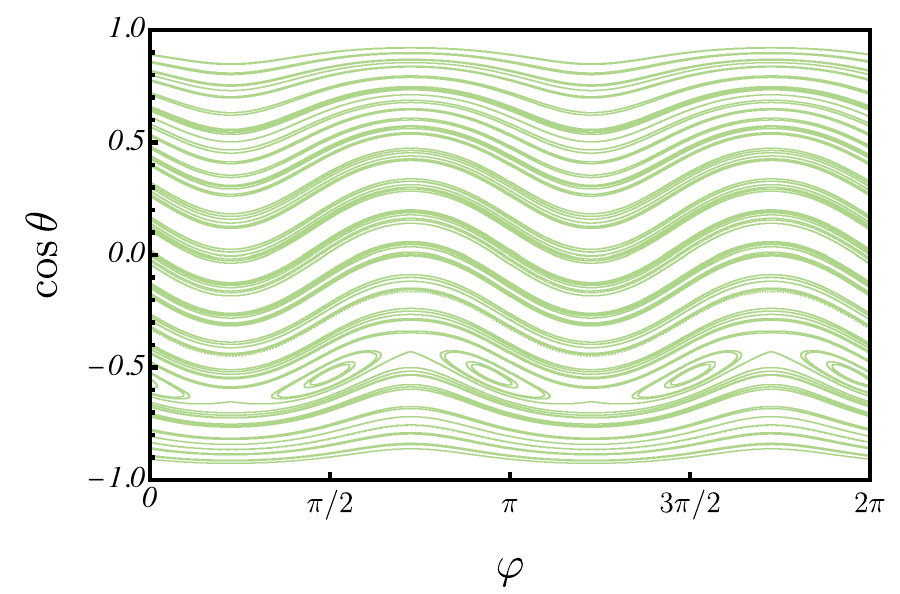}}
    \hfill
    \subfloat[\label{fig:classical_mixed} Mixed regime ($J\tau = 0.3$)]{\includegraphics[scale=0.36]{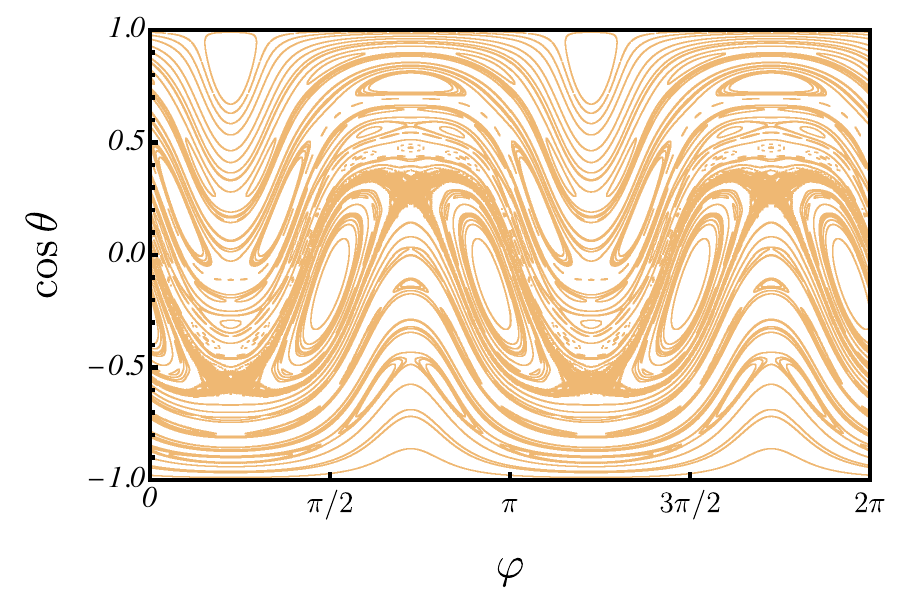}}
    \hfill
    \subfloat[\label{fig:classical_chaotic} Fully chaotic regime ($J\tau = 1.1$)]{\includegraphics[scale=0.36]{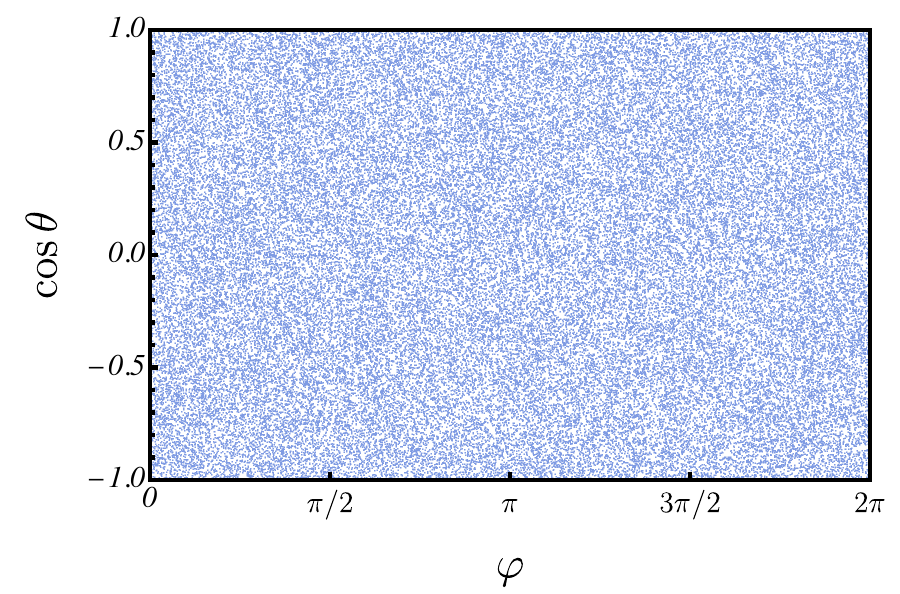}}
    \caption{Classical stroboscopic  trajectories for the large-$N$ kicked fully-connected Ising model \eqref{secII:LMG_kicked} in the representative DHS sector $S=S^*(N)$, equivalent to a classical spin of length $|\widetilde{ \bm{S}}|=\sqrt{2/\pi}$.
    In all panels we iterate the  stroboscopic map in Eq.~\eqref{classical_map_states} for initial conditions on a regular grid in canonical coordinates ($\varphi,\cos \theta$) on the sphere, with $h\tau =0.7$. We stress that these pictures change as the sector $S$ is varied across the DHS, corresponding to a variation of $|\widetilde{ \bm{S}}|$.
    }
    \label{fig:classical}
\end{figure*}

Weak-integrability-breaking regimes more generally appear even at finite driving frequency for $J \to 0 $ or  $h \to0 $, at fixed $\tau$. In these regimes, the  classical stroboscopic map exhibits a crossover between a  regular foliation of phase space with invariant tori, characteristic of integrable dynamics, and individual trajectories densely filling phase space, characteristic of ergodic dynamics. This crossover --- illustrated in Fig.~\ref{fig:classical} with instances of DHS classical trajectories for $h \tau=0.7$ and  increasing $J \tau$ --- is mathematically well understood in terms of the persistence of strongly non-resonant tori up to finite perturbation strengths on the one hand, and the instability of resonant tori for infinitesimal perturbation strengths on the other hand, respectively described by the celebrated Kolmogorov--Arnold--Moser (KAM) and Poincaré--Birkhoff theorems. Although strict (i.e., Arnold--Liouville) integrability is broken for  arbitrarily small perturbation, preventing the existence of genuine smooth conservation laws, an approximately conserved energy can be constructed in the weak-integrability-breaking regime through systematic perturbation-theory schemes to arbitrarily high but finite orders~\cite{giorgilli2022notes}.   

For a quantum system with finite $\hbar_{\rm eff}$, these perturbative series generally have a radius of convergence of order $\hbar_{\rm eff}$, consistent with the absence of strict integrability for large $N$.    

\subsection{Super-boson representation of operator dynamics}\label{sec:permutation_invariant_subspace}

Hamiltonians of the form~\eqref{sec2:H_general_all} --- including the Hamiltonian~\eqref{sec2:LMG_model} as a particular case --- are invariant under arbitrary permutations of the $N$ spins: for a given permutation $\pi$ in the symmetric group $S_N$, the expression~\eqref{sec2:H_general_all} is invariant under the relabeling $i_k\to \pi(i_k)$ for all $k=1,\dots,p$. For initial states invariant under all permutations, such as fully polarized states with all the $N$ spins pointing in the same direction on the Bloch sphere, time evolution never leaves the totally symmetric subspace~\cite{Sciolla_Biroli}. 

A similar statement applies to time evolution of operators: permutation-invariant operators evolve into permutation-invariant operators.
The expression on the right-hand side of Eq.~\eqref{sec2:H_general_all} represents the most general permutation-invariant operator (Hermitian if the coefficients are real). As shown by Eq.~\eqref{sec2:H_general_all_collective}, such an operator is equivalent to a polynomial in the collective spin operators $S^{1,2,3}$.
In this Subsection, we derive a more versatile characterization of this \textit{operatorial totally symmetric subspace} ($\mathrm{OTSS}$) based on a super-boson formalism.

Let us construct a basis of the $\mathrm{OTSS}$ from Pauli strings. For a given Pauli string $\dket{\bm{\alpha}}$,
let $N_0(\bm{\alpha})$, $N_1(\bm{\alpha})$, $N_2(\bm{\alpha})$, $N_3(\bm{\alpha})$ denote the numbers of Pauli operators of type $\sigma^0$, $\sigma^1$, $\sigma^2$, $\sigma^3$ appearing in the expression of the Pauli string, respectively, with $N_0(\bm{\alpha})+N_1(\bm{\alpha})+N_2(\bm{\alpha})+N_3(\bm{\alpha})=N$. We define a corresponding permutation-invariant Pauli string as the equal-weight superposition of all Pauli strings with the same numbers $N_0(\bm{\alpha})$, $N_1(\bm{\alpha})$, $N_2(\bm{\alpha})$, $N_3(\bm{\alpha})$ of Pauli operators of each type,
\begin{equation}\label{sec2:N_states}
    \dket{\bm{N}}\equiv\frac 1 {\sqrt{c(\bm{N})}} \sum_{\bm{\alpha}\in [\bm{N}]}\dket{\bm{\alpha}}\,,
\end{equation}
where $[\bm{N}]=[N_0,N_1,N_2,N_3]$ denotes the set of distinct Pauli strings possessing the same numbers $N_0$, $N_1$, $N_2$, $N_3$ of Pauli operators of each type, and $c(\bm{N})=N!/(N_0!N_1!N_2!N_3!)$ is its cardinality.
By construction, these operators are permutation invariant and orthonormal,
\begin{equation}
    \dbraket{\bm{N}}{\bm{M}}=\delta_{\bm{N}\bm{M}}=\delta_{N_0M_0}\delta_{N_1M_1}\delta_{N_2M_2}\delta_{N_3M_3}\,,
\end{equation}
and span the $\mathrm{OTSS}$. The dimension of the $\mathrm{OTSS}$ is given by the number of distinct rank-four partitions of $N$, i.e.,
\begin{equation}
\label{eq_dimTSS}
    \dim \mathrm{OTSS}=\frac{(N+3)(N+2)(N+1)}{6}\,.
\end{equation}
A given permutation-invariant operator $O$ can be decomposed as $\dket{O}=O_{\bm{N}} \dket{\bm{N}}$, with coefficients 
\begin{equation}
O_{\bm{N}}=\frac{1}{2^{N}\sqrt{c(\bm{N})}}  \sum_{\bm{\alpha}\in [\bm{N}]}{\rm Tr} (\sigma_1^{\alpha_1}\cdots\sigma_N^{\alpha_N}O)\,.
\end{equation} 

We note that this basis may be constructed starting from monomials $\propto \dket{(S^1)^{N_1}(S^2)^{N_2}(S^3)^{N_3}}$ in the collective spin operators. Indeed, permutation-invariant Pauli strings $\dket{\bm{N}}$ can be recast in terms of collective spin monomials, similarly to the step from Eq.~\eqref{sec2:H_general_all} to Eq.~\eqref{sec2:H_general_all_collective}. For every finite $N$, however, monomials do \textit{not} form an orthonormal basis of the $\mathrm{OTSS}$. It can be shown that, in the $N\to \infty$ limit, the asymptotic relation $\dket{\bm{N}} \sim \dket{\chi_{N_1}(\widetilde{S}^1)\chi_{N_2}(\widetilde{S}^2)\chi_{N_3}(\widetilde{S}^3)}$ holds, where $\chi_n(x)$ are Hermite polynomials~\cite{qi2023surprises}. For instance, exact calculation gives $\dket{N-2,2,0,0}=\sqrt{N/(N-1)}\, \dket{\chi_2(\widetilde{S}^1)}$, and $\dket{N-3,3,0,0}=\sqrt{
  {N^2}/{((N-1)(N-2))}}\, \dket{\chi_3(\widetilde{S}^1)}-\sqrt{{N}/{(6(N-1)(N-2))}}\,\dket{\openone}$ where $\chi_2(x)=(4x^2-1)/\sqrt{2}$ and $\chi_3(x)=(8x^3-6x)/\sqrt{6}$ are the second and third Hermite polynomials, respectively.
  
  In the following, for convenience, we will frequently denote \textit{unnormalized} permutation-invariant Pauli strings by the string of  characters defining their non-identity Pauli content, i.e.,
  \begin{equation}
      \dket{\underbrace{X\cdots X}_{N_1\, \text{times}} 
      \underbrace{Y \cdots Y}_{N_2\, \text{times}} 
      \underbrace{Z\cdots Z}_{N_3\, \text{times}}
      } \equiv \sum_{\bm{\alpha}\in [\bm{N}]}\dket{\bm{\alpha}} \, .
  \end{equation}
  For example, we can write Eq.~\eqref{sec2:LMG_model} as
  \begin{equation}
      \dket{H} = - 2 \bar J \dket{XX} - h \dket{Z} - \bar J N \dket{\openone} \, . 
  \end{equation}

It is convenient to view the basis elements $\dket{\bm{N}}$ as bosonic Fock states. To this end, we introduce a fictitious four-mode bosonic Fock space, such that the $\mathrm{OTSS}$ coincides with the Fock subspace with exactly $N$ particles. Let us define the bosonic creation super-operators $\hat{B}^\dagger_\alpha$ acting on the vacuum $\dket{\bm{0}}= \dket{0,0,0,0}$. The $\hat{B}_\alpha$ and $\hat{B}^\dagger_\alpha$ super-operators are defined by their action on the $\dket{\bm{N}}$ states, 
\begin{subequations}
\begin{align}
    &\hat{B}^\dagger_0 \dket{N_0,N_1,N_2,N_3}=\sqrt{N_0+1}\,  \dket{N_0+1,N_1,N_2,N_3}\, ,\\
    &\hat{B}_0 \dket{N_0,N_1,N_2,N_3}=\sqrt{N_0}\,  \dket{N_0-1,N_1,N_2,N_3}\, ,
\end{align}
\end{subequations}
and similarly for $\alpha=1,2,3$. $\hat{B}^\dagger_\alpha$ generates a longer permutation-invariant Pauli string of $N+1$ spins, containing one additional Pauli operator of type $\alpha$.
These super-operators satisfy the canonical bosonic algebra,
\begin{equation}\label{sec2:bosonic_modes}
    \big[\hat{B}_\alpha,\hat{B}_\beta\big]=0\, , \hspace{0.5cm}\big[\hat{B}_\alpha,\hat{B}^\dagger_\beta\big]=\delta_{\alpha \beta} \, .
\end{equation}
 In this super-boson formalism, we have
\begin{equation}\label{sec2:N_state_as_bosonic}
    \dket{\bm{N}}=\frac{\big(\hat{B}^\dagger_0 \big)^{N_0}}{\sqrt{N_0 !}}\frac{\big(\hat{B}^\dagger_1 \big)^{N_1}}{\sqrt{N_1 !}}\frac{\big(\hat{B}^\dagger_2 \big)^{N_2}}{\sqrt{N_2 !}}\frac{\big(\hat{B}^\dagger_3 \big)^{N_3}}{\sqrt{N_3 !}} \, \dket{\bm{0}}\, .
\end{equation}
 
Let us discuss a few relevant examples. Consider first the identity state $\dket{\openone} \equiv \dket{0,0,0,\dots,0} = \sigma_1^0 \sigma_2^0 \sigma_3^0 \cdots \sigma_N^0$. This operator is obviously permutation-invariant; in particular, $\dket{\openone} = \dket{N,0,0,0}$. Similarly, one can show that (see Appendix~\ref{app:tss_representation})
\begin{subequations}
\begin{align}
    \dket{Z}&= \dket{\sum_{i=1}^N \sigma_i^3} = \sqrt{N}\, \dket{N-1,0,0,1}\nonumber \\
     &=  \hat B_0 \hat B^\dagger_3\, \dket{\openone}  \, ,  \label{sec2:Z_state}\\
    \dket{XX}&= \dket{\sum_{1\le i<j\le N} \sigma_i^1 \sigma_j^1} = \sqrt{\frac{N(N-1)}{2}}\,\dket{N-2,2,0,0}\nonumber\\
     &= \frac{1}{2}\big(\hat{B}_0 \big)^2\big(\hat{B}^\dagger_1\big)^2 \dket{\openone} \, .\label{sec2:XX_state}
\end{align} 
\end{subequations}

Matrix elements of the Liouvillian super-operator $\hat {L}_H$ (or, equivalently, of the super-Hamiltonian $\hat H$) between permutation-invariant operators can be compactly expressed within the super-boson formalism. Denoting by $\hat L_O$ the Liouvillian associated with an operator $O$, i.e., $\hat L_O\dket{A}=\imath\dket{[O,A]}$ [cf. Eq.~\eqref{sec2:evolution_super_operator}], and with $Z$ and $XX$ the operators in Eqs.~\eqref{sec2:Z_state} and~\eqref{sec2:XX_state}, in Appendix~\ref{app:commutators} we derive 
\begin{subequations}\label{sec2:super_Hamiltonian} 
\begin{align}
    &\hat{L}_{Z}
     = - 2 \big( \hat{B}_1\hat{B}^\dagger_2 -\hat{B}^\dagger_1 \hat{B}_2\big),\label{commutator_1}\\
    &\hat{L}_{XX} = 
    - 2\big( \hat{B}_0\hat{B}^\dagger_1  +\hat{B}^\dagger_0 \hat{B}_1\big) \big( \hat{B}_2\hat{B}^\dagger_3  -\hat{B}^\dagger_2 \hat{B}_3\big). \label{commutator_2}
\end{align}
\end{subequations} 
The super-Hamiltonian $\hat H =  - 2\imath J_N \, \hat{L}_{XX} - \imath h  \, \hat{L}_Z$ thus reads 
\begin{align}\label{sec2:super_HamiltonianH}
    \hat{H}&=4\imath J_N\big( \hat{B}_0 \hat{B}^\dagger_1  +\hat{B}^\dagger_0 \hat{B}_1\big) \big(\hat{B}_2\hat{B}^\dagger_3  -\hat{B}^\dagger_2 \hat{B}_3\big)\nonumber \\
    &\quad +2 \imath h \big( \hat{B}_1 \hat{B}^\dagger_2 -\hat{B}^\dagger_1 \hat{B}_2\big) .
\end{align}
Equation~\eqref{sec2:super_HamiltonianH} represents the first result of this paper: we have mapped operator dynamics in a permutation-invariant $N$-spin quantum system onto the dynamics of $N$ interacting bosonic particles in four orbitals.\footnote{More generally, for Hamiltonians describing permutation-invariant interactions of $N$ $q$-level systems, one has $q^2$ super-boson orbitals.} In this representation, operator growth is interpreted as the dynamical transfer of bosonic population from orbital $0$ to the other three orbitals. Note that the rescaling $J_N = J /\sqrt{N}$ of the spin-spin interaction strength makes the matrix elements of $\hat H$ between finite Pauli strings with $N_0\sim N$, $N_{1,2,3}\sim \mathcal{O}(1)$ approach a well-defined finite limit as $N\to\infty$; this observation will be useful in Sec.~\ref{sec:RP}. We note that Hamiltonians of this kind have been studied in the literature with semiclassical methods~\cite{rautenberg2020classical}.

For time-independent Hamiltonians, operator time evolution is given by $\dket{O_t}=e^{-\imath \hat{H} t}\dket{O}$. For a periodically driven system, stroboscopic time evolution of an initial operator $\dket{O}$ is given by  $\dket{O_{n\tau}}=\hat{F}\dket{O_{(n-1)\tau}}= \cdots = \hat{F}^n \dket{O}$, where $\hat F$ is the one-cycle  time-evolution super-operator (the \textit{Floquet super-operator}) and the integer $n$ denotes the number of driving cycles (or ``discrete time''). For the kicked LMG model in Eq.~\eqref{secII:LMG_kicked}, in particular,
\begin{equation}\label{sec2:Floquet_super_operator}
    \hat{F}=e^{-2 J_N\tau \hat{L}_{XX}} e^{- h \tau  \hat{L}_{Z}}\, .
\end{equation}

\section{Eigenoperators and symmetries}
\label{sec:spectrum_superhamiltonian}

In this Section, we analyze the spectral properties of permutation-invariant super-Hamiltonians and Floquet super-operators in the $\mathrm{OTSS}$, as well as their symmetries and the conserved super-operators. In Sec.~\ref{subsec_eigenoperators}, we construct an eigenoperator basis in the $\mathrm{OTSS}$ and relate it to the super-boson Fock basis. In Sec.~\ref{sec:consequences_conservation_laws}, we show how the symmetries of a given $H$ (or $F$) lead to symmetries of the corresponding super-Hamiltonian $\hat H$ (or Floquet super-operator $\hat F$), which we relate to the canonical super-bosons in Sec.~\ref{sec:symmetries}.

\subsection{Super-Hamiltonian spectral analysis}

\label{subsec_eigenoperators}

We recall that for a general Hamiltonian $H$, the spectrum of the associated super-Hamiltonian $\hat H$ is determined by that of $H$ as follows: denoting by $\ket{E_n}$ the eigenstates of the Hamiltonian,
$H\ket{E_n} = E_n \ket{E_n}$, 
one can straightforwardly check that
\begin{equation}
\hat H \dket{E_{n n'}}= E_{n n'} \dket{E_{n n'}}\, ,
\end{equation}
with eigenoperators 
\begin{equation}\label{eq_generaleigenop}
    \dket{E_{n n'}} = \ket{E_{n}}\bra{E_{ n'}},
\end{equation} 
and eigenvalues (the so-called Bohr frequencies)
\begin{equation}\label{eq_bohrfreq}
    E_{n n'} = -(E_n - E_{ n'}) \, .
\end{equation} 
In order to see how permutation invariance affects the spectral properties of $\hat H$, let us start by recalling the spectral properties of $H$.
The eigenvalues of $\bm{S}^2=\sum_{a=1}^3\left(S^a\right)^2$ can be written as $S(S+1)$, with $S=\left(N \,\text{mod}\,2 \right)/2,\dots,N/2-1,N/2$. As previously mentioned, the subspace associated with the quantum number $S$ contains $m^N_{S}$ identical copies of a spin-$S$ representation of $\mathrm{SU}(2)$, cf. Eq.~\eqref{eq:towerdegeneracy}. In each such $(2S+1)$-dimensional subspace, the Hamiltonian acts as \eqref{sec2:H_general_all_collective}  viewed as the Hamiltonian of a single spin of size $S$. We denote by 
\begin{equation}\label{eq_spectrumlabel}
E_{S,M}, \qquad M=-S,-S+1,\dots, + S\, ,
\end{equation}
 the corresponding ``tower'' of $2S+1$ single-spin energy eigenvalues. We label the eigenstates as
\begin{equation}\label{eq_eigenstatelabel}
 \ket{S,\kappa\, ;M } ,
\end{equation}
where the additional quantum number $\kappa$ parametrizes the $m^N_{S}$-fold degeneracy by labeling the $m^N_{S}$ $\mathrm{SU}(2)$ representation subspaces. 
Note that the $N+1$ maximum-spin states with $S=N/2$ are invariant under all permutations and non-degenerate, whereas all states with lower spin length $S<N/2$ transform non-trivially under permutations and have a non-trivial energy degeneracy.

\subsubsection{OTSS eigenoperators}\label{OTSS_eigenoperators}

We claim that the subset of eigenoperators $\{ \dket{E_{n n'}}\}$ of $\hat H$ that spans the $\mathrm{OTSS}$ can be constructed as follows:
\begin{equation}\label{eq_eigenbasis}
\dket{E^S_{M M'}} = \sqrt{\frac {2^N}  {m^N_S}} 
\sum_{\kappa =1}^{m^N_{S}} \ket{S, \kappa ; M}\bra{ S, \kappa; M'} ,
\end{equation}
and that this operator is an eigenoperator of $\hat {H}$, since each term in the sum is itself an eigenoperator with the same, $\kappa$-independent eigenvalue
\begin{equation}\label{eq_spectrum}
E^S_{MM'} \equiv 
-(E_{S,M}-E_{S,M'}) \, .
\end{equation}
In Appendix~\ref{app:operator_space_details}, we prove that the uniform sum over $\kappa$ in Eq.~\eqref{eq_eigenbasis} is permutation-invariant, and that these operators form an orthonormal set. Since for a given value of $S$ there are $(2S+1)^2$ such eigenoperators (on freely choosing $M$ and $M'$ in all possible ways), these eigenoperators span a linear subspace of dimension
\begin{equation}
\sum_{S=\left(N \,\text{mod}\,2 \right)/2}^{N/2} (2S+1)^2 = \frac {(N+3)(N+2)(N+1)} 6 \, ,
\end{equation}
that is, the entire $\mathrm{OTSS}$. Thus, they form a complete eigenbasis of the $\mathrm{OTSS}$. 

An analogous discussion applies to the Floquet super-operator spectrum for periodically driven systems. In this case, the eigenvalues $\{E_n\}$ of the Hamiltonian operator $H$ are replaced by the eigenvalues $\{ \lambda_n = e^{\imath \tau \varphi_n}\}$ of the Floquet operator~$F$; the numbers $\varphi_n$, uniquely defined modulo $2\pi/\tau$, are sometimes referred to as ``quasi-energies''. For permutationally invariant periodically driven quantum spin systems, the single-spin energy eigenvalues $\{E_{S,M}\}$ are replaced by the single-spin Floquet eigenvalues $\{e^{\imath \tau\varphi_{S,M}}\}$ with quasi-energies $\varphi_{S,M}$. Note that since these phases are distributed on the unit circle, the choice of the origin for the label $M$ is ambiguous in general. With this understanding, Floquet eigenoperators can be constructed through exactly the same formula as in Eq.~\eqref{eq_eigenbasis}.

\subsubsection{Kernel}\label{subsubsec_kernel}

The kernel of a super-Hamiltonian $\hat H$ coincides with the full algebra of conserved operators $O$, i.e., $\hat H \dket{O}=0$ if and only if $[O,H]=0$. Indeed, from  Eqs.~\eqref{eq_generaleigenop} and~\eqref{eq_bohrfreq}, we see that it is spanned by all projections onto eigenvectors of $H$ (including all possible degenerate eigenvectors, not just a basis). For fully-connected spin models, if the energy spectra of each spin-$S$ sector are non-degenerate, the kernel is spanned by the eigenoperator subset with $M=M^\prime$ in Eq.~\eqref{eq_eigenbasis}, and its dimension is
\begin{equation}
\sum_{S=\left(N \,\text{mod}\,2 \right)/2}^{N/2} (2S+1) = \left\{
    \begin{array}{l}
        (N+2)^2/4\, ,\quad N \mbox{ even} \\
        (N+3)(N+1)/4\, , \quad  N \mbox{ odd}
    \end{array}
\right.  ;
\end{equation}
in case of degeneracies, it is larger.
Analogous statements apply to the $\lambda=1$ eigenspace of a Floquet super-operator $\hat F$. 

\subsubsection{Spectral decomposition of simple operators}
\label{subsubsec_spin_distr}

\begin{figure*}
    \centering
    \includegraphics[scale=0.375]{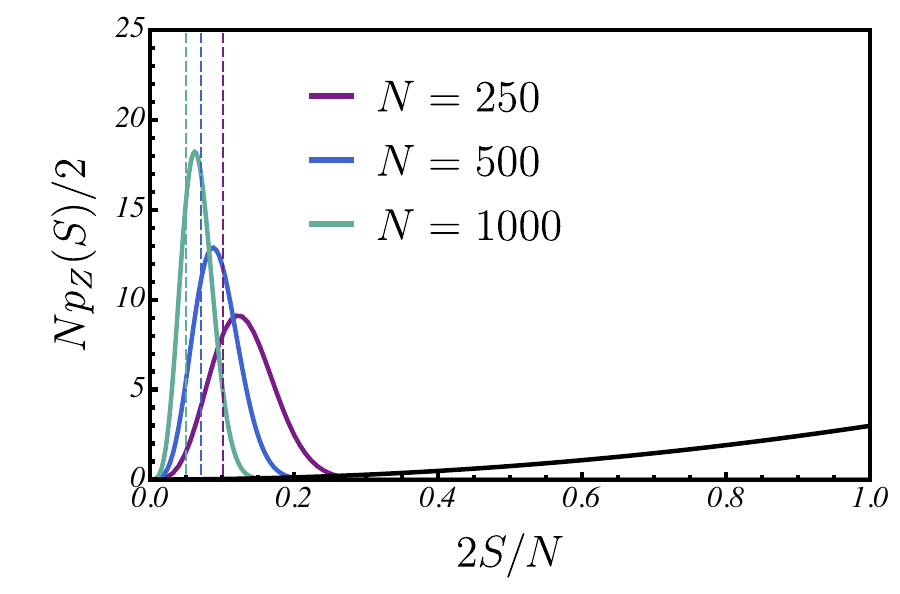}\quad
    \includegraphics[scale=0.375]{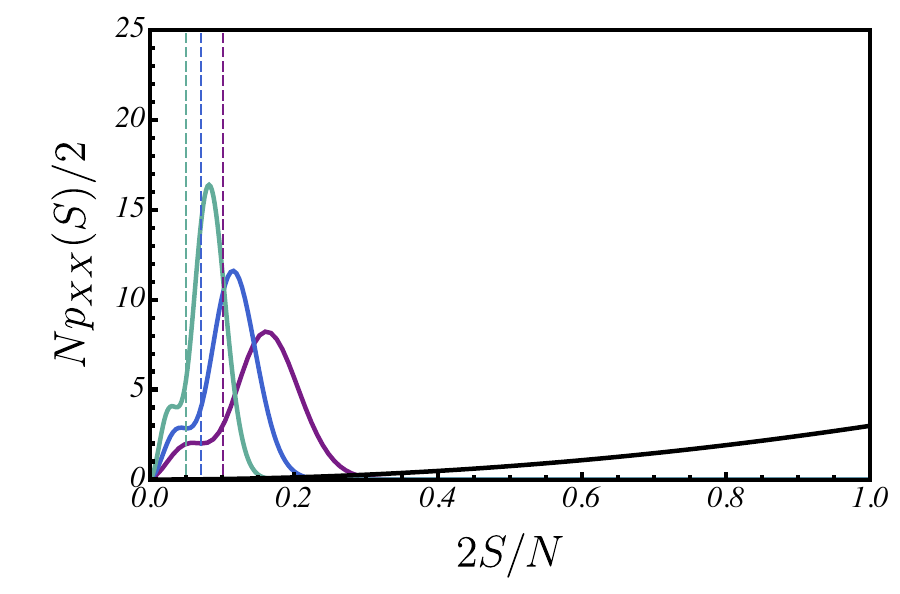}\quad
    \includegraphics[scale=0.375]{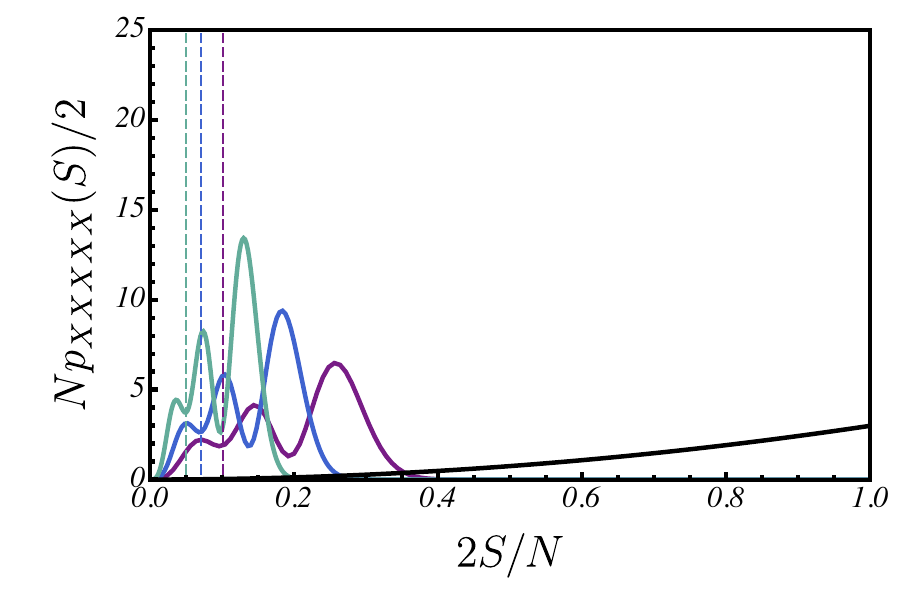}\\
    \includegraphics[scale=0.375]{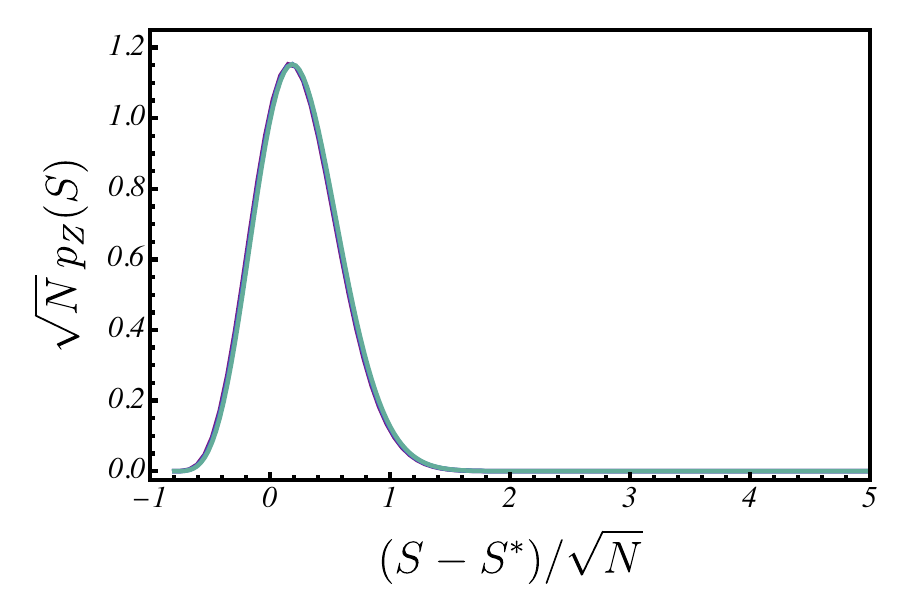}\quad
    \includegraphics[scale=0.375]{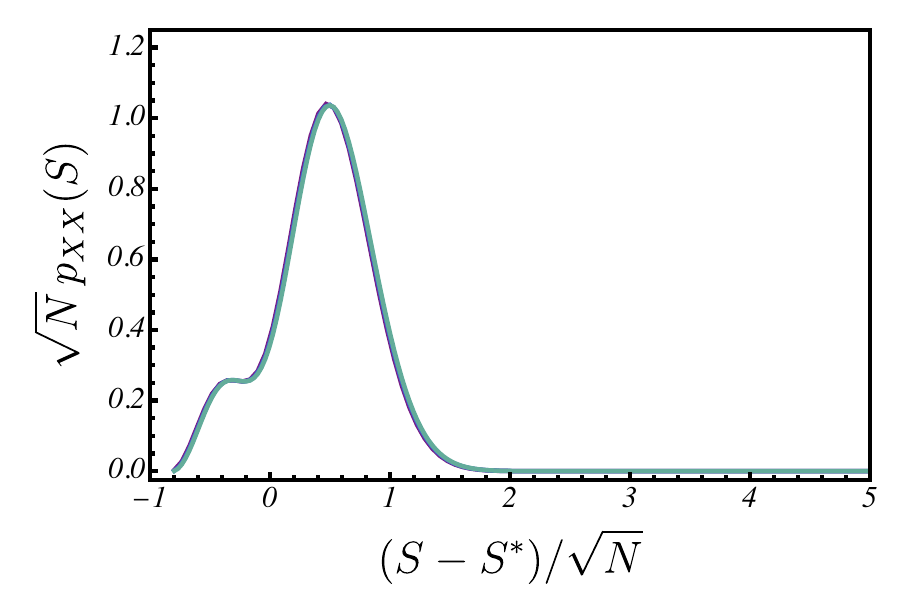}\quad
    \includegraphics[scale=0.375]{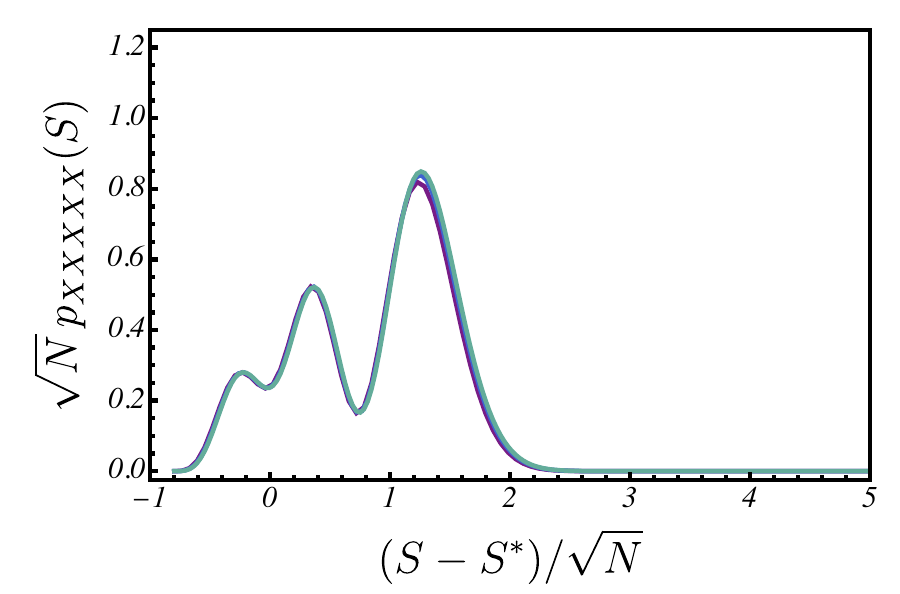}
    \caption{Top row: probability density $ p_{O}(S)$, defined in Eq.~\eqref{distribution_S}, as a function of the spin-$S$ sector for a few representative finite Pauli strings, rescaled by the full spin range $N/2$. The vertical dashed lines highlight the average DHS spin length $S=S^*(N)$, and the black lines show the ergodic distribution $p^{\rm max}(x)=3x^2=\lim_{N\to\infty}(N/2)p^{\rm max}(S)\rvert_{S=xN/2}$ from Eq.~\eqref{eq_ergodic_spin_distr}. Bottom row: data collapse of the limiting rescaled distribution around the average value $S^*(N)=\sqrt{2N/\pi}$.  For $Z$ and $XX$ (left and middle panels, respectively), the exact expressions in Eqs.~\eqref{distribution_Z} and \eqref{distribution_XX} were used. For $XXXXX$ (right panels), the distributions were approximated using the Hermite-polynomial approximation in terms of collective spin operators.} 
\label{fig:distribution_S}
\end{figure*}

How does the eigenoperator basis just constructed above relate to the super-boson Fock basis of Sec.~\ref{sec:permutation_invariant_subspace}? Since $\dket{E^S_{M M'}}$, viewed as an operator, acts non-trivially only on the spin-$S$ sector, it is natural to ask how super-boson Fock states $\dket{\bm{N}}$ --- i.e., permutation-invariant Pauli strings --- decompose into spin sectors. To this end, let us define the spin probability distribution of an operator $O$, 
\begin{equation}\label{distribution_S}
p_{O}(S)=
\frac1{\dbraket{O}{O}}
\sum_{M,M'=-S}^S  |\dbraket{O}{E_{M M'}^S}|^2\, .
\end{equation}
Since $\bm{S}^2$ is conserved, this distribution is stationary, $p_{O,t}(S)\equiv p_{O}(S)$. In Appendix \ref{app:distribution_S}, we show that 
\begin{equation}\label{distributionS_result}
    p_{O}(S)=\frac{1}{\dbraket{O}{O}}\frac{ m_S^N}{2^N}\Tr_S \left(O^\dagger O \right) ,
\end{equation}
where $\Tr_S$ denotes the trace over a single spin-$S$ subspace. For simple Pauli strings the distribution can be obtained analytically. For example, for $N$ even, we have 
\begin{widetext}
\begin{subequations}
\begin{align}
    &p_{Z}(S)=(2S+1)\frac{ m_S^N}{2^N}\frac{4}{3 N}S(S+1)\,,\label{distribution_Z}\\
    &p_{XX}(S) =(2S+1)\frac{ m_S^N}{2^N} \frac{N}{2(N-1)}\left(\frac{S (S+1)}{N}\left[\frac{16}{15N}(3S^2+3S-1) -\frac{8}{3}\right]+1\right)\label{distribution_XX} .
\end{align}
\end{subequations}
\end{widetext}
The general structure is $p_O (S) = p_N(S) \times
\text{[rational function of }S \text{ and }N \text{]}$, where, as discussed above, the distribution $p_N(S)=(2S+1) m^N
_S/2^N$ concentrates exponentially fast in the DHS, i.e., around $S \approx S^*(N) = \sqrt{2N/\pi}$ as $N\to \infty$ (see Appendix~\ref{app:deep_hilbert_space}). Thus, we find that the spin distribution of \textit{finite}-weight permutation-invariant Pauli strings concentrates in the DHS. 
This is to be contrasted with the  ergodic distribution of a random OTSS operator,
\begin{equation}
    p^{\rm max}(S)=\frac{(2S+1)^2}{\dim \mathrm{OTSS}} \, .
    \label{eq_ergodic_spin_distr}
\end{equation}
In Fig.~\ref{fig:distribution_S}, we report a numerical illustration of this phenomenon.

Conversely, we can ask how an eigenoperator decomposes into Pauli strings. In particular, for the super-Hamiltonian kernel or the $\lambda=1$ eigenspace of the Floquet super-operator, this provides information on the ``support size'' distribution of conserved operators. This question will play an important role in our detailed study of the long-time Pauli-weight distribution in Secs.~\ref{app:infinite_time_average} and~\ref{sec:RP} below, to which we defer this analysis. 

\subsection{Super-Hamiltonian symmetries}\label{sec:consequences_conservation_laws}
 
If $X$ is a Hermitian operator that commutes with $H$ (or $F$), then the two super-operators $\hat X_\pm$ defined by
\begin{equation}
\hat{X}_\pm \dket{O} = \dket{OX \pm XO }\, ,
\end{equation}
 are Hermitian and commute with the super-Hamiltonian $\hat H$ (or the Floquet super-operator $\hat F$).\footnote{This can be shown as follows: since $[X,H]=0$, there is a choice of eigenbasis such that $X\ket{E_n}=x_n\ket{E_n}$. Hence, $\hat X_\pm$ are diagonal in the corresponding eigenoperator basis,
\begin{equation*}
    \hat{X}_\pm \dket{E_{n n^\prime}}=\dket{E_{n n'}X \pm X E_{n n'} }=\left(x_{n'}\pm x_{n}\right)\dket{E_{n n'}}\, .
\end{equation*}
The same argument holds for Floquet operators.
\label{footnote_symmetry}
}
This provides a way to construct symmetries of $\hat H$ (or $\hat F$) from symmetries of $H$ (or $F$). 

General permutation-invariant Hamiltonians \eqref{sec2:H_general_all_collective} conserve the spin length $S$ and the total energy $H$. These conservation laws thus give rise to conserved super-operators that commute with the Liouvillian super-operator. For example, we have the conserved super-operator
\begin{equation}\label{action_super_operator_S^2}
\hat{\bm{S}}^2_+ \dket{O} = \dket{ O \bm{S}^2+\bm{S}^2O }\,.
\end{equation}
For the $\mathrm{OTSS}$ eigenbasis introduced in Sec.~\ref{subsec_eigenoperators}, in particular,
\begin{equation}\label{S_2_+_and_S_2_-}
\hat{\bm{S}}^2_+ \dket{E^S_{M M'}} =2 S(S+1) \dket{E^S_{M M'}} \, .
\end{equation}
The probability distribution $p_O(S)$ in Eq.~\eqref{distribution_S} can be viewed as the statistics of $\hat{\bm{S}}^2_+$ in $\dket{O}$.
On the other hand,  $\hat{\bm{S}}^2_-$ acts trivially on the $\mathrm{OTSS}$, as $\hat{\bm{S}}^2_- \dket{E^S_{M M'}} = 0$. Similarly, we have the conserved super-operator
\begin{equation}\label{action_super_operator_E}
	\hat{H}_+\dket{O}
    = \dket{OH + HO }\, ,
\end{equation}
whereas $\hat H_- \equiv\hat H$ coincides with the super-Hamiltonian. For the $\mathrm{OTSS}$ eigenbasis introduced in Sec.~\ref{subsec_eigenoperators}, in particular,
\begin{equation}
	\label{H_+_and_H_-}
    \hat{H}_+\dket{E^S_{M M'}}=\left(E_{S,M}+E_{S,M'}\right)\, \dket{E^S_{M M'}}\, .
\end{equation}

The Floquet super-operator $\hat{F}$ in Eq.~\eqref{sec2:Floquet_super_operator} breaks energy conservation. Thus, there are a priori no analogs of the conservation laws $\hat H_\pm$ for $\hat{F}$. On the other hand, $\hat F$ still commutes with $\hat{\bm{S}}^2_+$.

Discrete symmetries at the Hamiltonian or Floquet operator level also manifest as discrete symmetries of the  super-Hamiltonian $\hat H$ or Floquet super-operator $\hat F$, as the unitary operator that implements them can be multiplied to the left or to the right of an eigenoperator, as in footnote~\ref{footnote_symmetry}. The Hamiltonian \eqref{eq:LMG_collective} is invariant under a global $\pi$-rotation around the $z$ axis --- the Ising spin-flip symmetry $P$ --- which transforms the collective spins as $P(S^1,S^2,S^3)P=(-S^1,-S^2,S^3)$. The action of the super-operator $\hat P$ corresponding to the simultaneous left and right application of the discrete symmetry to the basis elements $\dket{\bm{N}}$ is given by either of the two equations (identical for even $N$ and differing by an overall sign for odd $N$)
\begin{subequations}\label{symmetry_on_states}
\begin{align}
    & \hat P \dket{\bm{N}} = (-1)^{N_1+N_2} \dket{\bm{N}} \, ,\\
    & \hat P \dket{\bm{N}} =(-1)^{N_0+N_3} \dket{\bm{N}} \, .
\end{align}
\end{subequations}

\subsection{Super-boson representation of the conserved super-operators}
\label{sec:symmetries}

The conserved super-operators identified in Sec.~\ref{sec:consequences_conservation_laws} can be rewritten in terms of the canonical super-bosons, as derived in Appendix~\ref{app:bosonic_conservation_laws}.

The simplest conserved super-operator is the number of super-bosons
\begin{equation}\label{eq:number_operator}
\hat{N}\equiv \sum_{\alpha=0}^3 \hat{B}^\dagger_\alpha \hat{B}_\alpha\,,
\end{equation}
with $\hat{N}\dket{\bm{N}}=N \dket{\bm{N}}$. This conservation law expresses the trivial conservation of the total number of Pauli operators; the fractions of each type are instead ``scrambled'' by time evolution. The super-boson expressions of the super-operators $\hat{\bm{S}}^2_+$ and $\hat H_+$ are 
\begin{widetext}
\begin{subequations}
\begin{alignat}{2}
& \hat{\bm{S}}^2_+=&&\frac{1}{2}\bigg[\big(\hat{B}_0\big)^2\sum_{\alpha=1}^3\big(\hat{B}^\dagger_\alpha\big)^2 -\big(\hat{B}_1 \big)^2\sum_{\alpha=2}^3\big(\hat{B}^\dagger_\alpha\big)^2
-\big(\hat{B}_2 \big)^2\big(\hat{B}^\dagger_3 \big)^2+\hat{B}^\dagger_0 \hat{B}_0\sum_{\alpha=1}^3 \hat{B}^\dagger_\alpha \hat{B}_\alpha+\hat{B}^\dagger_1 \hat{B}_1\sum_{\alpha=2}^3 \hat{B}^\dagger_\alpha \hat{B}_\alpha\nonumber\\
& && +\hat{B}^\dagger_2 \hat{B}_2\hat{B}^\dagger_3 \hat{B}_3+\text{h.c.}\bigg]+\frac{3}{2}N\, , \label{commute2}\\
& \hat{H}_+=&&- 2J_N\Big[\big(\hat{B}_0 \big)^2 \big(\hat{B}^\dagger_1\big)^2-\big(\hat{B}_2\big)^2\big(\hat{B}^\dagger_3\big)^2+\hat{B}^\dagger_0\hat{B}_0\hat{B}^\dagger_1\hat{B}_1+\hat{B}^\dagger_2\hat{B}_2\hat{B}^\dagger_3\hat{B}_3\Big]-2h \hat{B}^\dagger_0\hat{B}_3 +\text{h.c.}-2 J_N N\, . \label{commute3}
\end{alignat}
\end{subequations}
\end{widetext}
For the time-independent Hamiltonian case, all four conserved super-operators $\hat H$, $\hat{N}$, $\hat{\bm{S}}^2_+$, and $\hat{H}_+$ commute with each other; we have  verified that they are independent in the classical limit. Thus,  operator dynamics is the quantization of a classical integrable Hamiltonian system in the standard sense of Arnold--Liouville~\cite{Arnold}.

Finally, the discrete symmetry $\hat P$ identified in Sec.~\ref{sec:consequences_conservation_laws} acts on the canonical super-bosons (and hence on $\hat H$ and $\hat F$) as
\begin{subequations}\label{discrete_symmetry}
\begin{align}
& (\hat{B}_0,\hat{B}_1,\hat{B}_2,\hat{B}_3)\to (\hat{B}_0,-\hat{B}_1,-\hat{B}_2,\hat{B}_3)\, ,   \\
& (\hat{B}_0,\hat{B}_1,\hat{B}_2,\hat{B}_3)\to (-\hat{B}_0,\hat{B}_1,\hat{B}_2,-\hat{B}_3) \, .
\end{align}
\end{subequations}
They are related to each other via the global parity conservation: choosing a parity of $N_1+N_2$ automatically enforces the parity of $N_0+N_3$ since the parity of $N=N_0+N_1+N_2+N_3$ is fixed. In Appendix~\ref{app:dimension_even_odd}, we discuss the dimensionality reduction of the operator eigenspaces of this discrete symmetry, which we leverage in numerical computations.

\section{Operator-support dynamics}
\label{sec:operator_spreading}

In this Section, armed with the formalism developed above, we  come to the central goal of this work, namely the study  of long-time operator evolution over the $\mathrm{OTSS}$ across the integrability-chaos crossover. In Sec.~\ref{sec:scrambling}, we introduce our main ergodicity witness, namely the operator support size distribution (or \textit{Pauli-weight full counting statistics}). In Sec.~\ref{sec:average_support}, we extend the study of the short-time explosive operator growth of Ref.~\cite{qi2023surprises} to the integrability-breaking regime, confirming its non-universality. In Secs.~\ref{sec:nonergodic} and~\ref{app:infinite_time_average}, we investigate long-time operator dynamics and characterize  its lack of ergodicity. Finally, in Sec.~\ref{sec:RP}, we introduce the quantum Ruelle--Pollicott resonance spectrum and use it to identify non-trivial finite-support approximately conserved operators.

\subsection{\label{sec:scrambling}  Pauli-weight full counting statistics}

We set out to study the time evolution of the \textit{support} of an operator, i.e., the number of spins on which the operator acts non-trivially. An operator with support on few sites generally evolves into a wide distribution of operator components with different supports. Considering the Pauli-string decomposition of an operator, the support can be identified with the number of non-trivial Pauli matrices appearing in a given string, usually referred to as \textit{Pauli weight} in the quantum-computing literature. We will be concerned with the time evolution of the Pauli-weight distribution of permutation-invariant operators spreading over the $\mathrm{OTSS}$, and its relation to structural dynamical properties such as  chaos and ergodicity. 

Before going into technical details, let us remark that full permutational symmetry entails that the time evolution of a strictly localized (non-permutation-invariant) operator does not contain much more information than the time evolution of the corresponding permutation-invariant operator. Considering, for instance, a Pauli-weight-$1$ operator such as $\sigma^1_i$, we can decompose it as the sum of its $\mathrm{OTSS}$ projection $   \dket{\frac 1 {\sqrt{N}} \sum_{j=1}^N \sigma^1_j} = \dket{N-1,1,0,0} $ [cf. Eq.~\eqref{sec2:Z_state}] and its non-permutation-invariant orthogonal component. The former can be viewed as the zero-momentum component of the operator, and the latter as the sum of all the finite-wavelength components. In the presence of local interactions (decaying with the spin-spin distance), the parametric momentum-dependence of operator time evolution would give rise to the characteristic  light-cone spatial spreading. In stark contrast with this picture, permutation-symmetric dynamics completely lack a spatial structure. Accordingly, all the various nonzero-momentum components are fully degenerate and equivalent. In the absence of spatial light-cone spreading, support size remains the relevant metric of operator ``spreading'' dynamics. 

Let us now formally introduce our quantifier of operator chaos and ergodicity. We say that a Pauli string
$\dket{\bm{\alpha}}=\dket{\bigotimes_{i=1}^N\sigma_i^{\alpha_i}}$ has \textit{weight} $w_{\bm{\alpha}}$ if there are exactly $w_{\bm{\alpha}}$ non-trivial Pauli operators in the string $\bm{\alpha}$, i.e., if $\alpha_i\neq 0$ for  exactly $w_{\bm{\alpha}}$ values of $i$ in the set $\{1,\dots,N\}$. The Pauli weight takes values $0\le w_{\bm{\alpha}} \le N$. We introduce a super-operator $\hat{W}$  that measures the Pauli weight, defined by $\hat W \dket{\bm{\alpha}} = w_{\bm{\alpha}} \dket{\bm{\alpha}}$. Clearly, $\hat{W}$ is permutation-invariant, and has the matrix representation 
\begin{equation}\label{sec4:support_super_operator}
    \dmel{\bm{N}}{\hat{W}}{\bm{M}}=w_{\bm{N}} \delta_{\bm{N}\bm{M}} \, , \quad w_{\bm{N}}= N_1+N_2+N_3\, ,
\end{equation}
in the $\mathrm{OTSS}$. Within the super-boson formalism,  
\begin{equation}
\hat{W}=\sum_{\alpha=1}^3 \hat{B}^\dagger_\alpha \hat{B}_\alpha \, .
\label{eq_Pauli_weight_superop}
\end{equation}
The Pauli weight $\hat{W}$ is conserved only if dynamics are non-interacting, as in the limit $J=0$ of the systems we consider; interactions fuel its growth.
The expression~\eqref{eq_Pauli_weight_superop} underpins the picture of operator growth as a dynamical transfer of ``excitation quanta'' from the oscillator mode $\alpha=0$, initially almost full, to the other three oscillator modes $\alpha=1,2,3$, initially almost empty. 
With this ``population-transfer'' interpretation in mind, we refer to the time-dependent Pauli-weight probability distribution as \textit{full counting statistics}.

Given an operator $\dket{O}=\sum_{\bm{N}} O_{\bm{N}}\dket{\bm{N}}$, we denote the Pauli-weight full counting statistics at time $t$ by $p_O(w;t)$. 
Denoting by $\hat{\Pi}_w$ the spectral projections of $\hat W$, i.e., $\hat{W}=\sum_{w=0}^N w\, \hat{\Pi}_w$, we have
\begin{equation}\label{sec3:support_prob_distri}
    p_O(w;t)=\frac{\dmel{O_t}{\hat{\Pi}_w}{O_t}}{\dbraket{O}{O}}=\frac{1}{\dbraket{O}{O}}\sum_{\bm{N}}\left|\left(O_t \right)_{\bm{N}} \right|^2\, \delta_{w, w_{\bm{N}}}\, .
\end{equation}
The average Pauli weight at time $t$ is the first moment of this probability distribution,
\begin{equation}\label{sec4:support_operator}
w_{O}(t)=\frac{\dmel{O_t}{\hat{W}}{O_t}}{\dbraket{O}{O}}=\sum_{w=0}^N w\, p_O(w;t) 
\, .
\end{equation}
This quantity can be written as a sum of OTOCs, as shown in Ref.~\cite{roberts_operator_2018} for fermionic degrees of freedom and in Ref.~\cite{qi2023surprises} for spin degrees of freedom. In our notation, this relation reads
\begin{equation}
w_{O}(t) = \frac{1}{2\dbraket{O}{O}}\sum_{a=1}^3 \sum_{i=1}^N\dbraket{\left[O_t, s_i^a\right]}{\left[O_t, s_i^a\right]} .
\end{equation}

For numerical computations of the time-evolving and time-averaged Pauli-weight full counting statistics, we implement the super-boson representation of operator dynamics. We take advantage of the polynomial growth of the $\mathrm{OTSS}$ dimension, the sparse structure of the super-Hamiltonian,\footnote{The sparsity ratio of $\hat H$ (i.e., the ratio of nonzero matrix elements to the total number of matrix elements, $ (\dim \mathrm{OTSS})^2$) is exactly $36 N^2/((N+1)(N+2)^2 (N+3)^2) \sim 36 N^{-3}$.} and the discrete symmetries, to efficiently simulate operator dynamics up to large system size. 

\begin{figure*}
\includegraphics[scale=0.375]{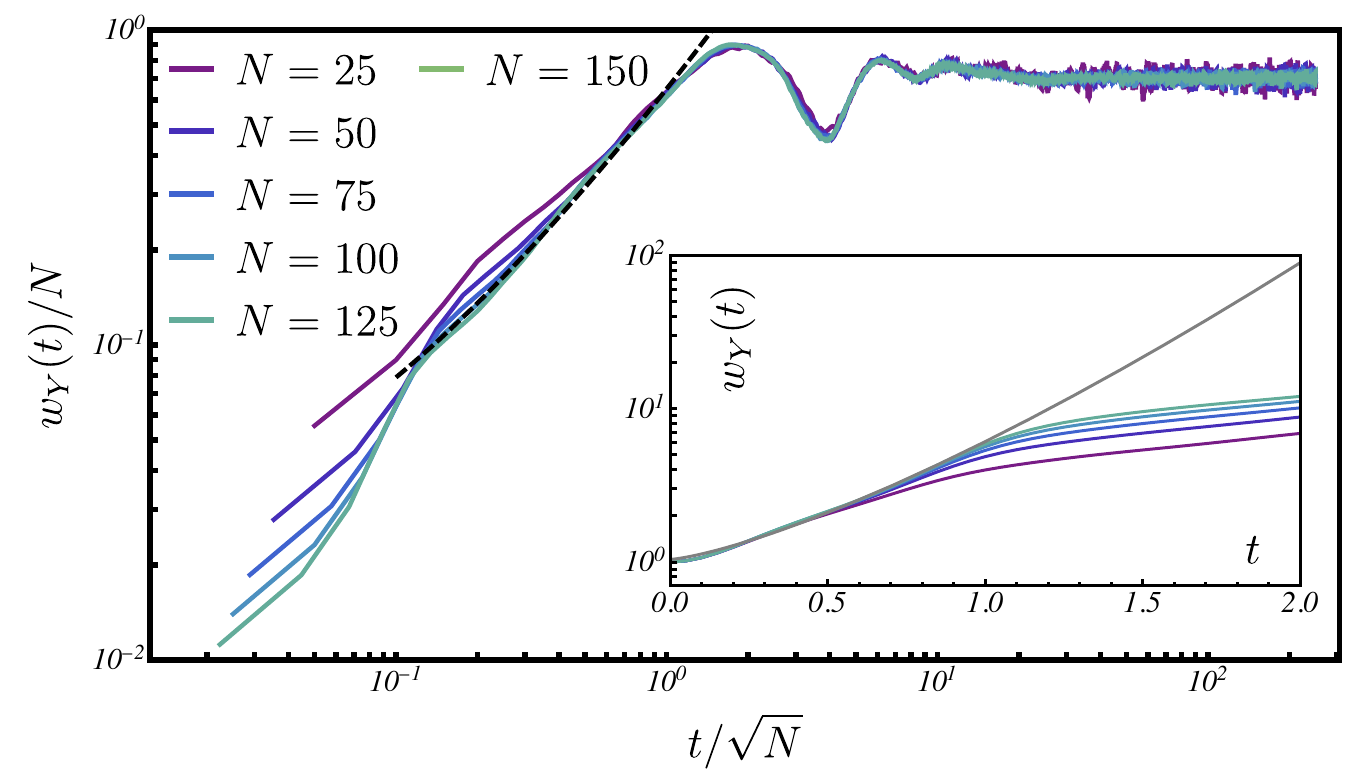}\quad 
\includegraphics[scale=0.375]{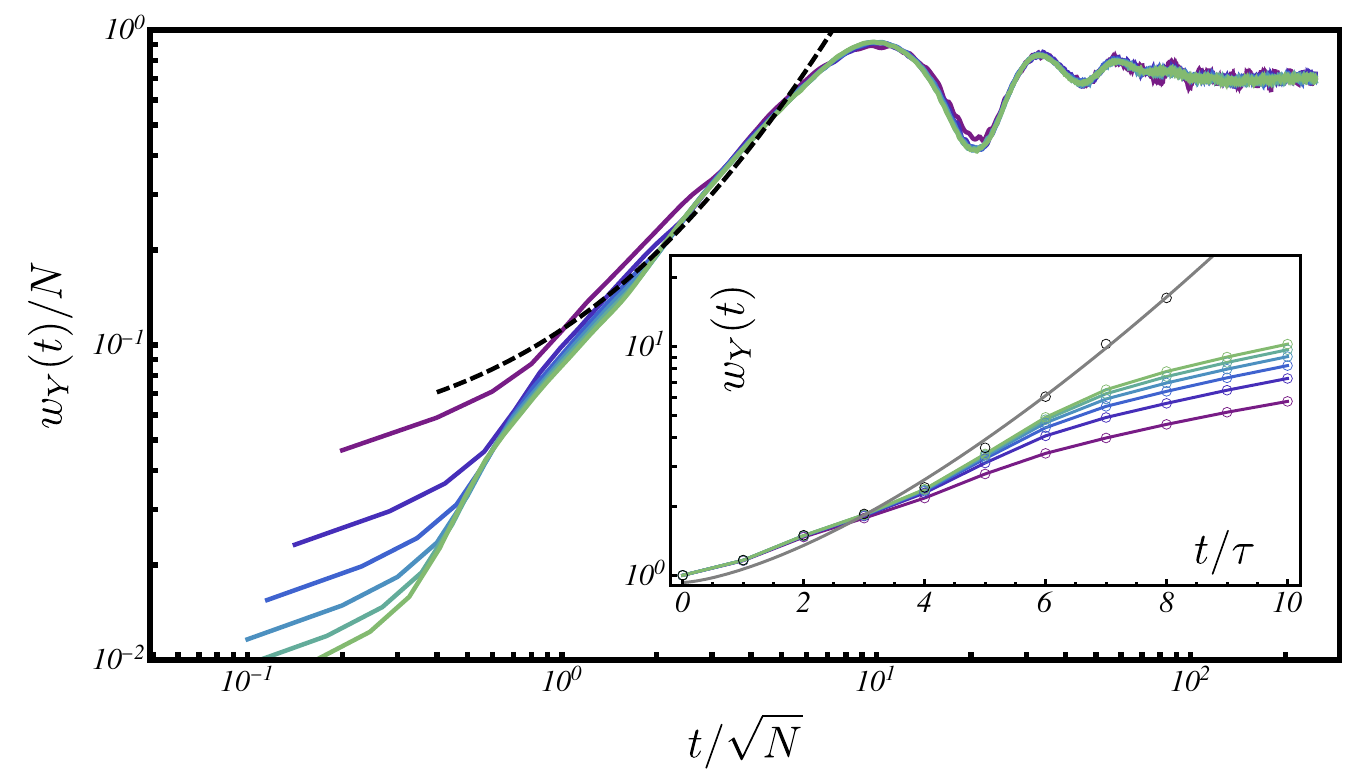}\\
\includegraphics[scale=0.375]{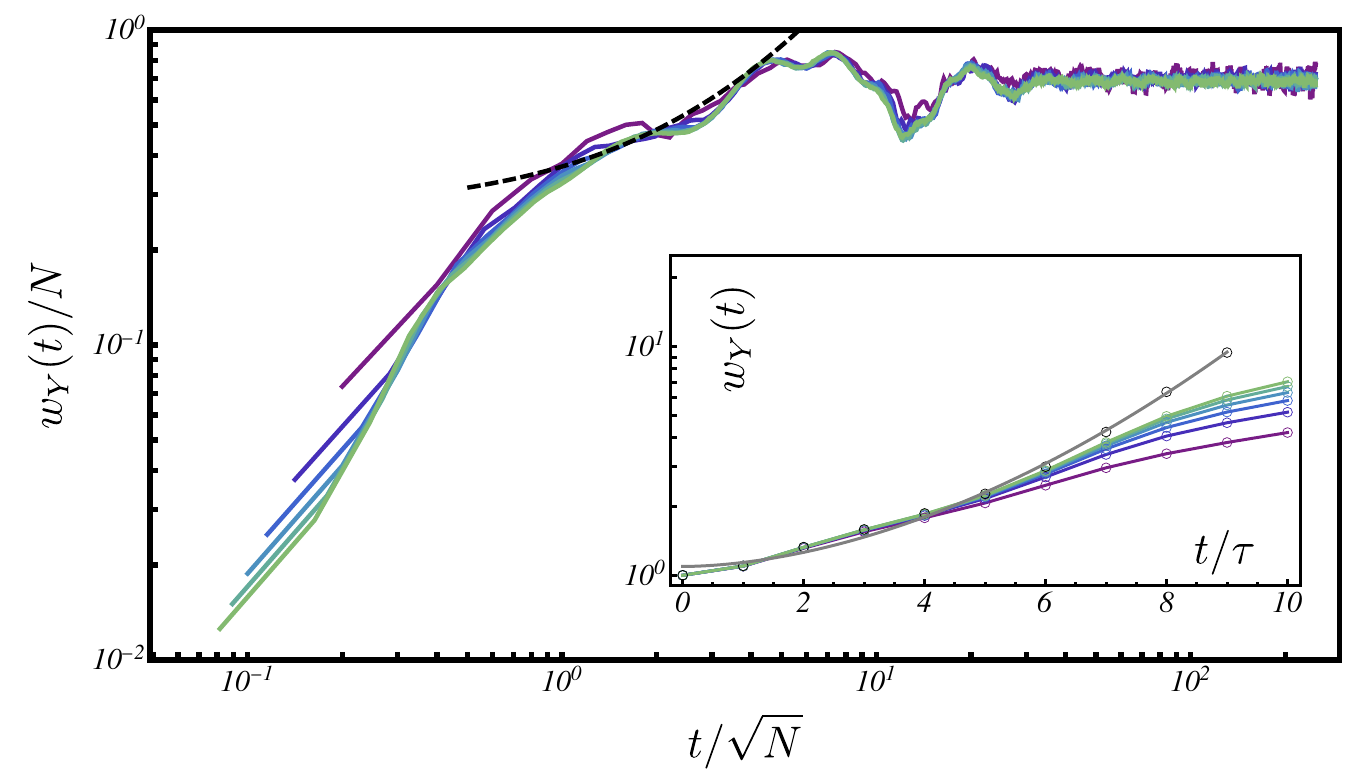}\quad
\includegraphics[scale=0.375]{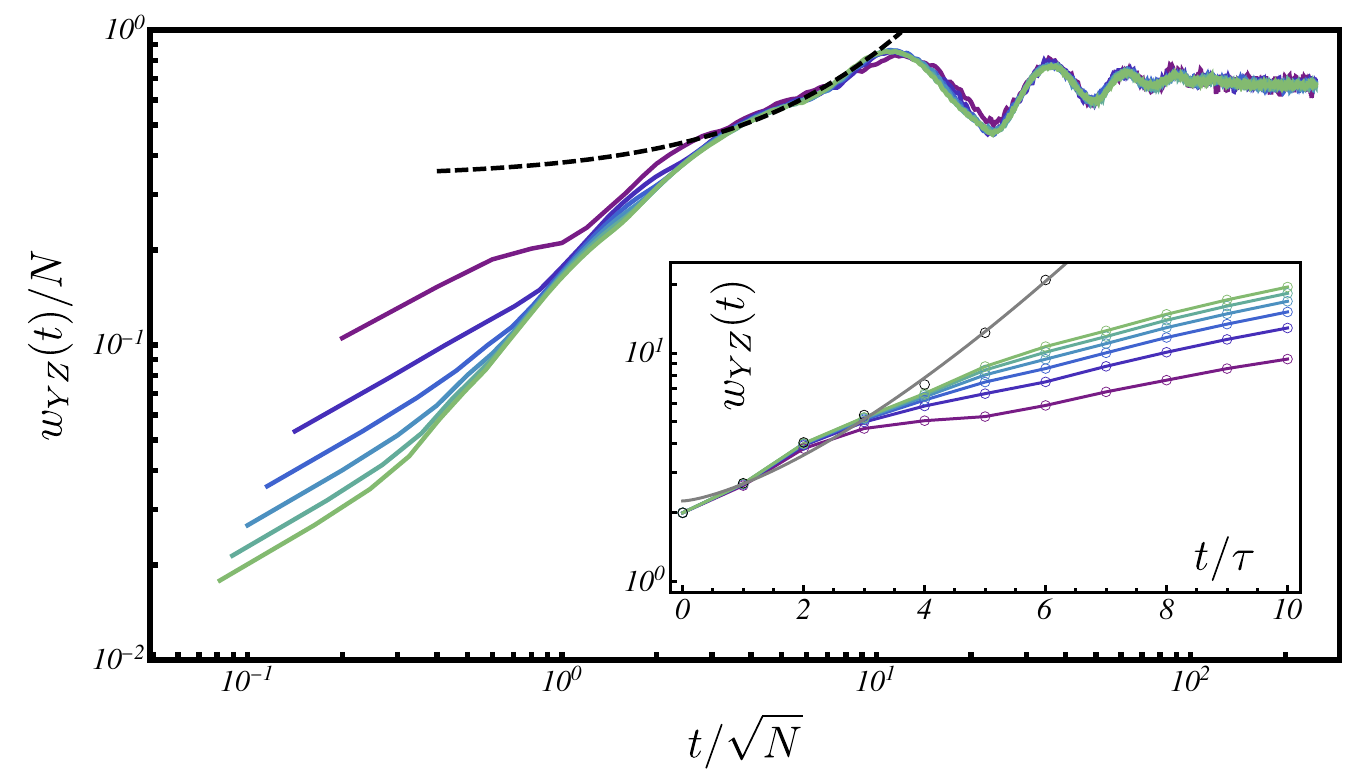}
\caption{Main plots: time evolution of the rescaled average Pauli weight for selected initial operators, as a function of rescaled time for increasing system sizes $N$. 
Insets: unrescaled short-time evolution of the average Pauli weight. Black dots represent the extrapolated values of $w_O(t)$ for $N=\infty$, and the gray curve is a fit using $b \exp(c t ^{a})$. 
The top-left panel reports Hamiltonian continuous-time evolution (integrable dynamics) of $Y$  with parameters $h = 1.25$ and $J = 0.67$; using the analytically predicted value $a=4/3$~\cite{qi2023surprises}, we find $(b, c)=( 1.04\pm 0.01, 1.77\pm 0.03)$.
The remaining panels report Floquet stroboscopic-time evolution with period  $\tau=1/6$ of: $Y$ with parameters $h = 1.25$ and $J = 0.67$, giving $(a,b,c)=(1.47\pm 0.12,0.93\pm 0.14, 0.13\pm0.04)$ (top-right panel);  $Y$ with parameters $h = 1$ and $J = 2$, giving $(a, b, c)=(1.81\pm 0.07,1.09\pm 0.05, 0.04\pm0.01)$ (bottom-left panel);  $YZ$ with parameters $h = 1.25$ and $J = 0.67$, giving  $(a,b,c)=(1.43\pm 0.09,2.25\pm 0.24,0.17\pm0.03)$ (bottom-right panel). Dashed black curves in the main plots  highlight the intermediate-time algebraic-growth regime.
}
\label{sec4:fig1} 
\end{figure*}

\begin{figure*}
\includegraphics[scale=0.375]{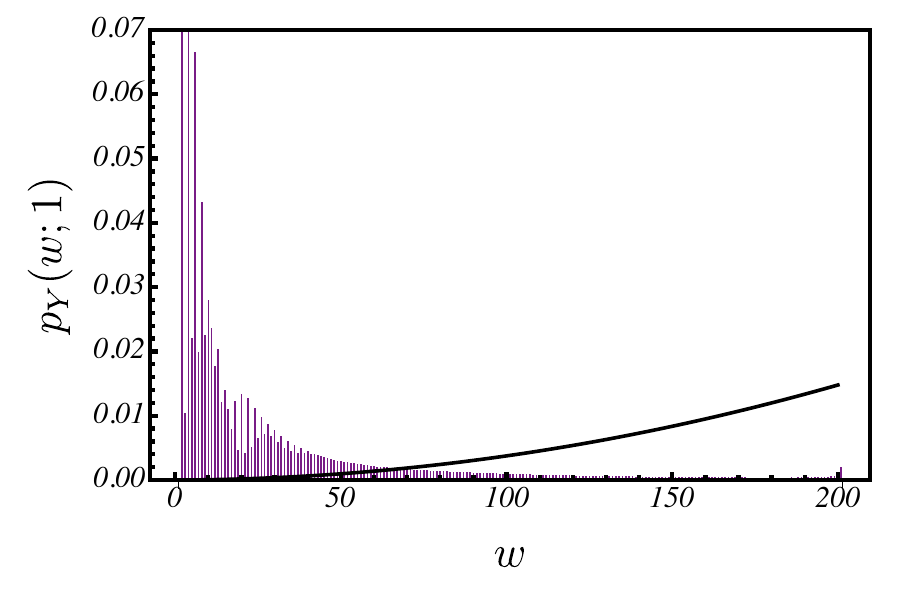}\quad
\includegraphics[scale=0.375]{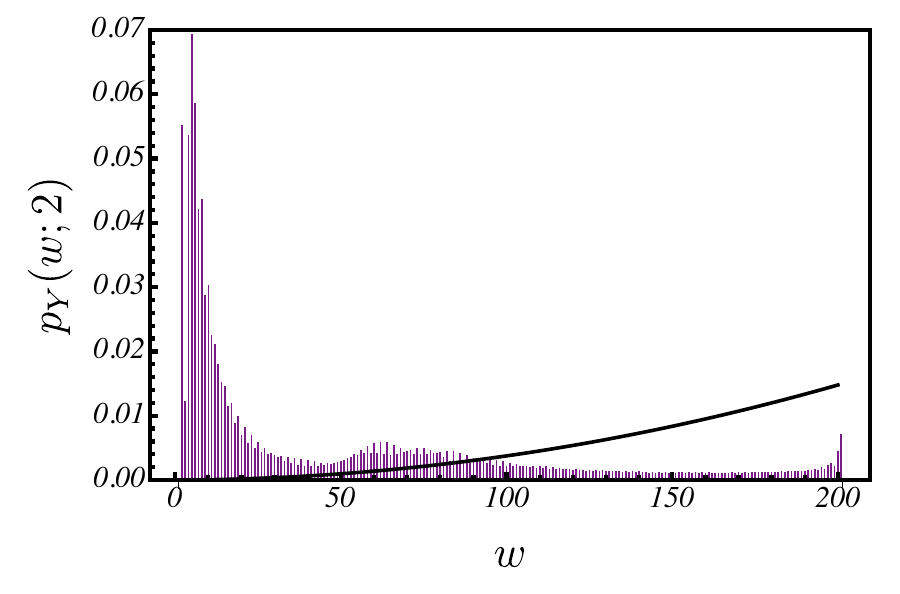}\quad
\includegraphics[scale=0.375]{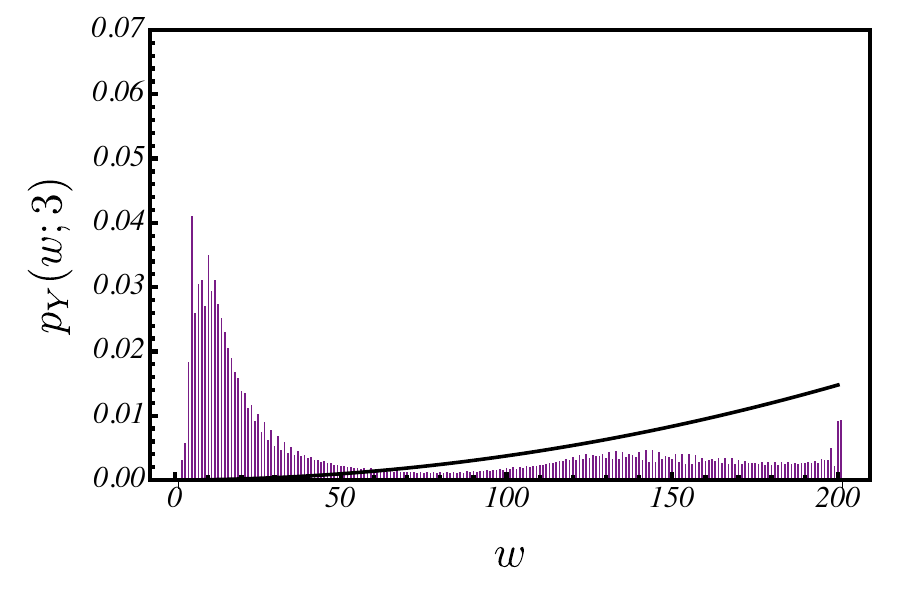}\\
\includegraphics[scale=0.375]{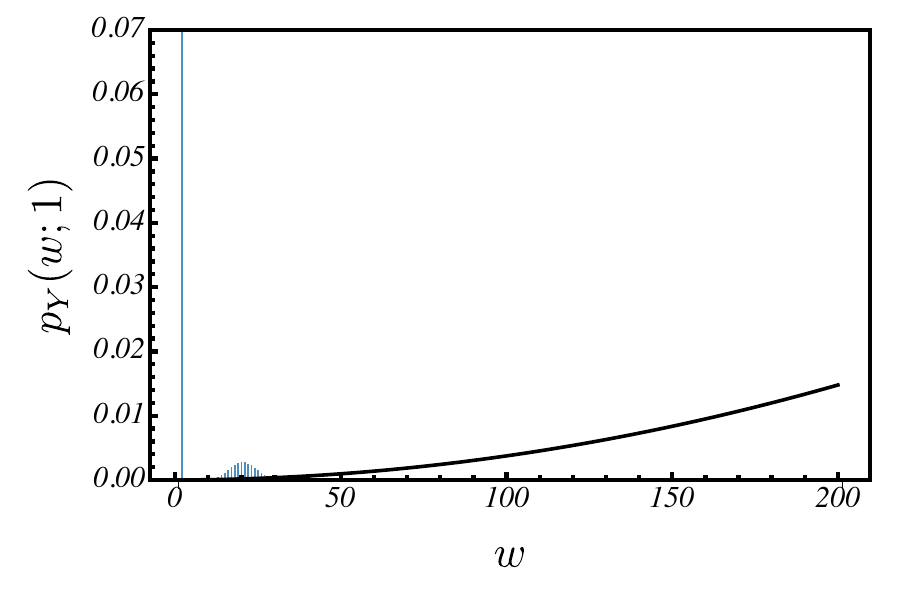}\quad
\includegraphics[scale=0.375]{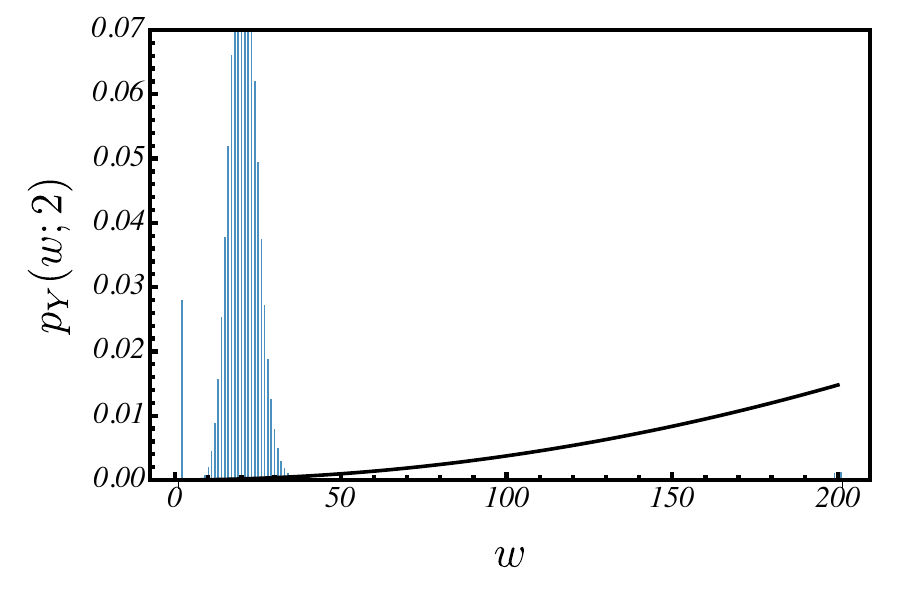}\quad
\includegraphics[scale=0.375]{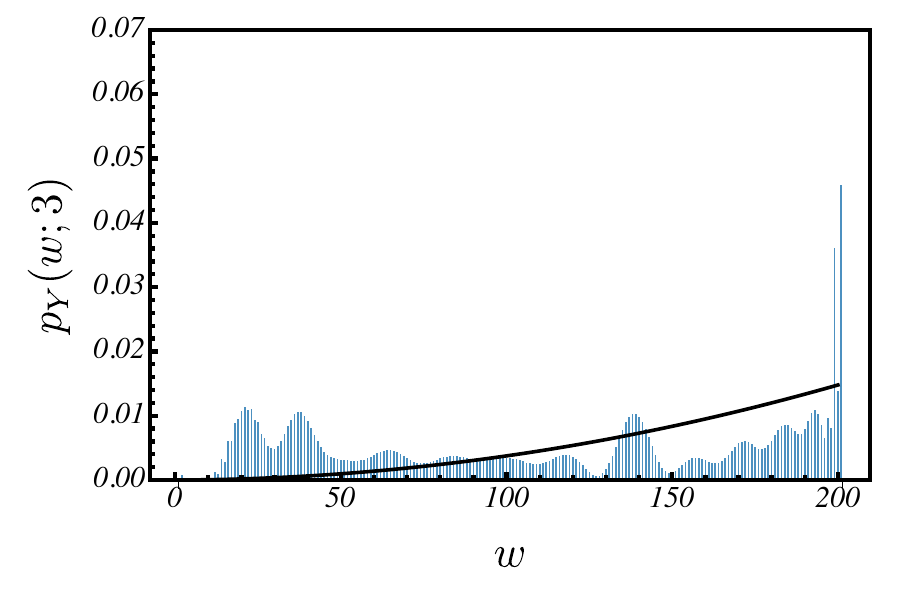}
\caption{Short-time spreading of the Pauli-weight full counting statistics in integrable vs chaotic operator dynamics. We report  snapshots for the initial operator $Y$ evolving under $\hat H$ with parameters  $h = 0.7$, $J = 1.1$ (top row) and $\hat F$ with parameters $h\tau = 0.7$, $J\tau = 1.1$, $\tau=1$ (bottom row). Here $N=200$. Solid black lines represent  the ergodic distribution $p^{\rm max}(w)$ in Eq.~\eqref{sec3:max_entropy_prob_distri}. 
}
\label{fig:wavepacket} 
\end{figure*}

\subsection{Non-universality of the explosive short-time operator growth}\label{sec:average_support}

As a first step in our study, we extend the operator-growth results of Ref.~\cite{qi2023surprises} across the integrability-chaos crossover.

In Sec.~\ref{section2B}, we argued that collective spin operators are dominated by their DHS components for large $N$, where the spin length is $S^*(N)\propto \sqrt{N}$. As a result, one expects that rescaling time as $t/\sqrt{N}$ leads to a collapse of $w_{O}(t)/N$ onto a single curve across different values of $N$ at long enough times. Here, we confirm this observation --- first made in Ref.~\cite{qi2023surprises} for the Hamiltonian~\eqref{eq:LMG_collective} --- for the periodically kicked model~\eqref{secII:LMG_kicked}, which exhibits an integrability-chaos crossover. 
As shown in the main plots of Fig.~\ref{sec4:fig1}, we find robust numerical evidence of the collapse for different choices of operators and system parameters. Relative fluctuations around the long-time plateau are suppressed as $N$ is increased. The saturation time $t_S$ at which the plateau is attained --- commonly referred to as \textit{scrambling time} --- scales as $\sqrt{N}$. 
 
Reference~\cite{qi2023surprises} further analytically predicted a short-time super-exponential growth of the average Pauli weight in the integrable LMG model, of the form $w_O(t) \sim \exp(c t^{a})$ with $a=4/3$. This functional form was obtained by taking the classical limit of the Hamiltonian~\eqref{eq:LMG_collective} and evaluating the impact of phase-space saddle points on the evolution of the Pauli weight. As observed in the same work, such an ``explosive'' growth is incompatible with a scrambling time scaling as $\sqrt{N}$ unless an intermediate-time regime of algebraic growth appears before saturation. Here, we numerically confirm this qualitative short-time operator-growth scenario upon breaking integrability.
Our main finding is that for non-integrable dynamics the super-exponential-growth exponent $a$ of operator dynamics is not only model-specific, as observed in Ref.~\cite{qi2023surprises} for integrable systems, but also parameter- and operator-dependent, as we show in Fig.~\ref{sec4:fig1}.

We extracted the super-exponential-growth exponent $a$ as follows. For fixed values of the parameters $h\tau$ and $J\tau$ and a given initial operator $\dket{O}$ with small support, we computed the quantity $w_O(t)$ at a fixed time $t$ for increasing system sizes, up to $N=450$. As shown in Appendix~\ref{app:super_exp_growth}, finite-$N$ data show an excellent agreement with an asymptotic expansion of the form $w_O(t;N)=w_O(t;\infty) + w'_O(t) N^{-1/2} + w''_O(t) N^{-1} + \dots$, as naively expected from semiclassical arguments (recall that $\hbar_{\rm eff}=N^{-1/2}$ here). The resulting extrapolated values for $w_O(t;\infty)$ are shown in the insets of Fig.~\ref{sec4:fig1}. By fitting the limiting curves as a function of time (see the solid gray curves), we find in all cases a fairly good agreement with a super-exponential growth of the form $\exp(c t^a)$. 

To further investigate the structure of ``explosively'' growing operators, we visualize in Fig.~\ref{fig:wavepacket} the short-time evolution of the Pauli-weight full counting statistics $p_O(w;t)$ given by Eq.~\eqref{sec3:support_prob_distri}. We compare the spreading of Pauli weights of the operator ${Y}$, initially a delta function $p_Y(w;0)=\delta_{w,1}$, for positive times under integrable (top row) and chaotic (bottom row) dynamics [cf. Fig.~\ref{fig:classical_chaotic}]. While in both cases the distribution peak undergoes a super-exponentially  fast shift towards higher weights, we observe noticeable qualitative differences in the full counting statistics: the evolving distribution has the shape of a coherent ``wave-packet'' spreading for integrable dynamics (which continues after reflection at the finite-size boundary $w=N$, not shown) and a much more irregular shape exhibiting a quicker equilibration for chaotic dynamics.

\subsection{\label{sec:support_probability}Non-ergodic Pauli-weight statistics}

\label{sec:nonergodic}

\begin{figure*}
\includegraphics[scale=0.375]{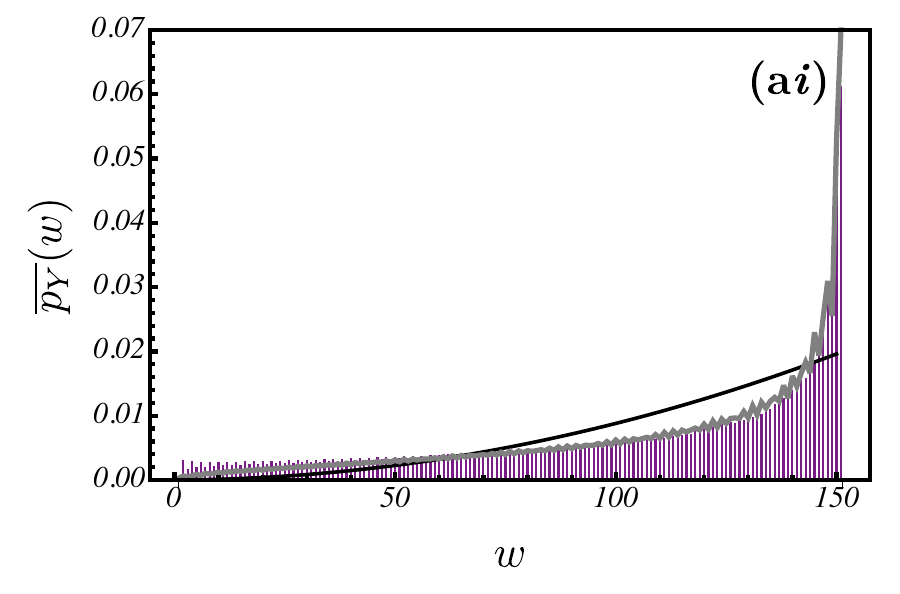}\quad
\includegraphics[scale=0.375]{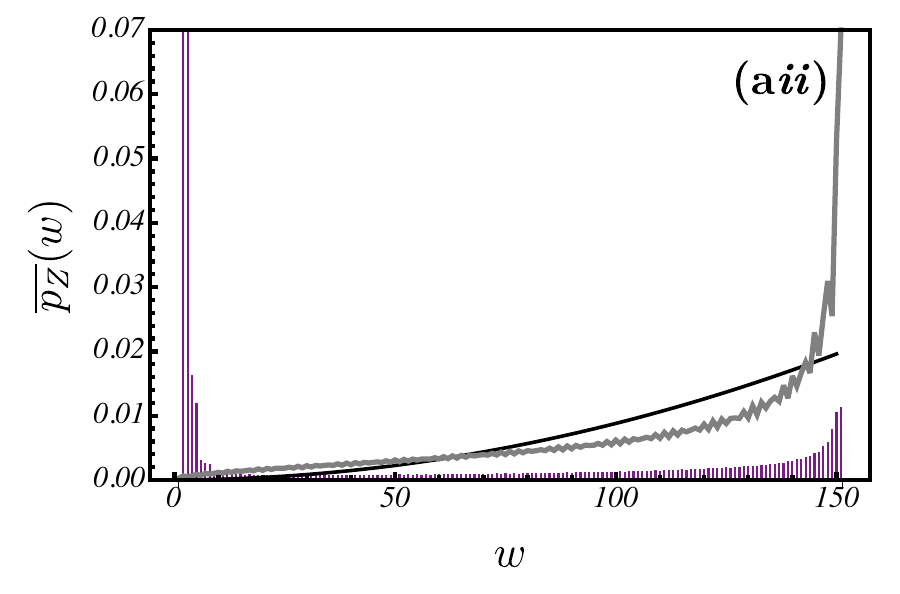}\quad
\includegraphics[scale=0.375]{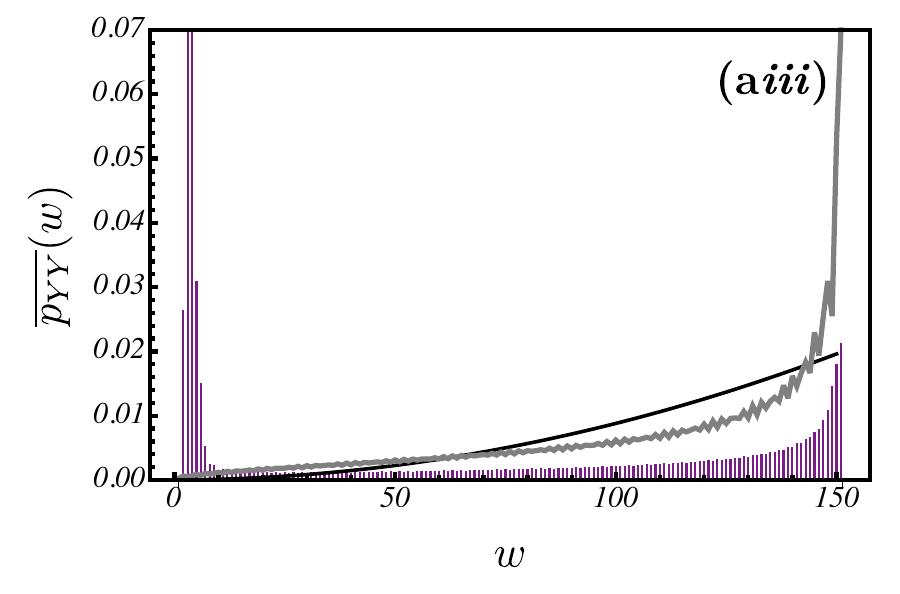}\\
\includegraphics[scale=0.375]{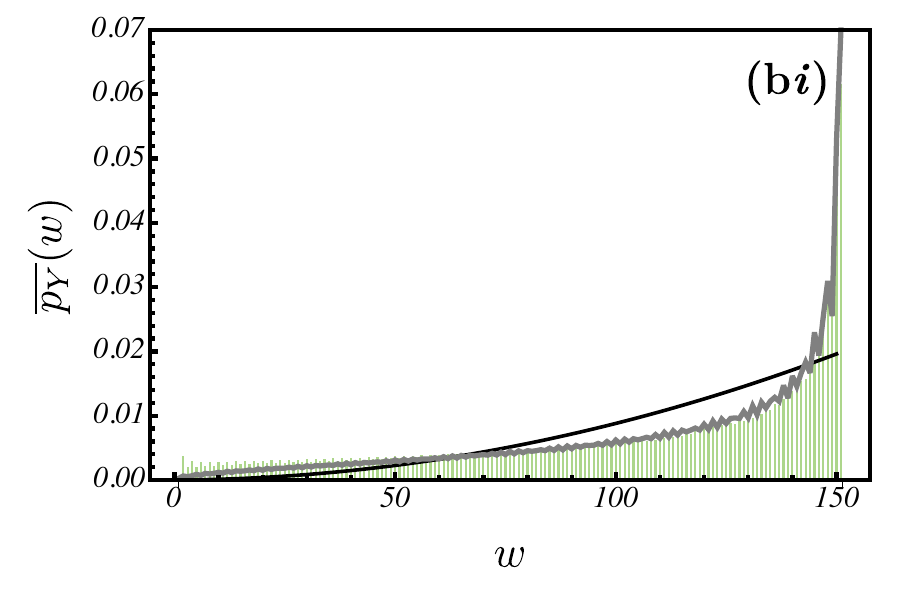}\quad
\includegraphics[scale=0.375]{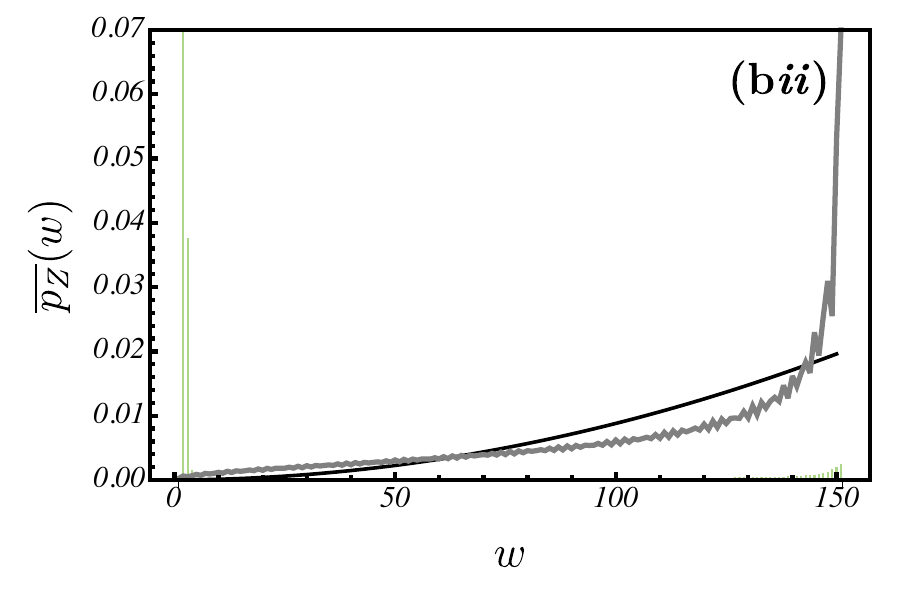}\quad
\includegraphics[scale=0.375]{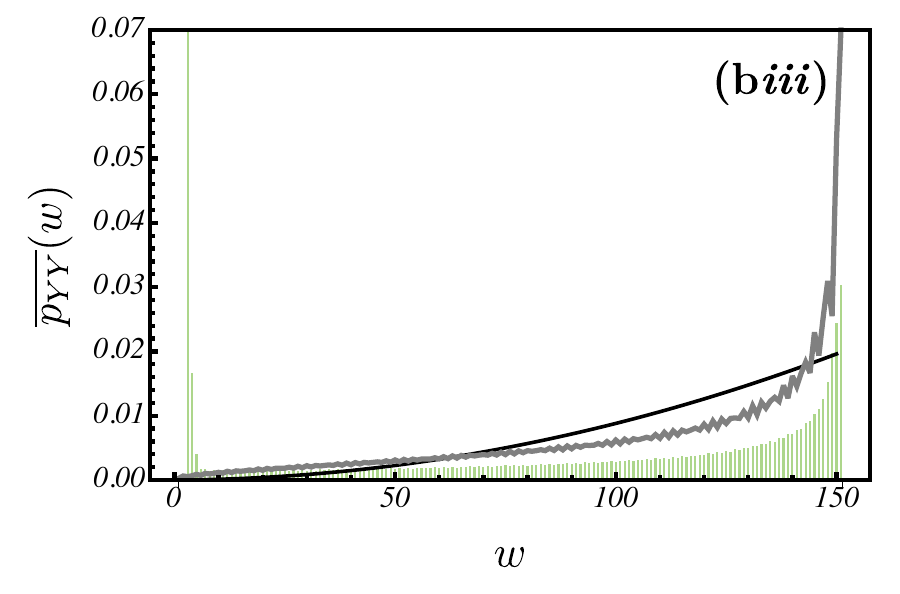}\\
\includegraphics[scale=0.375]{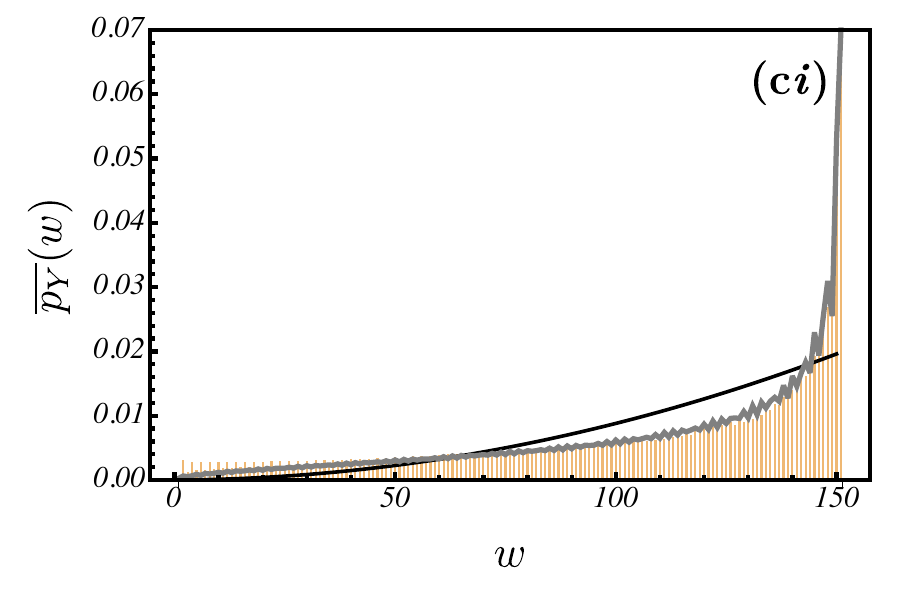}\quad
\includegraphics[scale=0.375]{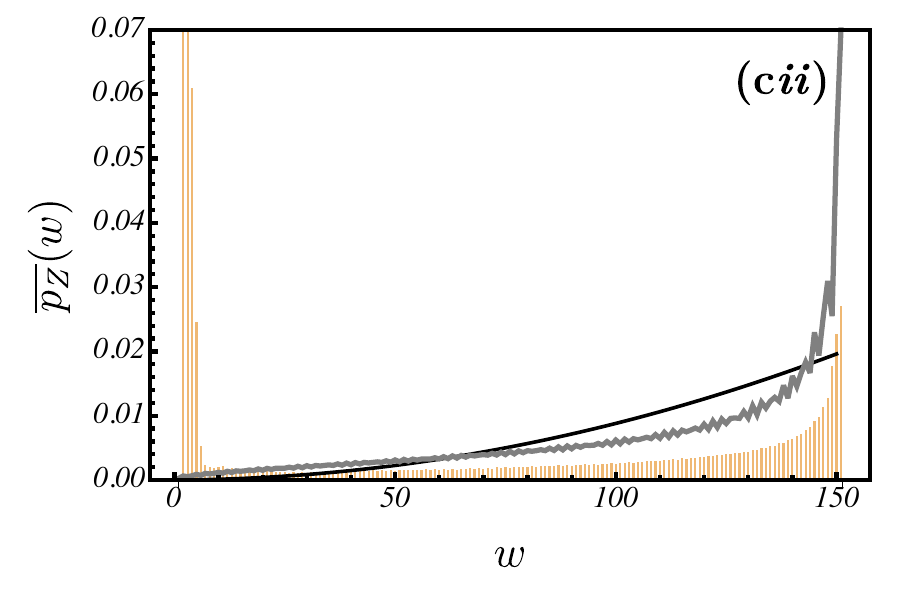}\quad
\includegraphics[scale=0.375]{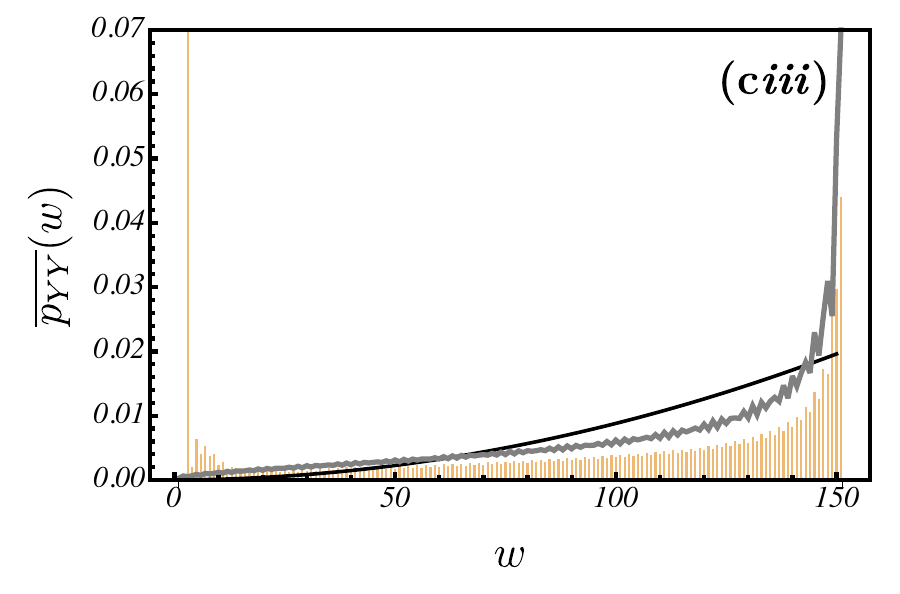}\\
\includegraphics[scale=0.375]{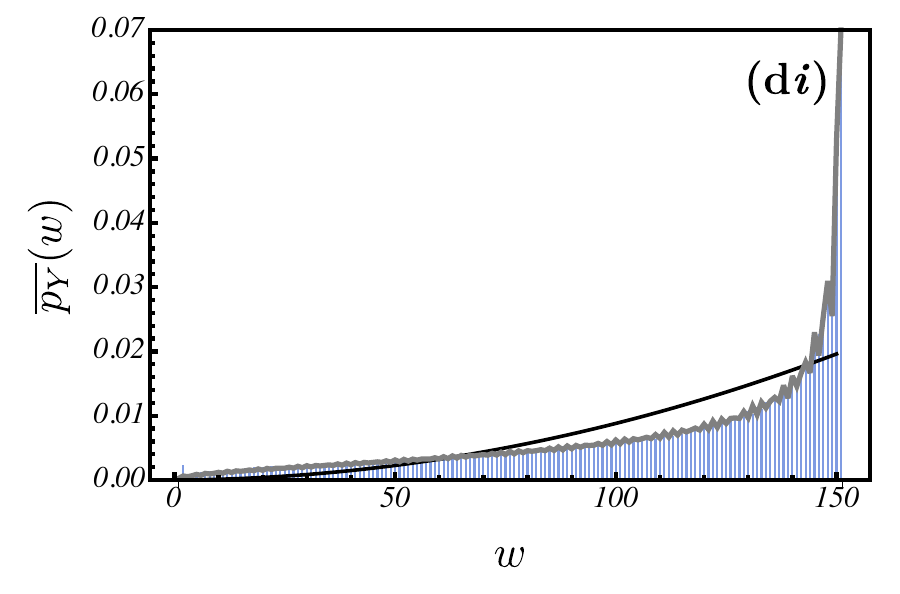}\quad
\includegraphics[scale=0.375]{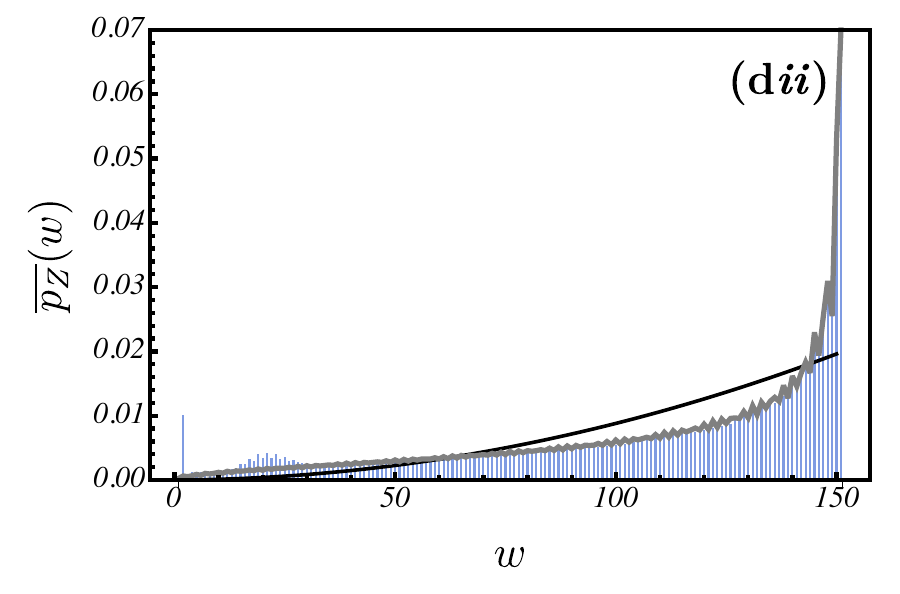}\quad
\includegraphics[scale=0.375]{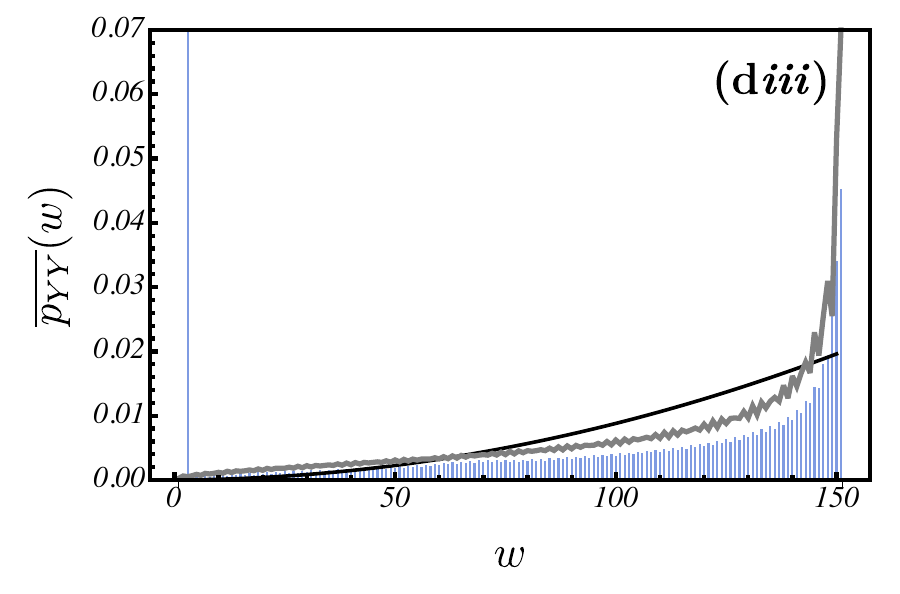}
\caption{Long-time-averaged Pauli-weight full counting statistics across the integrability-chaos crossover. The three columns correspond to initial operators $Y$, $Z$, and $YY$, respectively. The four rows correspond to Hamiltonian dynamics with  $h=1.25$, $J=0.67$ (first row), and Floquet dynamics with $h\tau=0.7$, $J\tau =0.1$ (second row), $h\tau=0.7$, $J\tau=0.3$ (third row), $h\tau=0.7$, $J\tau=1.1$ (fourth row). Floquet parameters are the same as in Fig.~\ref{fig:classical}, as highlighted by the color code.  In all cases, $N=150$. The black curves represent the naive maximum-entropy probability distribution in Eq.~\eqref{sec3:max_entropy_prob_distri}, and the gray curves the refined ergodic prediction $p^{S^*,\rm max}(w)$ in Eq.~\eqref{eq_refined_ergodic}.}
\label{sec4:fig3_nonint}
\end{figure*}

We now turn to the main objective of this paper, i.e., the study of long-time ergodicity properties of operator dynamics. While the  short-time spreading of the Pauli-weight distribution is compatible with an intuitive distinction between  integrable and chaotic behavior, see Fig.~\ref{fig:wavepacket}, we find that the long-time distributions challenge this intuition,  exhibiting  qualitative similarities.
 
 In Fig.~\ref{sec4:fig3_nonint}, we illustrate representative results of the long-time-averaged full counting statistics
\begin{equation}\label{LT_averaged_p}
  \overline{p_O}(w)=\left\{
\begin{aligned}
  & \lim_{T\to \infty} \frac1T\int_{0}^T \dd t \, p_O(w; t) \\
  &\lim_{M\to \infty} \frac1M\sum_{m=0}^{M-1}  p_O(w; m\tau) 
\end{aligned}
\right. ,
\end{equation} 
 where the  stroboscopic-time average of $\tau$-periodic Floquet dynamics (lower equation) reduces to  the continuous-time average of the Hamiltonian limit   (upper equation)  in the Trotter limit $\tau\to0$. We choose parameter values associated with DHS classical phase spaces with the following features, from top to bottom rows: \textit{i)} completely integrable; \textit{ii)} quasi-integrable (KAM regime), as in Fig.~\ref{fig:classical_KAM}; \textit{iii)} mixed, as in Fig.~\ref{fig:classical_mixed};   \textit{iv)} fully chaotic, as in Fig.~\ref{fig:classical_chaotic}. For comparison, we superimpose on the numerical results the maximum-entropy distribution, corresponding to the Pauli-weight full counting statistics of a random permutation-invariant operator,
\begin{equation}\label{sec3:max_entropy_prob_distri}
    p^{\rm max}(w)=\frac{\binom{w+2}{2}}{ \rm{dim} \; OTSS}=\frac{3(w+2)(w+1)}{(N+3)(N+2)(N+1)}\,,
\end{equation} 
with corresponding average Pauli weight
\begin{equation}\label{ergodic_distribution}
    w^{\rm max}=\sum_{w=0}^N w \, p^{\rm max}(w)=\frac{3N}{4}\, .
\end{equation}

The results in Fig.~\ref{sec4:fig3_nonint} show that for all parameter regimes, regardless of the strength of integrability breaking,  the long-time Pauli-weight distributions  systematically disagree with this naive maximum-entropy distribution.
In some cases, such as $O=Y$ (first column), the resulting distribution is essentially monotonically increasing and seemingly approaching a universal form, common to all parameter values, regardless of the dynamical regime.
Other operators such as $O=Z$ (second column) and $O=YY$ (third column) exhibit non-universal structure instead, such as a persistent peak at low weights, with a shape strongly dependent on the operator and on the parameters. These behaviors appear to stabilize as $N$ is increased; in particular, none of the distributions  converge to $p^{\rm max}(w)$ for large $N$.

We trace this discrepancy back to the existence of  conserved operators. In Sec.~\ref{subsubsec_spin_distr}, we already showed how the conservation of ${\bm{S}}^2$ constrains operator dynamics: the (stationary) probability distribution $p_O(S)$ of finite-weight operators across spin sectors in Eq.~\eqref{distribution_S} is highly non-ergodic, with an exponential concentration on the DHS sectors $S\propto \sqrt{N}$ for large $N$, regardless of the parameter values (see Fig.~\ref{fig:distribution_S} for an illustration). Spin conservation thus  prevents the time-evolving operator from effectively randomizing  over the OTSS, as a random DHS operator is very different from a random operator. This suggests a refined ergodic prediction, different from $p^{\rm max}(w)$, which takes into account the correct conserved spin distribution. In Appendix~\ref{app_q_distr}, we analytically derive the spin-resolved ergodic distribution $p^{S,\rm max}(w)$, obtained by uniformly averaging over operators belonging to the spin-$S$ sector. This calculation yields the formula
\begin{equation}
    p^{S,\rm max}(w)=\binom{N}{w}\sum_{j=0}^{w}(-1)^j\binom{w}{j}\,g_{N-w+j}(S)\, ,
    \label{eq_pSmax}
\end{equation}
with
\begin{align}
g_k(S)&=\frac{1}{2^k m_S^N}\sum_{T=\left(k \,\text{mod}\,2 \right)/2}^{k/2}\frac{(m_T^k)^2}{2T+1}\nonumber\\
&\quad\times\left[\binom{N-k}{\frac{N-k}{2}-|S-T|}-\binom{N-k}{\frac{N-k}{2}-S-T-1}\right] .
\label{eq_gk}
\end{align}
Interpreting the squared coefficients of an operator on the Pauli strings as a probability distribution, $g_k(S)$ is the probability, averaged over random operators in the spin-$S$ sector, that a Pauli string drawn from it carries the identity on $k$ given sites.

In Fig.~\ref{sec4:fig3_nonint}, we  overlay the resulting refined ergodic prediction 
\begin{align}\label{eq_refined_ergodic}
    p^{O,\rm max}(w)&=\sum_{S=\left(N\,\text{mod}\,2 \right)/2}^{N/2} p_O(S) \, p^{S,\rm max}(w) \nonumber\\
    &\approx   \, p^{S^*,\rm max}(w) \, ,
\end{align}
where $p_O(S)$ is the spin distribution in Eq.~\eqref{distribution_S}, which, as we discussed there, is always concentrated in DHS sectors for finite-weight operators $O$. This refined ergodic prediction is universal, in the sense that it does not depend on the  Hamiltonian or Floquet parameters, nor on the chosen initial operator. The long-time Pauli-weight statistics of the operator $O=Y$ (first column) agrees fairly well with this prediction; for $O=Z$ (second column),  a rough agreement is reached only in the chaotic dynamical regime; for $O=YY$ (third column), instead, no agreement is reached in any dynamical regime.

 The similarity in the shape of the tails across Fig.~\ref{sec4:fig3_nonint} strongly suggests that, in general, the long-time-averaged Pauli-weight distribution may be a statistical mixture of the refined ergodic distribution $p^{S^*,\rm max}(w)$ in Eq.~\eqref{eq_refined_ergodic} above, and a structured, non-universal distribution localized at low weights.    We expect  conserved operators to be responsible for these additional structures. As these operators do not change in time (by definition), finite overlaps with them give rise to time-independent  components of the Pauli-weight distribution. In particular,  large overlaps with low-weight conserved operators  give rise to a prominent low-weight peak.

With this intuition in mind, let us now examine the overlaps with conserved operators. We first observe that in the absence of accidental spectral degeneracies of $H$ (which is true for generic parameter values), every conserved operator must be Ising-even, i.e., $[O,H]=0 \implies [O,P]=0$.\footnote{\label{footnote:degeneracy}For every value of $J\neq0$, however, there will be an exponentially small quasi-degeneracy in spontaneously symmetry-broken eigenstates with large enough $S$, and, correspondingly, additional quasi-conserved Ising-odd operators (associated with an order parameter) for exponentially long times. We report on this in Appendix~\ref{app:X_data}.} Thus, Ising-odd operators such as $O=Y$ are guaranteed to be orthogonal to all conserved operators. This supports the  universality of the observed distribution  for such operators, as shown in the first column of Fig.~\ref{sec4:fig3_nonint}. In Sec.~\ref{app:infinite_time_average}, we will further elaborate on this universality by analyzing infinite-time averages and the associated  ``operator equilibrium ensembles''.

 Ising-even operators, instead, may have overlaps with conserved operators. For non-integrable dynamics, the only exact finite-weight  conserved operators are $\bm{S}^2$ and its powers. If the overlaps with the operators $\bm S^{2m}$, $m=0, 1,2,\dots$ are to be entirely responsible for the structures observed in the long-time  distributions, then operators with the same overlaps should exhibit the same long-time distribution as $N\to\infty$. In other words, according to the ergodic hypothesis, the ``operator equilibrium ensemble'' underlying long-time averages  should be fully parametrized by the overlaps  $\{|\dbraket{O}{\bm{S}^{2m}}|^2\}_{m=0,1,2,\dots}$. Integrable operator dynamics are further constrained by the conservation of $H$, hence the relevant  ``operator equilibrium ensemble'' for integrable dynamics   should be parametrized by the set of overlaps   $\{|\dbraket{O}{H^n \bm{S}^{2m}}|^2\}_{n,m=0,1,2,\dots}$ with arbitrary products of the (commuting) conserved operators. Since $O$ has small Pauli weight and the conserved operator $H^n \bm{S}^{2m}$ has Pauli weights $w\le 2n+2m$, the most relevant overlaps are expected to be the ones with  small $n,m\approx w_O$. The corresponding stationary components of $O$ are thus expected to  determine the persistent  peak of the time-evolving  Pauli-weight full counting statistics near the origin.

 The operators \textit{i)} $Y$, \textit{ii)} $Z$, \textit{iii)} $YY$ shown in the three columns of  Fig.~\ref{sec4:fig3_nonint} have overlaps with: \textit{i)} neither $H$ nor $\bm{S}^2$, nor any of their powers and products; \textit{ii)}  $H$, but no power of $\bm{S}^2$; \textit{iii)} $H^3$ and $\bm{S}^2$.
 In integrable dynamics, the three long-time distributions are thus all expected to be distinguishable: the distinct overlaps with the low-weight conserved operators give rise to distinct shapes of the low-weight peak. This is well confirmed by the data in the top row of Fig.~\ref{sec4:fig3_nonint}.
 In Floquet dynamics, however, in the absence of finite-weight conserved operators other than $\bm{S}^2$,  ergodicity would predict equal long-time distributions for $Y$ and $Z$. Data in the $(\mathrm{b}\textit{i})$, $(\mathrm{b}\textit{ii})$, $(\mathrm{c}\textit{i})$, $(\mathrm{c}\textit{ii})$, $(\mathrm{d}\textit{i})$, and $(\mathrm{d}\textit{ii})$ panels disprove this hypothesis, as the long-time Pauli-weight full counting statistics of $O=Z$ exhibits  structure. This phenomenology thus suggests the existence of an approximately conserved operator with finite average Pauli weight, which will be  analyzed in Sec.~\ref{sec:RP}.

\subsection{Infinite-time average}\label{app:infinite_time_average}

In this Subsection, we analyze infinite-time averages of  super-operator expectation values. This naturally leads us to a notion of \textit{block-diagonal ensemble} describing the long-time Pauli-weight full counting statistics of Heisenberg-picture operator dynamics. As we shall see, this ensemble allows us to crisply disentangle universal and non-universal components of the distribution.

Compared to the standard derivation of a diagonal ensemble for infinite-time averages of operators in conventional Schr\"odinger-picture state dynamics~\cite{vonNeumann1929,Rigol2008}, the main difference is that the generators of operator dynamics have a highly degenerate eigenvalue: $\lambda=0$ for the super-Hamiltonian $\hat H$, and $\lambda=1$ for the Floquet super-operator $\hat F$, as described in detail in Sec.~\ref{subsec_eigenoperators}. The off-diagonal terms in this degenerate eigenspace thus survive infinite-time averaging, analogously to coherences between degenerate eigenstates in conventional state dynamics. For operator dynamics, this systematic contribution to the infinite-time average can be interpreted as the operator projection  onto the algebra of conserved operators.

Focusing for definiteness on the time-independent Hamiltonian case, we consider the time-evolving expectation value of an arbitrary super-operator $\hat A$,
\begin{equation}
    \begin{split}
\dbra{O_t} \hat A \dket{O_t}
    =& \sum_{S, M, M'} \sum_{\Sbar, \Mbar, \Mbar'} \dbraket{O}{E^{\Sbar}_{\Mbar\Mbar'}} \dbraket{E^{S}_{M M'}}{O} \\ 
& \times\dbra{E^{\Sbar}_{\Mbar \Mbar'}} \hat A \dket{E^{S}_{M M'}}e^{-\imath (E^{S}_{M M'}-E^{\Sbar}_{\Mbar \Mbar'}) t} \, .
\end{split}
\end{equation}
Assuming no degeneracies in the single-spin spectra~$E^S_{MM'}$, two kinds of terms survive infinite-time averaging,
\begin{multline}
\label{appI_transit}
   \overline{\dbra{O_t} \hat A \dket{O_t}} = \sum_{S, M \neq M'}\big\lvert\dbraket{O}{E^{ S}_{ M  M'}} \big\rvert^2 
\dbra{E^{ S}_{ M M'}} \hat A \dket{E^{ S}_{ M M'}} \\
 + \sum_{S, \Sbar, M, \Mbar}\dbraket{O}{E^{ \Sbar}_{ \Mbar  \Mbar}} \dbraket{E^{  S}_{  M   M}}{O}
\dbra{E^{ \Sbar}_{ \Mbar \Mbar}} \hat A \dket{E^{ S}_{ M M}} \, .
\end{multline}
The first line represents the analog of the conventional diagonal ensemble. The second line, instead, represents the full (diagonal plus off-diagonal) contribution of the degenerate super-Hamiltonian kernel. An analogous splitting is found for periodically driven dynamics.

Equation~\eqref{appI_transit} can be more compactly written as
\begin{equation}
\label{eq_longtimeav_splitting}
\begin{split}
    \overline{\dbra{O_t} \hat A \dket{O_t}} 
    = & \sum_{S, M \neq M'}
\big\lvert\dbraket{O}{E^{ S}_{ M  M'}} \big\rvert^2 
\dbra{E^{ S}_{ M M'}} \hat A \dket{E^{ S}_{ M M'}}
\\
& \quad+ 
\dbra{O} 
\hat \Pi_{\rm kernel} \hat A \hat \Pi_{\rm kernel}
\dket{O}\, ,
\end{split}
\end{equation}
where $\hat \Pi_{\rm kernel}= \sum_{S,M} \dket{E^S_{MM}} \dbra{E^S_{MM}}$ is the projection super-operator onto the super-Hamiltonian kernel, i.e., onto the commutant algebra of $H$  (see Sec.~\ref{subsubsec_kernel}),
\begin{equation}
   \hat\Pi_{\rm kernel} \dket{O} = \dket{O} \quad \iff \quad [O,H]=0 \, .  
\end{equation}
Thus, the kernel contribution is nothing but the component of the initial operator on the subspace of conserved operators,
\begin{align}
&\dket{O_{\rm cons}} = \hat \Pi_{\rm kernel}
\dket{O} \, , \nonumber \\
&\dket{O_{\rm non-cons}} = (\hat\openone-\hat\Pi_{\rm kernel})
\dket{O}
\, ,
\end{align}
with $\hat \openone - \hat \Pi_{\rm kernel}= \sum_{S,M\neq M'} \dket{E^S_{MM'}} \dbra{E^S_{MM'}}$. (We note that a similar decomposition was exploited in Ref.~\cite{khemani2018operator}.)

The long-time-averaged Pauli-weight full counting statistics in Eq.~\eqref{LT_averaged_p} is obtained by setting $\hat A = \hat \Pi_w$. It can thus be split into a diagonal-ensemble  and a kernel-block contribution, 
\begin{equation}
    \overline{p_{O}}(w) = \overline{\dbra{O_t} \hat \Pi_w \dket{O_t}} =  p_{O,\rm non-cons}(w)+p_{O,\rm cons}(w) \, ,
\end{equation}
as given by Eq.~\eqref{eq_longtimeav_splitting}.
Since, for a finite-weight initial operator $O$, the matrix elements
\begin{equation}
\begin{split}
    \big\lvert\dbraket{O}{E^{ S}_{ M  M'}} \big\rvert^2
    &= \frac{m^N_S} {2^N}   \big\lvert \bra{S,\kappa;M} O \ket{S,\kappa;M'} \big\rvert^2\\
    &\equiv \frac{m^N_S} {2^N}   \lvert O^S_{MM'}\rvert^2\, , 
    \end{split}
\end{equation} 
concentrate in the DHS sectors $S\approx S^*(N)$ exponentially in $N$, cf. Fig.~\ref{fig:distribution_S}, it is natural to conjecture that 
\begin{align}
    &p_{O,\rm non-cons}(w) \nonumber \\
    &= \sum_{S, M \neq M'}
\big\lvert\dbraket{O}{E^{ S}_{ M  M'}} \big\rvert^2 
\dbra{E^{ S}_{ M M'}} \hat \Pi_w \dket{E^{ S}_{ M M'}}\nonumber \\
    & \approx \dbraket{O_{\rm non-cons}}{O_{\rm non-cons}} \; q(w)\, ,
\end{align}
i.e., that $ p_{O,\rm non-cons}(w)$ depends on the initial operator only through an overall normalization factor, with the normalized universal distribution $q(w)\approx \dbra{E^{ S^*}_{ M M'}} \hat \Pi_w \dket{E^{ S^*}_{ M M'}}$ representing the typical Pauli-weight distribution of an off-diagonal DHS eigenoperator. On the other hand, 
  \begin{equation}
      p_{O,\rm cons}(w) = \dbra{O_{\rm cons}} \hat \Pi_w \dket{O_{\rm cons}} 
  \end{equation}
   will carry  all the non-universal initial-operator-dependent features induced by the conservation laws, such as  low-weight peaks.  

\begin{figure}
\includegraphics[scale=0.375]{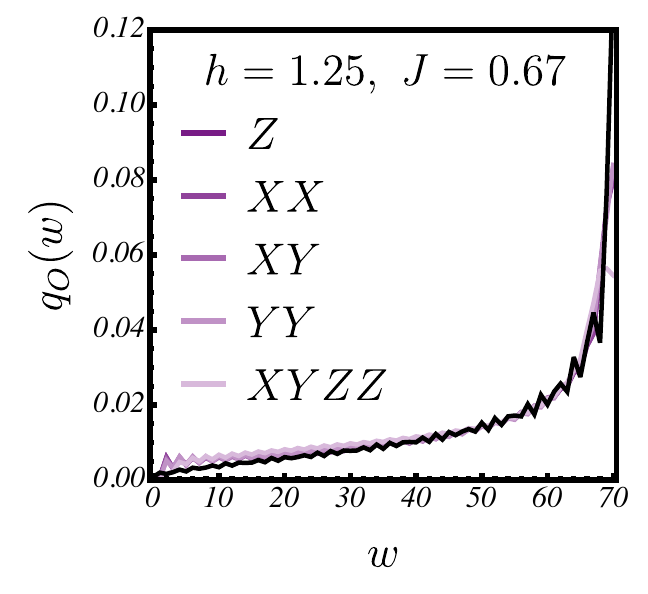}\quad
\includegraphics[scale=0.375]{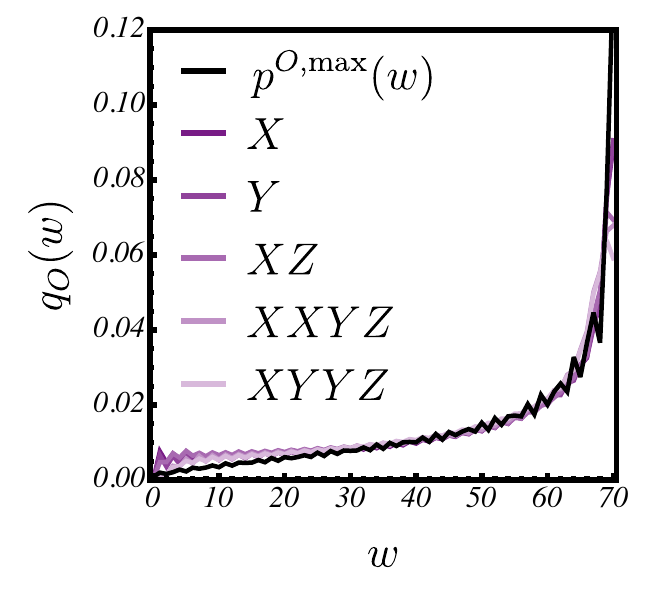}\\
\includegraphics[scale=0.375]{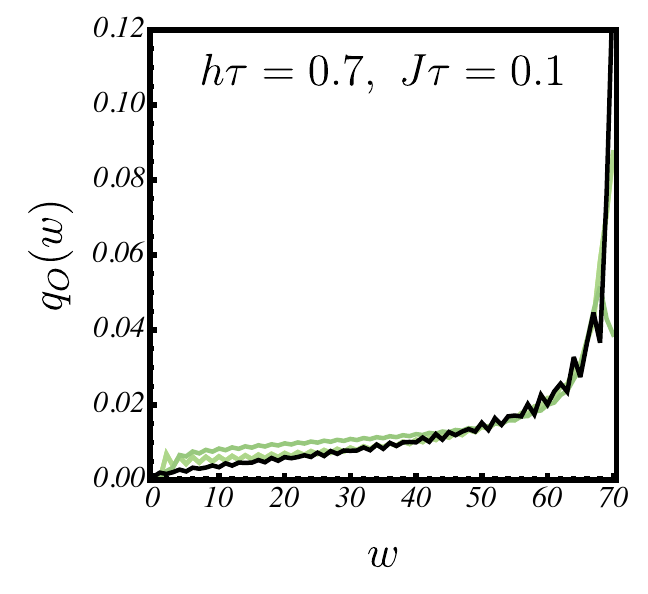}\quad
\includegraphics[scale=0.375]{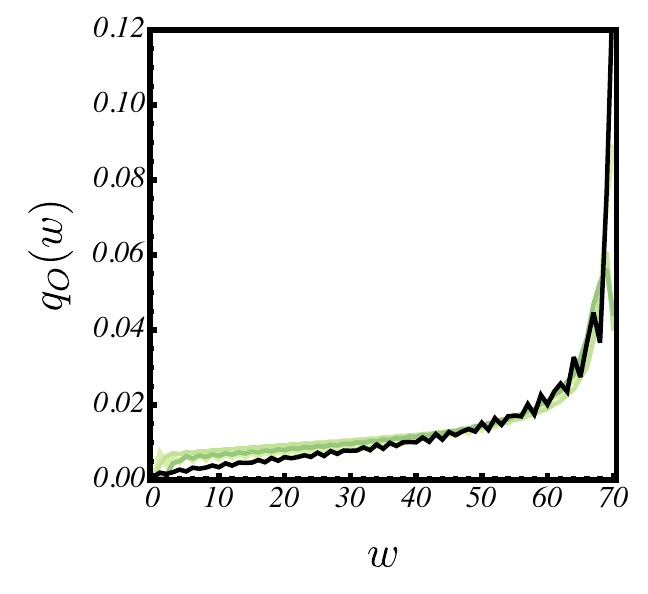}\\
\includegraphics[scale=0.375]{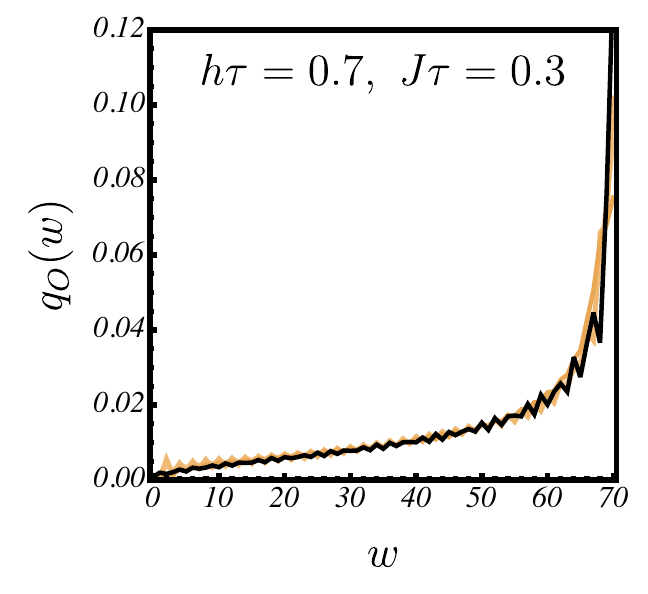}\quad
\includegraphics[scale=0.375]{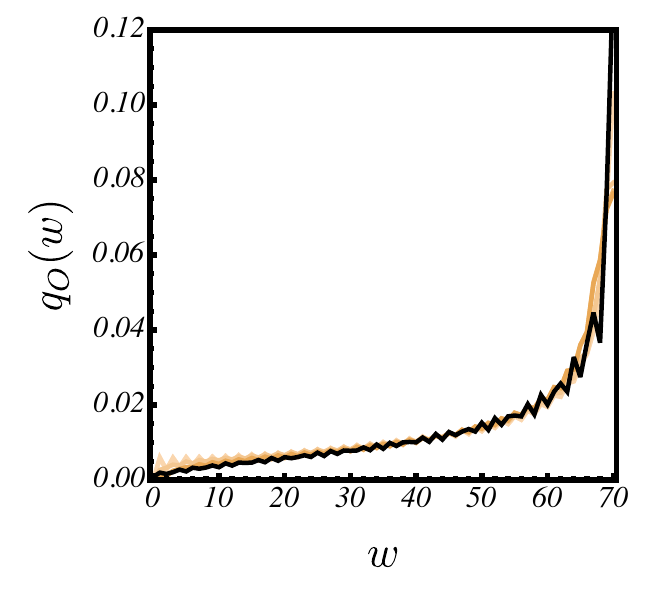}\\
\includegraphics[scale=0.375]{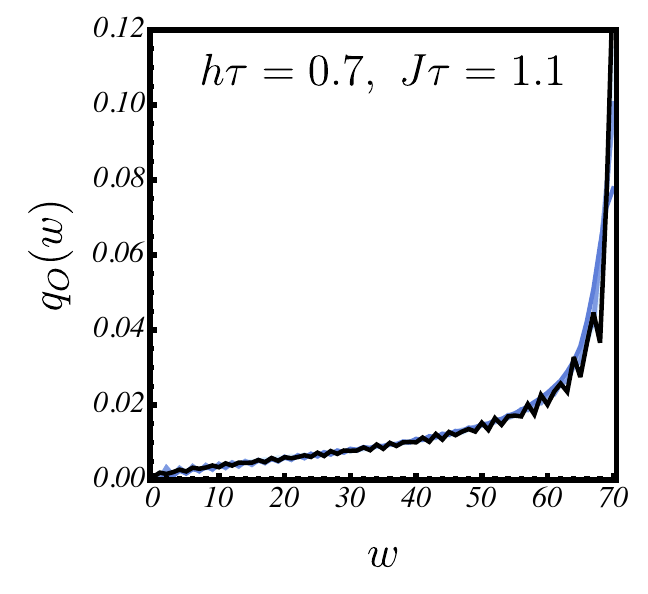}\quad
\includegraphics[scale=0.375]{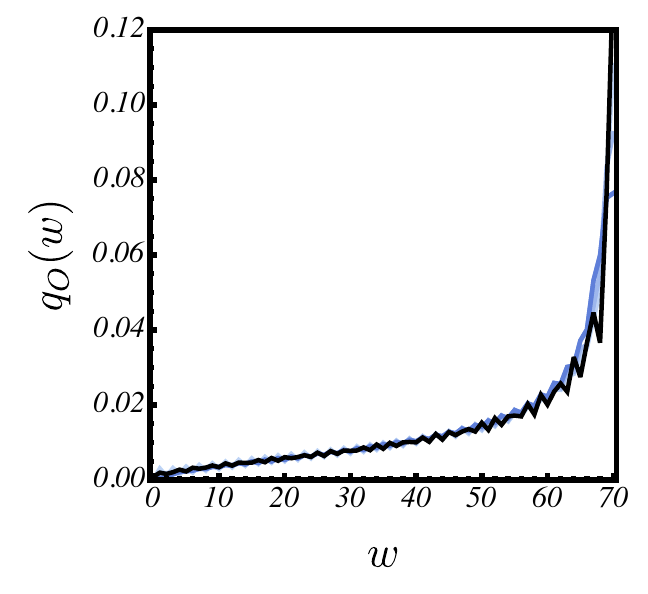}
\caption{
Scaled non-conserved components of the infinite-time-averaged Pauli-weight distributions $q_O(w)$, defined in Eq.~\eqref{eq_q_O}, for various Ising-even (left column) and Ising-odd (right column) operators, for $N=70$. For the latter, in particular, $q_O(w)=\overline{p_O}(w)$ as $\hat \Pi_{\rm kernel}\dket{O}=0$.  All the curves across the different panels exhibit an excellent collapse onto a universal distribution (except for the low- and high-weight ends of the distributions). This universal distribution coincides with the refined ergodic prediction in Eq.~\eqref{eq_refined_ergodic}, $q_O(w)=p^{O,\rm{max}}(w)\approx   \, p^{S^*,\rm max}(w)$, as shown by the overlaid black curves.}
\label{fig_q_distr}
\end{figure}

In Fig.~\ref{fig_q_distr}, we test our conjecture of universality for the non-conserved component of the infinite-time distribution.
We define the quantity
\begin{equation}
   \label{eq_q_O} q_O(w)=\frac{p_{O,\rm non-cons}(w)}{\dbraket{O_{\rm non-cons}}{O_{\rm non-cons}}}\, ,
\end{equation}
and compute it for various Ising-even (left column) and Ising-odd (right column) operators, with the rows and color codes corresponding to the parameter values as in Fig.~\ref{sec4:fig3_nonint}. We find a remarkable collapse of all the computed curves for $N$ as low as $70$.
Correspondingly, we find that the component $p_{O,\rm cons}(w)$ of the distribution is non-universal and significantly non-vanishing only at low weights for Ising-even operators, while for Ising-odd operators $p_{O,\rm cons}(w)\equiv 0$ (not shown).
These findings thus conclusively support our understanding of the long-time Pauli-weight full counting statistics, and allow us to identify the emergent universal distribution as $q_O(w)=p^{O,\rm{max}}(w)$ given by Eq.~\eqref{eq_refined_ergodic}.

\subsection{Ruelle--Pollicott resonance spectrum and approximately conserved operators}
\label{sec:RP}

\begin{figure*}
\includegraphics[scale=0.375]{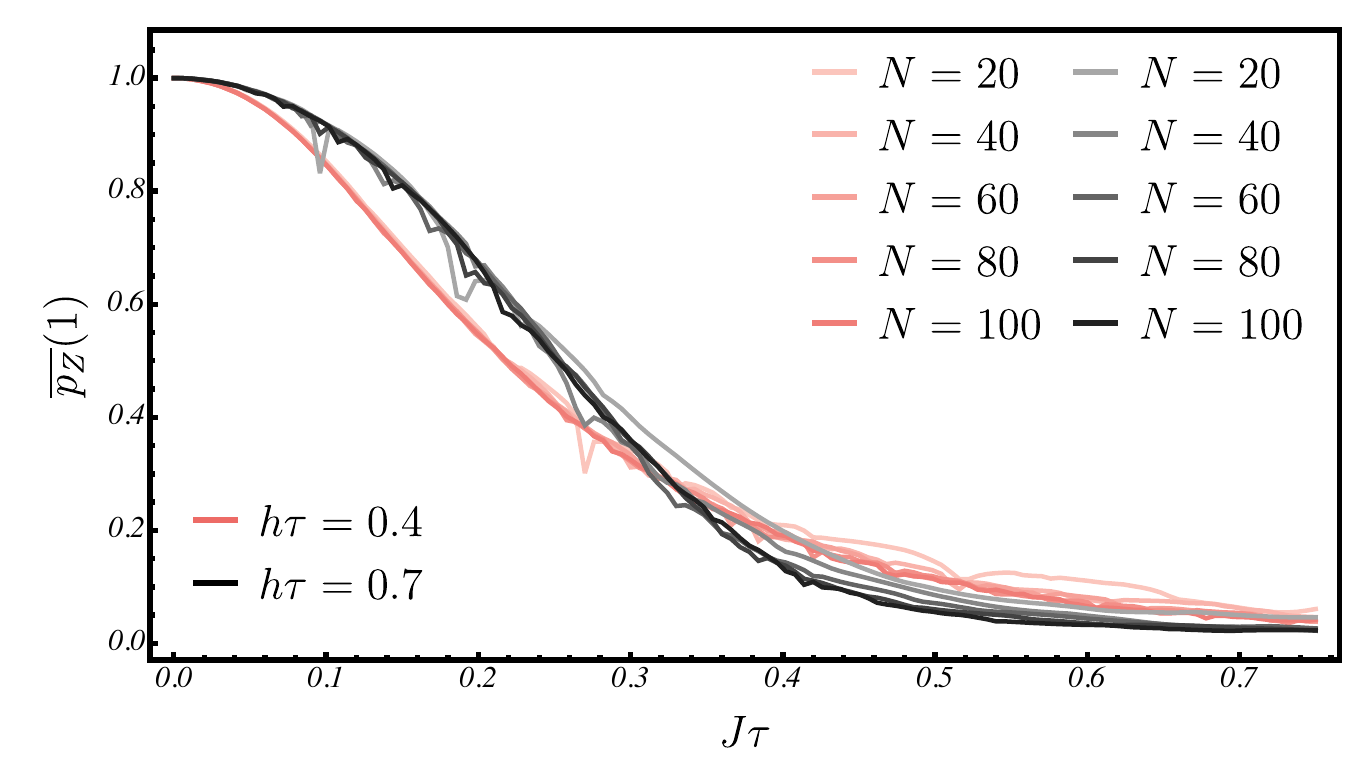}\quad
\includegraphics[scale=0.375]{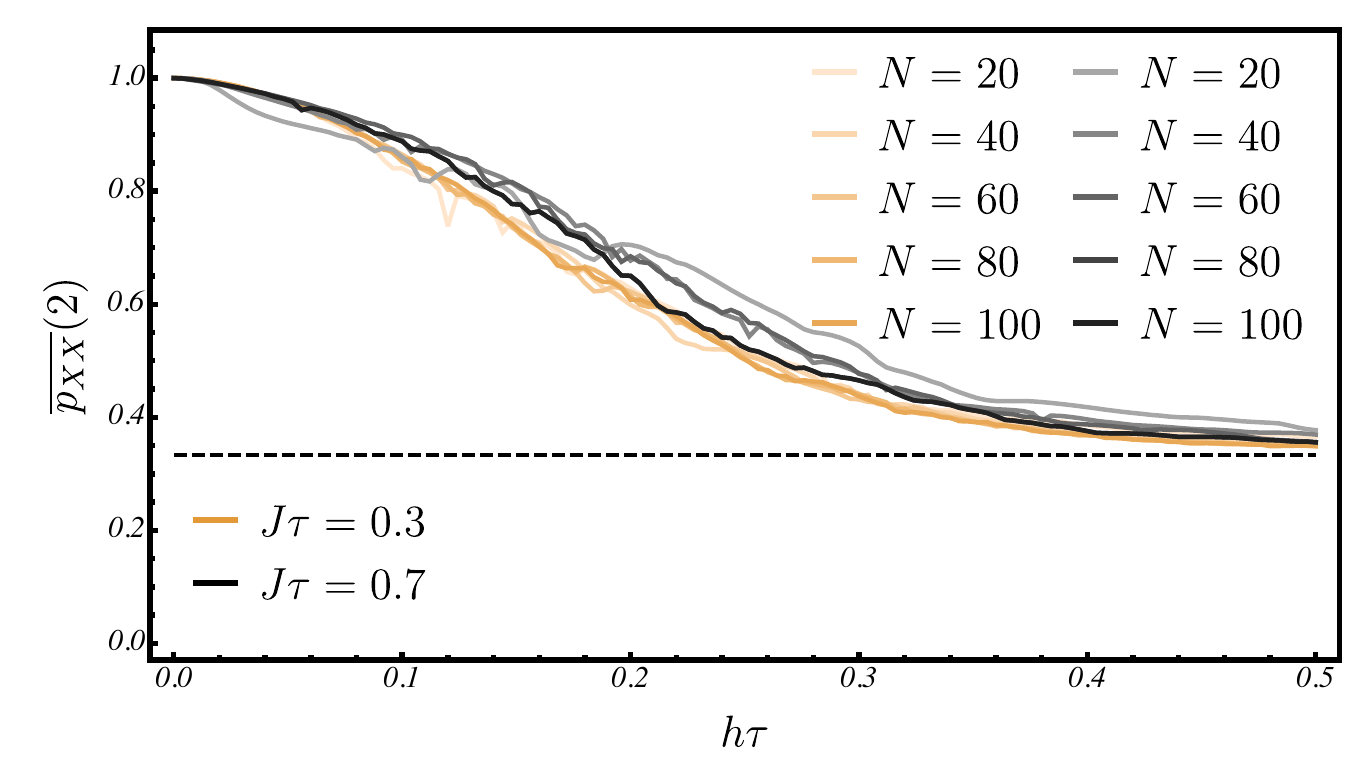}
\caption{Infinite-time-averaged full counting statistics of the operators $Z$ and $XX$ on low Pauli-weight components, for various system sizes as a function of the parameters $J\tau$ and $h\tau$. When $J=0$ or $h=0$, the operator $Z$ or $XX$ is exactly conserved, respectively. For large $J\tau$ or $h\tau$, the probabilities are found to approach $0$ and $1/3$, respectively (horizontal dashed black line), reflecting the overlaps with the exact conserved  operators $\bm{S}^{2m}$. For weak-to-intermediate integrability breaking, the probability of the time-averaged operators on low Pauli-weight components is clearly found to stay finite as $N\to\infty$, indicating a breakdown of operator-dynamics ergodicity.}
\label{fig:weak_integrability_breaking} 
\end{figure*}

\begin{figure*}
\includegraphics[scale=0.375]{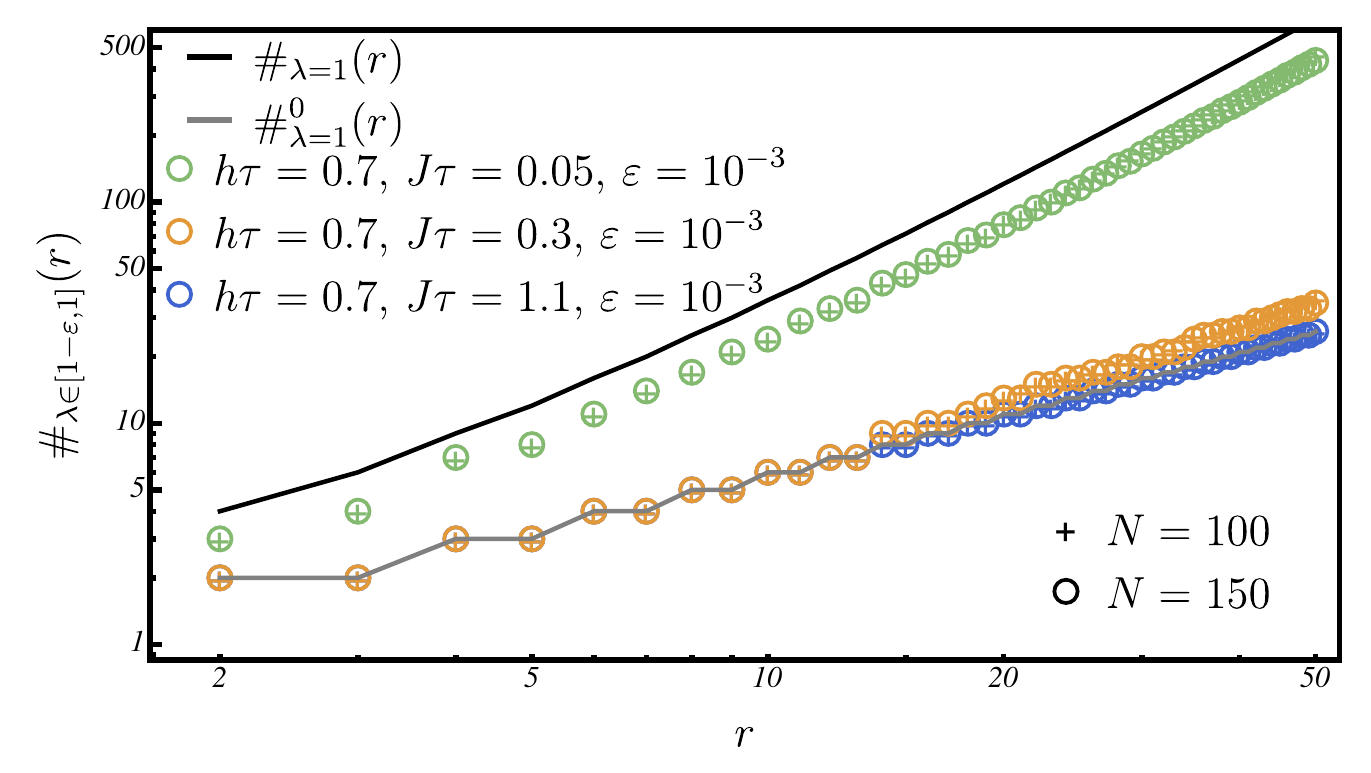}\quad
\includegraphics[scale=0.375]{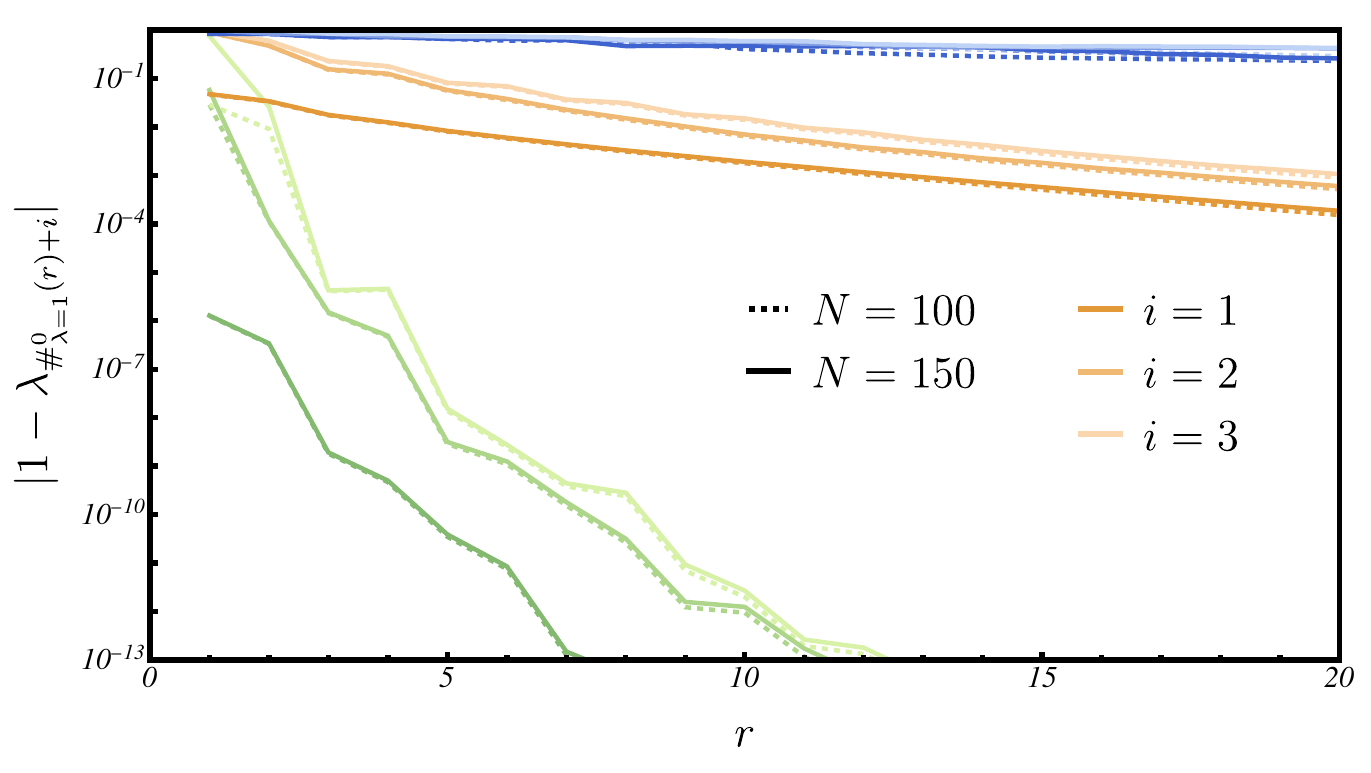}
\caption{Left panel: number of eigenvalues of the truncated Floquet super-operator $\hat{F}_r$  contained within the interval $[1-\varepsilon,1]$ ($\varepsilon=10^{-3}$) as a function of the truncation $r$, plotted for various parameter values within the weak-integrability-breaking regime, for $N=100$ and $N=150$. All eigenvalues within this interval are real and positive. The black curve denotes the exact  degeneracy $\#_{\lambda=1}(r)$ at the integrable limit, while the gray curve indicates the baseline degeneracy $\#^0_{\lambda=1}(r)$ in the chaotic regime where only the Casimir operator remains strictly conserved. Right panel: cutoff dependence of the first three non-trivial leading eigenvalues.}
\label{fig:number_eignevalues} 
\end{figure*}

Figure~\ref{sec4:fig3_nonint} unambiguously demonstrates  a systematic violation of the naive operator ergodic hypothesis for initially small Ising-even operators averaged over long-time Heisenberg-picture evolution. Figure~\ref{fig:weak_integrability_breaking} demonstrates, even more sharply and systematically, the persistence of an operator-dependent low-weight peak at long times as $N\to\infty$ for such operators. For fixed $h\tau$ (left panel) or $J\tau$ (right panel), we plot as a function of $J\tau$ and $h\tau$, respectively, the long-time Pauli-weight-$1$ and -$2$ probabilities, i.e., $\overline{p_O}(w=1,2)$, for relevant initial Pauli-weight-$1$ (left panel) and -$2$ (right panel) operators $O$. Data clearly show that these probabilities remain finite as $N\to\infty$ for weak-to-intermediate integrability breaking. Altogether, this phenomenology strongly suggests the existence of a non-trivial  conserved operator with significant weight on the Pauli string $XX$ for small $h$ and on $Z$ for small $J$, corresponding to deformations of the Hamiltonian in the integrable limits.

To investigate this further, we have analyzed the spectrum of \textit{Ruelle--Pollicott resonances}~\cite{Ruelle,Pollicott,manderfeld2001classical,prosen2004ruelle,znidaric2024momentum} across parameter space. Namely, we have studied the asymptotic spectrum of a non-unitary propagator truncated to finite Pauli weights $\le r$, where the limit $r\to\infty$ is taken {after} the limit $N\to\infty$. Formally, the truncated Floquet super-operator $\hat F_r$ with cutoff $r$ is defined by
\begin{equation}
    \hat F_r = \lim_{N\to\infty} \hat \Pi_{\le r} \hat F \hat \Pi_{\le r}\,,
\end{equation}
where $\hat \Pi_{\le r}$ is the projection onto the operator subspace spanned by Pauli strings with weight no larger than $r$.\footnote{As commented below Eq.~\eqref{sec2:super_HamiltonianH}, this order of limits produces a well-defined matrix.} This linear map is contracting, $ \lVert \hat F_r \dket{O} \rVert \le \lVert \dket{O} \rVert $. Its spectrum thus lies within the unit circle, and $\lambda=1$ is always the leading eigenvalue, as the identity operator satisfies $w_{\openone}=0$ and   $\hat F \dket{\openone} = \dket{\openone}$. 

Asymptotically for $r\to\infty$, the $\lambda=1$ eigenspace coincides with the algebra of \textit{finite-weight}  conserved operators of $\hat F$. To see this, note that for finite $r$, only the conserved operators of $\hat F$ with Pauli weight no larger than $r$ appear as exact $\lambda=1$ eigenoperators, e.g., the operators $\bm{S}^{2m}$ with $m = 0,1,\dots, \lfloor r/2 \rfloor$. A conserved operator $Q$ with finite average Pauli weight but having a non-trivial distribution tail is instead expected to be associated with a \textit{gapped} eigenoperator $Q_r$ of $\hat F_r$, with eigenvalue $|\lambda_{Q_r}|<1$. Its decay rate $-\log |\lambda_{Q_r}|$ reflects the leakage of the finite-$r$ cut-off operator tail under time evolution. If the tail decays rapidly enough for large Pauli weights, we expect $\lim_{r\to\infty}\lambda_{Q_r} = 1$. On the other hand, a conserved operator having a broad extensive (non-decaying) Pauli-weight distribution is expected to have no bearing at all on the leading-eigenvalue spectrum of $\hat F_r$. Thus, analyzing the behavior of the leading eigenvalues of $\hat F_r$ for increasing $r$, we extract information on the slowest operators with finite Pauli weight and, in particular, on the non-trivial finite-weight conserved operators which constrain long-time operator dynamics as discussed above.

For non-integrable dynamics, we expect the weight-$2$ operator $\bm{S}^2$ and its integer powers to be the only finite-weight conserved operators. Hence, the $\lambda=1$ eigenspace of $\hat{F}_r$ is expected to have exact degeneracy  $\#^0_{\lambda=1}(r)=\lfloor r/2 \rfloor+1$.
In integrable dynamics, instead,
the Hamiltonian $H$ is also conserved, along with $\bm{S}^2$ and all products of their integer powers. For a weight-$1$ Hamiltonian (e.g., the $J=0$ limit of $F$), the exact degeneracy thus becomes  
\begin{equation}\label{formula_number}
    \#_{\lambda=1}(r) = 
    \left\{ 
    \begin{array}{ll}
       (r+2)^2/4\, , & r \text{ even} \\ 
        (r+1)(r+3) / 4\, , & r \text{ odd} 
    \end{array} \right. .
\end{equation}
In the presence of a non-trivial  conserved operator $Q$ with a tail, thus, we expect to see a number $\# \sim c r^2$ of eigenvalues approaching $\lambda=1$ for large $r$; the positive coefficient $c$ is equal to $1/4$ if $Q$ has Pauli weight $w_Q=1$ [cf. Eq.~\eqref{formula_number} above] and it decreases for larger average Pauli weight $w_Q$.

In Fig.~\ref{fig:number_eignevalues}, we show the results of our analysis. The left panel displays the number of eigenvalues of $\hat{F}_r$ with magnitude within the interval $[1-\varepsilon, 1]$ (in all the cases we have examined, the leading eigenvalues are all real and positive). For weak integrability breaking, this count shows a clear quadratic scaling with $r$. The right panel illustrates an apparent exponential convergence of these leading eigenvalues toward $\lambda=1$ as the truncation cutoff $r$ is increased. These findings are the hallmark  of an approximately conserved  operator $Q$ with finite average Pauli weight and a rapidly decaying tail on large weights. On the other hand, for stronger integrability breaking, we find a linearly scaling count and no clear sign of convergence to $1$ of the leading eigenvalues, suggesting that no conserved operators other than $\bm{S}^2$ exist. Such an operator $Q$ underpins our observations of a parameter- and operator-dependent persistent  peak in the Pauli-weight full counting statistics in Figs.~\ref{sec4:fig3_nonint} and~\ref{fig:weak_integrability_breaking}.

We note that the existence of an \textit{exact} finite-weight conserved operator $Q$ would imply strict integrability of the dynamics. Semiclassical intuition from Fig.~\ref{fig:classical} suggests, instead, that operator dynamics breaks both strict integrability and ergodicity, in agreement with a DHS KAM scenario. In the weak-integrability-breaking regime, $Q$ represents an effective Floquet Hamiltonian~\cite{Kuwahara2016,abanin2017effective,olsacher2022digital}, which can be approximated as a perturbative series in the integrability-breaking parameter. As we reviewed above, this series is widely conjectured to have an asymptotic character and to eventually diverge. For intermediate integrability breaking, we have indeed found preliminary numerical signatures compatible with this  asymptotic character in our explorations, in the form of a ``resurgence'' of the Pauli-weight tail of $Q_r$ and a persistent nonzero gap $1-\lambda_{Q_r}$ for large enough $r$. Even though we have not found such signatures for weak integrability breaking, we believe that they would eventually appear upon pushing $r$ and $N$ beyond the limits of our numerics. Our observations thus qualify $Q$ as an \textit{approximately} conserved finite-weight operator. The breakdown of ergodicity in operator dynamics is fully compatible with the eventual divergence of $Q$ and the absence of strict integrability. 

\section{Conclusion and outlook}
\label{sec:outlook}

In this work, we have developed an approach for analyzing operator dynamics in quantum spin-$1/2$ systems with uniform all-to-all static or time-dependent interactions, leveraging full permutational symmetry.
We have used this approach to study operator dynamics in the kicked fully-connected Ising (or kicked LMG) model. We have then investigated how the integrability-chaos crossover of this model affects the short-time mean growth and the long-time-averaged full distribution of the Pauli weight of generic initially few-body operators.

First, we have confirmed, as well as numerically extended to chaotic systems, the (non-universal) short-time super-exponential growth of the operator support reported in Ref.~\cite{qi2023surprises} by Qi et al. 
We then investigated the long-time-averaged distributions of operator support size for various initial finite-support operators, across the integrability-chaos crossover in the deep Hilbert space. We have elucidated the structure and properties of such distributions, which generally feature a universal ergodic component that we computed analytically, as well as additional components associated with non-ergodicity. We have finally shown that the latter can be associated with an approximately conserved finite-weight operator, which we identified via the quantum Ruelle--Pollicott spectrum.

To the best of our knowledge, the relation between non-ergodic  dynamics and quantum Ruelle--Pollicott resonances has so far been studied only for a single-particle model (the kicked top)~\cite{Joachim_Weber_2001}. The exact relation between the traditional phase-space blurring approach and operator-support truncation, in particular, remains to be clarified. Our findings motivate further systematic studies in this direction, including many-body systems with local interactions and weaker forms of ergodicity breaking.
A further natural extension of this work would be to apply our approach to operator dynamics in permutation-invariant quantum spin-$s$ systems with $s>1/2$, or spin systems collectively coupled to bosonic modes. These systems generically feature quantum chaos even in the static (undriven) setting~\cite{emary2003chaos,mori2017classical,lewis2021characterizing,villasenor2024classical}; furthermore, for $s>1/2$, conservation of the collective spin length $S$ does not follow from permutation symmetry, potentially leading to a non-trivial extension of the scenario we put forward here.
Finally, we plan to generalize the approach and results of this work to experimentally relevant models with weakly broken permutation invariance, including \textit{strong long-range} interactions~\cite{defenu2023out,mori2019pretermalization,lerose2020origin,russomanno2021quantum,defenu2021metastability,lerose2025theory,sriram2026fragmented,w12m-9f2s}, short-range perturbations~\cite{niederle2016ultracold,landig2016quantum,blass2018quantum,lerose2019impact,vzunkovivc2024mean,tt11-vcpr}, and inhomogeneous or disordered fields~\cite{bentsen2019integrable,davis2020protecting}, by extending to operator space the techniques developed for conventional state dynamics. 

\section*{Data availability statement} 

The data and code supporting the findings of this study are openly available on GitHub (\url{https://github.com/nicolasdero/OperatorSpreadingLMG}) and are archived on Zenodo \cite{OperatorSpreadingLMG_zenodo}.

\section*{Acknowledgements}
N.D.R. is supported by the Swiss National Science Foundation (SNSF) through Project Grant No.~215300. N.D.R. also thanks the SNSF for support through Project Grant No.~202106 during the start of his PhD at the University of Geneva.
A.L.~is supported by the Flemish Research Foundation (FWO) through an Odysseus Grant (project G0ASY25N). 

Some of the numerical computations for this
work were performed using the Baobab HPC service at the University of Geneva.

The derivation of the spin-resolved ergodic distribution in Appendix~\ref{app_q_distr} was obtained with the assistance of AI tools. The authors retain full responsibility for its correctness.  

\appendix

\section{Deep Hilbert space}
\label{app:deep_hilbert_space}

\begin{figure*}
    \centering
    \includegraphics[scale=0.375]{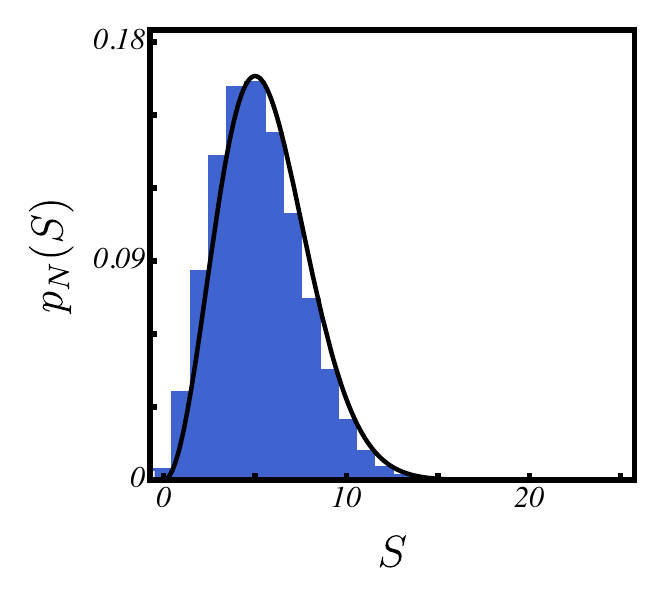}\quad
    \includegraphics[scale=0.375]{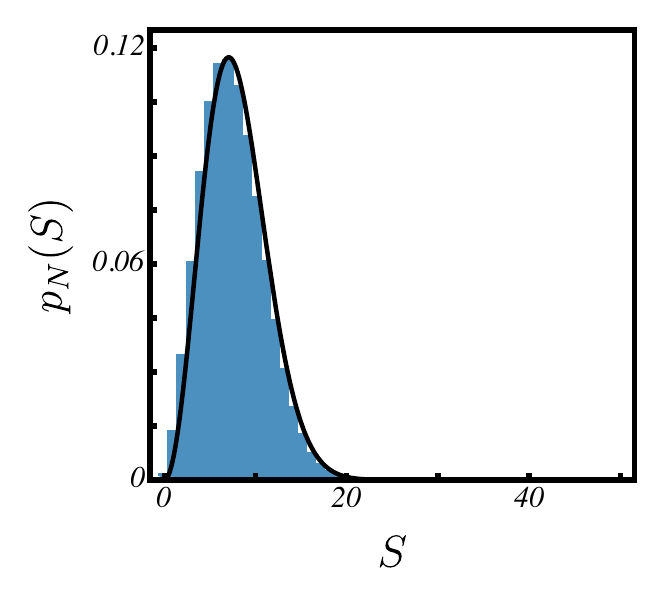}\quad
    \includegraphics[scale=0.375]{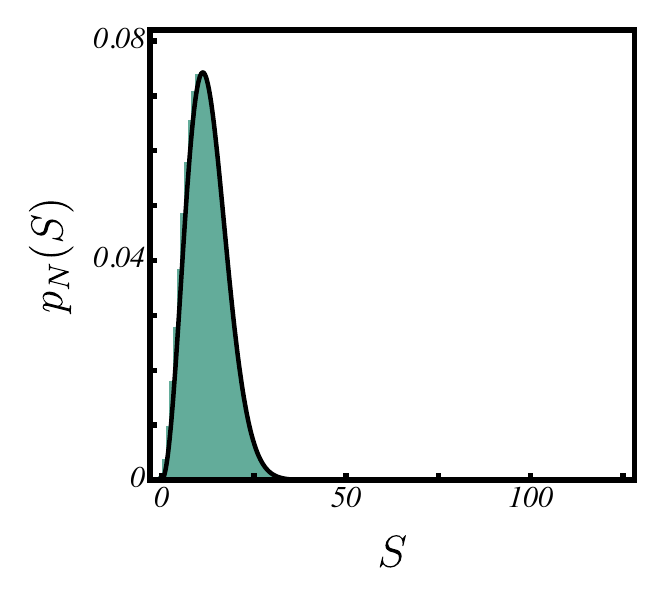}\quad
    \includegraphics[scale=0.375]{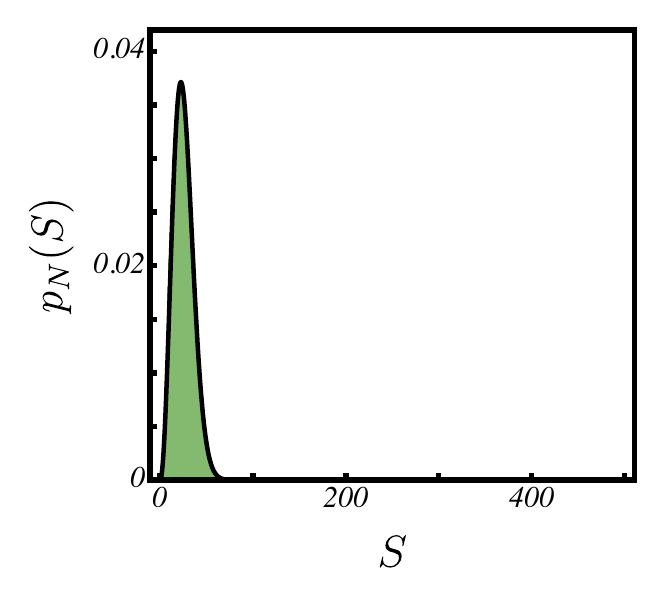}
    \caption{Discrete probability distribution $p_N(S)$ depicted for $N=50$, $100$, $250$, and $1000$ (from left to right). The black line shows its large-$N$ approximation by the Maxwell distribution, Eq.~\eqref{eq_Maxwell}.}
    \label{app:deep_hilbert_space:fig1}
\end{figure*}

As introduced in Sec.~\ref{sec:math_preliminaries}, the Hilbert space associated with $N$ spin-$1/2$ particles is $\mathcal{H}^N=\bigotimes_{i=1}^N \mathcal{H}_i$ with $\mathcal{H}_i\cong \mathbb{C}^2$. Let $D_s$ denote the spin-$s$ irreducible representation of $\mathrm{SU}(2)$. The tensor product representation of $\mathrm{SU}(2)$ over $\mathcal{H}^N$ can be decomposed into a direct sum of irreducible representations through iteration of the basic composition rule for angular momenta,
\begin{equation}\label{app:deep_hilbert_space:tensor_product_decomposition}
    D_{s}\otimes D_{s'}=\bigoplus_{S=|s-s'|}^{s+s'} D_S\,.
\end{equation} 
Iterating this rule, one finds an expression of the form
\begin{equation}\label{app:deep_hilbert_space:tensor_product_decomposition_1/2}
     \bigotimes_N D_{1/2}=\bigoplus_{S=\left(N \,\text{mod}\,2 \right)/2}^{N/2} m^N_S D_S\, ,
\end{equation} 
where $m^N_S$ is the multiplicity of $D_S$ in the decomposition, given by the formula
\begin{equation}
m^N_S=\binom{N}{N/2 - S} - \binom{N}{N/2 - S-1}\, , 
\end{equation}
see for example  Refs.~\cite{DegeneracyFormula_1, DegeneracyFormula_2}, with $\binom{N}{-1}=0$. In terms of dimensionality, Eq.~\eqref{app:deep_hilbert_space:tensor_product_decomposition_1/2} reads $2^N=\sum_{S=\left(N \,\text{mod}\,2 \right)/2}^{N/2} d^N_S$ where $d^N_S=(2S+1) m^N_S$ is the total dimension of the spin-$S$ sector. In Sec.~\ref{section2B}, we introduced the probability $p_N(S)= 2^{-N}d^N_{S}$ that a random state at infinite temperature lies in the spin-$S$ sector. In Fig.~\ref{app:deep_hilbert_space:fig1}, we plot examples of probability distributions $p_N(S)$ for various values of $N$.

In the main text, we defined $S^*(N)$ as the mean of the probability distribution $p_N(S)$, i.e.,
\begin{equation}
    S^*(N) = \sum_{S=\left(N \,\text{mod}\,2 \right)/2}^{N/2} S p_N(S)\, .
\end{equation}
This quantity can be computed exactly: 
 \begin{equation}
    \frac{S^*(N)}{\sqrt{N}} =\left\{
  \begin{aligned}
  &  -\frac{1}{2 \sqrt{N}} +\frac{(1+2N) }{2 \sqrt{\pi  N}}\frac{\Gamma \left(\frac{1+N}{2}\right)}{\Gamma \left(1+\frac{N}{2}\right)}\,,\hspace{0.2cm} N \text{ even}\\
&-\frac{1}{2 \sqrt{N}}+\frac{2}{\sqrt{\pi N}} \frac{ \Gamma\left(1+\frac{N}{2}\right)}{\Gamma\left(\frac{1+N}{2}\right)}\,, \hspace{0.2cm} N \text{ odd}
\end{aligned}
\right. .
\end{equation}
Using the asymptotics $\Gamma(x+a) \sim \Gamma(x) x^a$ for fixed $a\in \mathbb{R}$ as $x\to \infty$, we obtain
\begin{equation}
    \lim_{N \to \infty} \frac{S^*(N)}{\sqrt{N}} = \sqrt{\frac{2}{\pi}}\, .
\end{equation}
This shows that the random variable $S$ takes typical values of order $\sqrt{N}$ for large $N$. The second moment can be computed more directly as $\sum_S S(S+1) p_N(S)=2^{-N}\Tr (\bm{S}^2)=2^{-N}\sum_{a=1}^3\Tr((S^a)^2)=3N\,2^{-N}\Tr((s^a_j)^2) =3N/4$. Hence $\sum_S S^2 p_N(S)=3N/4-S^*(N)\simeq 3N/4$, and the standard deviation $\sigma\simeq \sqrt{3N/4-2N/\pi}$ also scales as $\sqrt{N}$. 

More generally, taking the large-$N$ approximation of the binomials in $m_S^N$, one finds 
\begin{equation}
    p_N(S) \sim \sqrt{\frac{2}{\pi N}} \frac {8S^2}{N} e^{-\frac{2S^2}{N}} \, ,
    \label{eq_Maxwell}
\end{equation}
i.e., the rescaled spin length $x=S/\sqrt N$ follows the Maxwell distribution $p(x)=\lim_{N\to\infty}\sqrt N\,p_N(x\sqrt N)=\sqrt{2/\pi}\;8x^2e^{-2x^2}$. As a simple interpretation, by the central limit theorem, the sum $\bm S$ of $N$  randomly oriented 3D spins-$1/2$ is a normally distributed 3D vector with mean zero and variance $N/4$ in all three directions. The distribution in Eq.~\eqref{eq_Maxwell} is then nothing but the Maxwell distribution of the length of $\bm S$. 

\section{Classical limit of state dynamics}\label{app:state_stroboscopic_dynamics}

In Sec.~\ref{section2B}, we have introduced the periodically kicked Hamiltonian in Eq.~\eqref{secII:LMG_kicked}. Analogously to the static case, it can be expressed as $H = \sqrt{N} \mathcal{H}_{\mathrm{cl}}( \bm{S}/\sqrt{N} )$, where $\mathcal{H}_{\mathrm{cl}}$ is the corresponding $N$-independent classical kicked Hamiltonian, $\mathcal{H}_{\mathrm{cl}}(x,y,z)=-4 J\tau \sum_{n=-\infty}^\infty \delta(t - n\tau) x^2-2 h z$. The variables $x$, $y$ and $z$ satisfy the Poisson algebra $\{x, y\}=z$, $\{x, z\}=-y$ and $\{y,z\}=x$, subject to the constraint $x^2+y^2+z^2=r^2$ with $r=S/\sqrt{N}$. 

The resulting classical map is the composition of two distinct maps: the free precession map, $\Phi_h(x,y,z)$, and the kicking map, $\Phi_J(x,y,z)$ \cite{HaakeBook}. Their expressions are
\begin{equation}
    \Phi_h(x,y,z)= 
    \begin{pmatrix}
        & x \cos(2h\tau)+y \sin(2h\tau)\\
        & y \cos(2h\tau)-x \sin(2h\tau)\\
        &z
    \end{pmatrix},
\end{equation}
which corresponds to a rotation by an angle $-2h\tau$ around the $z$-axis, and
\begin{equation}
    \Phi_J(x,y,z)= 
    \begin{pmatrix}
        & x\\
        & y \cos(8 J \tau x)+z \sin(8 J \tau x)\\
        &z \cos(8 J \tau x)-y \sin(8 J \tau x)
    \end{pmatrix},
\end{equation}
which corresponds to a rotation around the $x$-axis by a coordinate-dependent angle $-8 J\tau x$. The stroboscopic evolution over one period from time $t = n\tau$ to $t = (n + 1)\tau$ is given by the composition $\Phi(x,y,z)=\Phi_J(\Phi_h(x,y,z))$ defining discrete maps on the $2$-spheres of radii $r$. The map can also be expressed in terms of the spherical angles $\theta\in[0, \pi]$ and $\varphi\in [0,2\pi)$ such that
\begin{equation}
    x= r \sin \theta \cos \varphi\, , \quad y=r\sin \theta \sin \varphi\, ,\quad z=r\cos \theta\, .
\end{equation}
In these coordinates, $\Phi_h$ simplifies to
\begin{equation}
    \Phi_h(\varphi, \cos \theta)= 
    \begin{pmatrix}
        & \varphi - 2h\tau \\
        & \cos \theta
    \end{pmatrix}.
\end{equation}
The expression for $\Phi_J$ is more involved. To derive it, we substitute the spherical parametrization into the Cartesian map $(x',y',z')=\Phi_J(x,y,z)$ and solve for the updated variables $\varphi'$ and $\cos \theta'$. We obtain
\begin{widetext}
\begin{equation}
\Phi_J(\varphi, \cos \theta)=
    \begin{pmatrix}
        & (\operatorname{atan2}(\sin \varphi\sin \theta \cos \omega_x+\cos \theta \sin \omega_x,\cos \varphi \sin \theta)) \,\text{mod}\,2\pi\\
        & \cos \theta \cos \omega_x-\sin \varphi \sin \theta \sin \omega_x
    \end{pmatrix},
\end{equation}
\end{widetext}
where $\omega_x \equiv 8 J\tau r \sin \theta \cos \varphi$. 
The full map thus reads
\begin{equation}\label{classical_map_states}
     \Phi(\varphi, \cos \theta)= \Phi_J(\varphi-2h\tau, \cos \theta)\, .
\end{equation}

\section{OTSS representation of operators}\label{app:tss_representation}

In this Appendix, we detail the derivation of Eqs.~\eqref{sec2:Z_state} and \eqref{sec2:XX_state}. 

The $\dket{Z}\equiv \dket{\sum_{i=1}^N \sigma_i^3}$ vector can be written as
\begin{align}\label{app:Z_transit}
    \dket{Z}
    &=\dket{3,0,0,0,\dots,0}+\dket{0,3,0,0,\dots,0}+\cdots\nonumber \\
    & \quad +\dket{0,0,0,0,\dots,3}.
\end{align}
Each Pauli string $\dket{\bm{\alpha}}$ above is such that $N_0(\bm{\alpha})=N-1$ and $N_3(\bm{\alpha})=1$. With the definition given in Eq.~\eqref{sec2:N_states}, $\dket{Z}=\sqrt{N}\dket{N-1,0,0,1}$. We also observe that $\dbraket{Z}{Z}=N$ is the number of Pauli strings contained in Eq.~\eqref{app:Z_transit}. This normalization factor can also be directly calculated explicitly,
\begin{align}
    \dbraket{Z}{Z}&=\frac{1}{2^N} \Tr \left(\sum_{i=1}^N \sigma_i^3 \right)^\dagger \left( \sum_{j=1}^N \sigma_j^3\right)\nonumber \\
    &=\frac{1}{2^N} \sum_{i=1}^N \left(\Tr   \sigma_1^0 \right)\cdots \left( \Tr \sigma_i^0\right) \cdots \left(\Tr \sigma_N^0   \right)=N\, ,
\end{align}
where we have used that $\Tr \sigma^3  =0$.

Similarly, the $\dket{XX}\equiv \dket{\sum_{1\le i<j\le N}\sigma^1_i \sigma^1_j}$ vector can be written as 
\begin{widetext}
\begin{align}
\dket{XX}
=&\big(\dket{1,1,0,0,\dots,0}+\dket{1,0,1,0,\dots,0}+\dket{1,0,0,1,\dots,0}+\cdots+\dket{1,0,0,0,\dots,1}\big)\nonumber \\
+&\big(\dket{0,1,1,0,\dots,0}+\dket{0,1,0,1,\dots,0}+\cdots+\dket{0,1,0,0,\dots,1}\big)+\cdots\nonumber \\
+&\dket{0,0,0,\dots,1,1}.\label{app:XX_state}
\end{align}
\end{widetext}
Each Pauli string $\dket{\bm{\alpha}}$ with $N_0(\bm{\alpha})=N-2$ and $N_1(\bm{\alpha})=2$ appears exactly once in the expression above. With the definition in Eq.~\eqref{sec2:N_states}, we get $\dket{XX}=\sqrt{N(N-1)/2}\,\dket{N-2,2,0,0}$, and $\dbraket{XX}{XX}=N(N-1)/2$ is the number of Pauli strings contained in Eq.~\eqref{app:XX_state}.

\section{Expressions for the commutators}
\label{app:commutators}

Here, we provide the details of the calculation of the two commutators in Eqs.~\eqref{sec2:super_Hamiltonian}. 

We recall that
\begin{align}
    & \hat{L}_Z\dket{O}=\imath\dket{[Z,O]}\label{appD_show1}\, ,\\
    & \hat{L}_{XX}\dket{O}=\imath \dket{[XX,O]}\, .\label{appD_show2}
\end{align}

We start by evaluating Eq.~\eqref{appD_show1}. Identifying each operator with its ket, $O\leftrightarrow\dket{O}$, we have by definition
\begin{align}\label{appendixC:transit1}
     \left[Z,O\right]&=\sum_{\bm{M}}O_{\bm{M}} \left[Z,\bm{M} \right]\nonumber \\
     &=\sum_{\bm{M}} \frac{O_{\bm{M}}}{\sqrt{c(\bm{M})}}\sum_{\bm{\beta}\in [\bm{M}]} \sum_{j=1}^N \left[\bm{\alpha}_j,\bm{\beta}\right],
\end{align}
where $\dket{\bm{\alpha}_j}\equiv\dket{\alpha_1,\dots,\alpha_j,\dots,\alpha_N}$ is defined such that $\alpha_k=0$ $\forall k=1,\dots,N$ except for $k=j$, where $\alpha_j=3$. Explicitly, the commutator $\left[\bm{\alpha}_j,\bm{\beta}\right]$ is given by
\begin{equation}\label{app:product_paulis_1}
\left\{
    \begin{array}{ll}
        2 \imath  \big( \sigma_1^{\beta_1} \cdots  \sigma_j^2 \cdots  \sigma_N^{\beta_N} \big) & \text{if } \beta_j=1 \\
        -2 \imath  \big( \sigma_1^{\beta_1} \cdots  \sigma_j^1 \cdots  \sigma_N^{\beta_N} \big) & \text{if } \beta_j=2 \\
        0 & \text{if } \beta_j=0,3
    \end{array}
\right. .
\end{equation}
The sum $\sum_{j=1}^N$ in Eq.~\eqref{appendixC:transit1} therefore decomposes as
\begin{align}\label{app:sum_decomposition_1}
    \sum_{j=1}^N \left[\bm{\alpha}_j,\bm{\beta}\right]&=2\imath \sum_{j=1}^{M_1} \underbrace{\sigma_1^{\beta_1} \cdots  \sigma_j^2 \cdots  \sigma_N^{\beta_N}}_{\in[M_0,M_1-1,M_2+1,M_3]}\nonumber \\
    &\quad-2\imath  \sum_{j=1}^{M_2} \underbrace{\sigma_1^{\beta_1} \cdots  \sigma_j^1 \cdots  \sigma_N^{\beta_N}}_{\in[M_0,M_1+1,M_2-1,M_3]}.
\end{align} 
Here, with a slight abuse of notation, $\sum_{j=1}^{M_a}$ runs over the $M_a$ sites $j$ such that $\beta_j=a$. Using the identities
\begin{subequations}
\begin{align}
    &\frac{1}{\sqrt{c(\bm{M})}}  \sum_{\bm{\beta}\in [\bm{M}]}\sum_{j=1}^{M_1} \big(\sigma_1^{\beta_1} \cdots  \sigma_j^2 \cdots  \sigma_N^{\beta_N}\big)\nonumber \\
    &\quad=\sqrt{M_1(M_2+1)}  \dket{M_0,M_1-1,M_2+1,M_3}\nonumber \\
    &\quad  =\hat{B}_1 \hat{B}_2^\dagger\, \dket{\bm{M}}\, , \label{appendixC:transit2}
\end{align}
and
\begin{align}
    &\frac{1}{\sqrt{c(\bm{M})}}   \sum_{\bm{\beta}\in [\bm{M}]}\sum_{j=1}^{M_2} \big( \sigma_1^{\beta_1} \cdots  \sigma_j^1 \cdots  \sigma_N^{\beta_N}\big)\nonumber \\
    &\quad =\sqrt{M_2(M_1+1)}  \dket{M_0,M_1+1,M_2-1,M_3}\nonumber\\
    &\quad  = \hat{B}_1^\dagger \hat{B}_2 \,\dket{\bm{M}}\, , \label{appendixC:transit3}
\end{align}
\end{subequations}
(proven at the end of this Appendix), we finally obtain
\begin{align}
     \hat{L}_Z\dket{O}&=-2 \sum_{\bm{M}}O_{\bm{M}}\big(\hat{B}_1 \hat{B}_2^\dagger-\hat{B}_1^\dagger \hat{B}_2\big)\dket{\bm{M}}\nonumber\\
     &=-2 \big(\hat{B}_1\hat{B}_2^\dagger-\hat{B}_1^\dagger \hat{B}_2\big)\dket{O} .
\end{align}

Next, we similarly evaluate Eq.~\eqref{appD_show2}.  By definition, we have 
\begin{align}\label{appD:transit_equation}
    \left[XX,O\right]&=\sum_{\bm{M}} O_{\bm{M}} \left[XX,\bm{M}\right]\nonumber \\
    &=\sum_{\bm{M}}\frac{ O_{\bm{M}}}{\sqrt{c(\bm{M})}}\sum_{\bm{\beta}\in [\bm{M}]}\sum_{1\le i<j\le N} [\bm{\alpha}_{ij},\bm{\beta}],
\end{align}
where $\dket{\bm{\alpha}_{ij}}=\dket{\alpha_1,\dots,\alpha_i,\dots,\alpha_j,\dots,\alpha_N}$ is defined such that $\alpha_k=0$ $\forall k=1,\dots,N$ except for $k=i$ and $k=j$, where $\alpha_i=\alpha_j=1$. The commutator $ \left[\bm{\alpha}_{ij},\bm{\beta}\right]$ is given by
\begin{equation}\label{app:product_paulis_2}
\left\{
    \begin{array}{ll}
        2\imath  \big( \sigma_1^{\beta_1} \cdots  \sigma_i^1 \cdots  \sigma_j^3 \cdots   \sigma_N^{\beta_N} \big) & \text{if } (\beta_i,\beta_j)=(0,2) \\
        -2\imath  \big( \sigma_1^{\beta_1} \cdots  \sigma_i^1 \cdots  \sigma_j^2 \cdots   \sigma_N^{\beta_N} \big) & \text{if } (\beta_i,\beta_j)=(0,3) \\
        2\imath  \big( \sigma_1^{\beta_1} \cdots  \sigma_i^0 \cdots  \sigma_j^3 \cdots   \sigma_N^{\beta_N} \big) & \text{if } (\beta_i,\beta_j)=(1,2) \\
        -2\imath  \big( \sigma_1^{\beta_1} \cdots  \sigma_i^0 \cdots  \sigma_j^2 \cdots   \sigma_N^{\beta_N} \big) & \text{if } (\beta_i,\beta_j)=(1,3) \\
        2\imath  \big( \sigma_1^{\beta_1} \cdots  \sigma_i^3 \cdots  \sigma_j^1 \cdots   \sigma_N^{\beta_N} \big) & \text{if } (\beta_i,\beta_j)=(2,0) \\
        2\imath  \big( \sigma_1^{\beta_1} \cdots  \sigma_i^3 \cdots  \sigma_j^0 \cdots   \sigma_N^{\beta_N} \big) & \text{if } (\beta_i,\beta_j)=(2,1) \\
        -2\imath  \big( \sigma_1^{\beta_1} \cdots  \sigma_i^2 \cdots  \sigma_j^1 \cdots   \sigma_N^{\beta_N} \big) & \text{if } (\beta_i,\beta_j)=(3,0) \\
        -2\imath  \big( \sigma_1^{\beta_1} \cdots  \sigma_i^2 \cdots  \sigma_j^0 \cdots   \sigma_N^{\beta_N} \big) & \text{if } (\beta_i,\beta_j)=(3,1) \\
        0 \text{ otherwise}\, 
    \end{array}
\right. .
\end{equation}
The sum $\sum_{i<j}$ in Eq.~\eqref{appD:transit_equation} therefore decomposes as
\begin{widetext}
\begin{align}\label{app:sum_decomposition_2}
    \sum_{1\le i<j\le N} [\bm{\alpha}_{ij},\bm{\beta}]&=2\imath \sum_{i=1}^{M_0}\sum_{j=1}^{M_2} \underbrace{ \sigma_1^{\beta_1} \cdots  \sigma_i^1 \cdots  \sigma_j^3 \cdots   \sigma_N^{\beta_N}}_{\in [M_0-1,M_1+1,M_2-1,M_3+1]}
    -2\imath \sum_{i=1}^{M_0}\sum_{j=1}^{M_3} \underbrace{ \sigma_1^{\beta_1} \cdots  \sigma_i^1 \cdots  \sigma_j^2 \cdots   \sigma_N^{\beta_N} }_{\in [M_0-1,M_1+1,M_2+1,M_3-1]}\nonumber \\
    &\quad+2\imath \sum_{i=1}^{M_1}\sum_{j=1}^{M_2}\underbrace{\sigma_1^{\beta_1} \cdots  \sigma_i^0 \cdots  \sigma_j^3 \cdots   \sigma_N^{\beta_N} }_{\in [M_0+1,M_1-1,M_2-1,M_3+1]}
    -2\imath\sum_{i=1}^{M_1}\sum_{j=1}^{M_3}\underbrace{\sigma_1^{\beta_1} \cdots  \sigma_i^0 \cdots  \sigma_j^2 \cdots   \sigma_N^{\beta_N}}_{\in [M_0+1,M_1-1,M_2+1,M_3-1]} .
\end{align}
\end{widetext}

Here, the sums follow the same convention as above: $i$ runs over the sites with $\beta_i=0$ (or $1$) and $j$ over those with $\beta_j=2$ (or $3$).  As above, we have the identities
\begin{subequations}
\begin{align}
    &\frac{1}{\sqrt{c(\bm{M})}}  \sum_{\bm{\beta}\in [\bm{M}]}\sum_{i=1}^{M_0}\sum_{j=1}^{M_2} \big(\sigma_1^{\beta_1} \cdots  \sigma_i^1 \cdots  \sigma_j^3 \cdots   \sigma_N^{\beta_N}\big)\nonumber\\
    &=\hat{B}_0\hat{B}_1^\dagger\hat{B}_2\hat{B}_3^\dagger\,\dket{\bm{M}},\label{app:transit_1}\\
    &\frac{1}{\sqrt{c(\bm{M})}}  \sum_{\bm{\beta}\in [\bm{M}]}\sum_{i=1}^{M_0}\sum_{j=1}^{M_3} \big(\sigma_1^{\beta_1} \cdots  \sigma_i^1 \cdots  \sigma_j^2 \cdots   \sigma_N^{\beta_N}\big)\nonumber\\
    &=\hat{B}_0\hat{B}_1^\dagger\hat{B}_2^\dagger\hat{B}_3\,\dket{\bm{M}},\label{app:transit_2} \\
    &\frac{1}{\sqrt{c(\bm{M})}}  \sum_{\bm{\beta}\in [\bm{M}]}\sum_{i=1}^{M_1}\sum_{j=1}^{M_2}\big(\sigma_1^{\beta_1} \cdots  \sigma_i^0 \cdots  \sigma_j^3 \cdots   \sigma_N^{\beta_N}\big)\nonumber\\
    &=\hat{B}_0^\dagger\hat{B}_1\hat{B}_2\hat{B}_3^\dagger\,\dket{\bm{M}},\label{app:transit_3} \\
    &\frac{1}{\sqrt{c(\bm{M})}}   \sum_{\bm{\beta}\in [\bm{M}]}\sum_{i=1}^{M_1}\sum_{j=1}^{M_3}\big(\sigma_1^{\beta_1} \cdots  \sigma_i^0 \cdots  \sigma_j^2 \cdots   \sigma_N^{\beta_N}\big)\nonumber\\
    &=\hat{B}_0^\dagger\hat{B}_1\hat{B}_2^\dagger\hat{B}_3\,\dket{\bm{M}},\label{app:transit_4}
\end{align}
\end{subequations}
which give
\begin{align}
    \hat{L}_{XX}\dket{O}&=-2\sum_{\bm{M}}O_{\bm{M}}\big(\hat{B}_0\hat{B}_1^\dagger\hat{B}_2\hat{B}_3^\dagger-\hat{B}_0\hat{B}_1^\dagger\hat{B}_2^\dagger\hat{B}_3\nonumber\\
    &\quad+\hat{B}_0^\dagger\hat{B}_1\hat{B}_2\hat{B}_3^\dagger-\hat{B}_0^\dagger\hat{B}_1\hat{B}_2^\dagger\hat{B}_3\big)\dket{\bm{M}}\nonumber\\
    &=-2\big(\hat{B}_0\hat{B}_1^\dagger+\hat{B}_0^\dagger\hat{B}_1 \big)\big(\hat{B}_2\hat{B}_3^\dagger-\hat{B}_2^\dagger\hat{B}_3 \big)\dket{O}.
\end{align}

To complete the derivation, we note that identities such as Eq.~\eqref{appendixC:transit2} can be proven as follows:
\begin{align}
    &\frac{1}{\sqrt{c(\bm{M})}}  \sum_{\bm{\beta}\in [\bm{M}]}\sum_{j=1}^{M_1} \big(\sigma_1^{\beta_1} \cdots  \sigma_j^2 \cdots  \sigma_N^{\beta_N}\big)\nonumber\\
    &=\frac{1}{\sqrt{c(\bm{M})}}  \sum_{\bm{\beta}\in [M_0,M_1-1,M_2+1,M_3]} (M_2+1)\, \dket{\bm{\beta}} \nonumber \\
    &=  \frac{(M_2+1)}{\sqrt{c(\bm{M})}} \sqrt{\frac{N!}{M_0!(M_1-1)!(M_2+1)!M_3!}}\nonumber \\
    &\quad \times\dket{M_0,M_1-1,M_2+1,M_3}\nonumber \\
    &=\sqrt{M_1(M_2+1)}  \dket{M_0,M_1-1,M_2+1,M_3},
\end{align}
where the $(M_2+1)$ factor in the second line accounts for the number of identical terms appearing in the sum. 

\section{Super-Hamiltonian eigenbasis}
\label{app:operator_space_details}

In this Appendix, we prove the properties of the eigenoperator basis. First, we prove that the operators
\begin{equation}
\dket{E^S_{M M'}} = \sqrt{\frac {2^N}  {m^N_S}} 
\sum_{\kappa =1}^{m^N_S} \ket{S, \kappa ; M}\bra{ S, \kappa; M'}\, ,
\end{equation}
are permutation-invariant. To see this, consider the quantum channel $\hat C$ that symmetrizes with respect to the permutation group,
\begin{equation}
\hat C \dket{O} = \frac 1 {N!} \sum_{\pi\in S_N} \dket{U_\pi O U_\pi^\dagger }\, ,
\end{equation}
where $U_\pi$ is the unitary operator, acting on $\mathcal{H}^N$, which implements the permutation $\pi$ among the spins (for example, for $\pi=(12)$, $U_\pi$ swaps spins $1$ and $2$) and $S_N$ is the symmetric group of degree $N$. It is straightforward to show that $\hat C \dket{O}$ is permutation-invariant for any operator $O$.

Now, we apply $\hat C$ to an eigenoperator $\ket{S, \kappa ; M}\bra{ S', \kappa'; M'}$. Because $U_\pi$ commutes with the collective spin operators $S^a$, it acts only on the index $\kappa$, identically for all $M$. This defines an $m^N_S$-dimensional unitary representation of $S_N$, whose matrices we denote by $V^{N,S}_\pi$. This representation is irreducible: any operator on the $\kappa$ index commuting with all $V^{N,S}_\pi$ corresponds to a permutation-invariant operator, i.e., a function of the $S^a$, which acts trivially on $\kappa$ and is thus proportional to the identity there (Schur's lemma). We have (sum over repeated indices $\lambda$, $\lambda'$ understood)
\begin{align}
&\hat C ( \ket{S, \kappa ; M}\bra{ S', \kappa'; M'} )\nonumber \\
&= \frac 1 {N!} \sum_{\pi\in S_N} \Big(V^{N,S}_{\pi}\Big)_{\lambda,\kappa} \Big(V^{N,S'}_{\pi}\Big)_{\lambda',\kappa'}^* \ket{S, \lambda ; M}\bra{ S', \lambda'; M'} .
\end{align}
If $S=S'$, the two representations coincide, and the great orthogonality theorem \cite{Cornwell_GroupTheory} implies
\begin{equation}
\sum_{\pi\in S_N} \Big(V^{N,S}_{\pi}\Big)_{\lambda,\kappa} \Big(V^{N,S}_{\pi}\Big)_{\lambda',\kappa'}^* \propto \delta_{\lambda \lambda'} \delta_{\kappa \kappa'}\,,
\end{equation}
thus
\begin{equation}
\hat C ( \ket{S,\kappa;M} \bra{S,\kappa';M'} ) \propto \delta_{\kappa \kappa'} \sum_\lambda \ket{S,\lambda;M} \bra{S,\lambda;M'} ,
\end{equation}
which is nothing but the operator claimed in Eq.~\eqref{eq_eigenbasis}, up to normalization. On the other hand, when $S\neq S'$, the output $\hat C(\ket{S,\kappa;M}\bra{S',\kappa';M'})$ is a permutation-invariant operator, hence a function of the collective spin operators $S^a$. It therefore commutes with $\bm S^2$ and is block-diagonal in $S$. Since its only nonzero block connects the sectors $S$ and $S'\neq S$, it must vanish, i.e., $\hat C$ annihilates the input operator.

Next, we show that the permutation-invariant eigenoperators $\{ \dket{E^S_{M M'}} \}$ form an orthonormal basis of the $\mathrm{OTSS}$. This follows directly from the fact that the set of $\left\{\ket{S,\kappa;M}\right\}$ states forms an orthonormal basis of $\mathcal{H}^N$,
\begin{widetext}
\begin{align}
    \dbraket{E^{S_1}_{M_1 M_1'}}{E^{S_2}_{M_2 M_2'}}&=\frac{1}{\sqrt{m^N_{S_1} m^N_{S_2}}}\sum_{\kappa=1}^{m^N_{S_1}}\sum_{\kappa'=1}^{m^N_{S_2}} \Tr \left(\ket{S_1,\kappa;M_1'}\bra{S_1,\kappa;M_1}\ket{S_2,\kappa';M_2}\bra{S_2,\kappa';M_2'}\right)\nonumber \\
    &=\frac{1}{\sqrt{m^N_{S_1} m^N_{S_2}}}\sum_{\kappa=1}^{m^N_{S_1}}\sum_{\kappa'=1}^{m^N_{S_2}} \Tr \left(\ket{S_1,\kappa;M_1'}\bra{S_1,\kappa;M_2'} \right) \delta_{S_1,S_2}\delta_{\kappa,\kappa'}\delta_{M_1,M_2}\nonumber \\
    &=\frac{1}{m^N_{S_1}}\sum_{\kappa=1}^{m^N_{S_1}} \delta_{S_1,S_2}\delta_{M_1,M_2}\delta_{M_1',M_2'}=\delta_{S_1,S_2}\delta_{M_1,M_2}\delta_{M_1',M_2'}\, .
\end{align}
\end{widetext}

\section{Spin-\texorpdfstring{$S$}{S} probability distribution}\label{app:distribution_S}

We provide a step-by-step derivation of Eq.~\eqref{distributionS_result}, which expresses the probability distribution $p_{O}(S)$ defined in Eq.~\eqref{distribution_S} explicitly in terms of the trace of $O^\dagger O$ over a single spin-$S$ representation.

To illustrate the procedure, we compute $p_{Z}(S)$. We recall that $\dket{Z}=2\,\dket{S^3}$, see Eq.~\eqref{sec2:Z_state}. Using the definition of the inner product in Eq.~\eqref{sec2:inner_product}, along with the explicit form of the eigenoperators $\dket{E^S_{M M'}}$ in Eq.~\eqref{eq_eigenbasis}, we have
\begin{align}
    \dbraket{Z}{E_{M M'}^{S}}
    &=\frac{2}{2^N}\Tr\left( S^3 E_{M M'}^{S}\right)\nonumber\\
    &=\frac{2}{\sqrt{2^N m_S^N} }\sum_{\kappa=1}^{m_S^N}\mel{S, \kappa; M'}{S^3}{S, \kappa ; M}\nonumber\\
    &=2\sqrt{\frac {m^N_S}{2^N}}\mel{S, \kappa; M'}{S^3}{S, \kappa ; M} .
\end{align}
Hence,
\begin{align}
    &\sum_{M, M'=-S}^S|\dbraket{Z}{E_{M M'}^{S}}|^2\nonumber \\
    &=4\frac{m_S^N}{2^N }\sum_{M, M'=-S}^S \mel{S, \kappa; M'}{S^3}{S, \kappa ; M}\nonumber \\
    &\quad \times \mel{S, \kappa; M}{(S^3)^\dagger}{S, \kappa ; M'}=\frac{m_S^N}{2^N }\Tr_S Z^2 ,
\end{align}
where $\Tr_S$ denotes the trace over a single spin-$S$ irreducible representation. Finally, using Eq.~\eqref{distribution_S}, one has
\begin{align}
p_{Z}(S)&=\frac{1}{\dbraket{Z}{Z}} \sum_{M,M'=-S}^S  |\dbraket{Z}{E_{M M'}^S}|^2\nonumber \\
&=\frac{1}{\dbraket{Z}{Z}}\frac{m_S^N}{2^N}\Tr_S Z^2\, .
\end{align}

These steps can be straightforwardly generalized to any operator $\dket{O}=O_{\bm{N}}\dket{\bm{N}}$ where $\dket{\bm{N}}$ must be expressed in terms of monomials of the form $\dket{(S^1)^{N_1}(S^2)^{N_2}(S^3)^{N_3}}$, see Sec.~\ref{sec:permutation_invariant_subspace}. Applying this logic leads directly to the general result given in Eq.~\eqref{distributionS_result}.

To derive the analytical expressions for $p_Z(S)$ and $p_{XX}(S)$ in Eqs.~\eqref{distribution_Z} and \eqref{distribution_XX}, respectively, we use
\begin{equation}
    \dket{XX}=\frac{N}{2} \big(4\dket{(\widetilde{S}^1)^2}-\dket{\openone}\big) ,
\end{equation}
and
\begin{subequations}
\begin{alignat}{2}
    &  \Tr_S (S^3)^2&&=\sum_{M=-S}^S M^2=\frac{1}{3} S (S+1) (2 S+1)\, ,\\
    & \Tr_S (S^1)^4&&=\sum_{M=-S}^S M^4\nonumber \\
    & &&=\frac{ S (S+1) (2 S+1)
    \left(3 S^2+3 S-1\right)}{15} .
\end{alignat}
\end{subequations}
Note that by rotational invariance, $\Tr_S(S^1)^k=\Tr_S(S^3)^k$ for $k\in \mathbb{N}$.

\section{Derivation of the super-boson representation of the conserved super-operators}
\label{app:bosonic_conservation_laws}

In this Appendix, we provide a detailed calculation of the super-boson representation of the conserved super-operators given in Eqs.~\eqref{commute2} and \eqref{commute3}.

We recall that the action of $\hat{\bm{S}}^2_\pm$ on an operator $\dket{O}$ is given by Eq.~\eqref{action_super_operator_S^2}. Hence, $\dmel{\bm{N}}{\hat{\bm{S}}^2_\pm}{\Op}$ is equal to
\begin{equation}
   \dbraket{\bm{N}}{O\bm{S}^2 \pm \bm{S}^2 O}=(O\bm{S}^2)_{\bm{N}}\pm(\bm{S}^2 O )_{\bm{N}}\, ,
\end{equation}
where the Casimir operator $\bm{S}^2$  can be expanded in terms of Pauli strings as
\begin{equation}\label{S2_to_Pauli}
    \bm{S}^2=\frac{1}{4}\sum_{a=1}^3\sum_{\substack{i,j=1\\i \neq j}}^N \sigma_i^a \sigma_j^a+\frac{3}{4}N.
\end{equation}
Explicitly, $(O \bm{S}^2)_{\bm{N}}$ and $(\bm{S}^2 O)_{\bm{N}}$ respectively read
\begin{subequations}\label{N_component_S2_transit}
\begin{align}
    & \frac{1}{2^N \sqrt{c(\bm{N})}}\sum_{a=1}^3\sum_{\bm{\alpha}\in[\bm{N}]} \Tr \big( \sigma_1^{\alpha_1}\cdots\sigma_N^{\alpha_N} O \left( S^a\right)^2\big) ,  \\
       &\frac{1}{2^N \sqrt{c(\bm{N})}}\sum_{a=1}^3\sum_{\bm{\alpha}\in[\bm{N}]} \Tr \big(\sigma_1^{\alpha_1}\cdots\sigma_N^{\alpha_N} \left( S^a\right)^2O\big)  .
\end{align}
\end{subequations}
We observe that the difference between the two expressions above vanishes, as captured by the identity
\begin{equation}
\sum_{\bm{\alpha}\in[\bm{N}]}\left[\sigma_1^{\alpha_1}\cdots\sigma_N^{\alpha_N}, \bm{S}^2\right]=0\, .
\end{equation}
As a result, the equality $\dket{\bm{S}^2 O} = \dket{O \bm{S}^2}$ holds. This explains why the action of $\hat{\bm{S}}^2_-$ is zero.

The super-boson representation of the $\hat{\bm{S}}^2_+$ super-operator can be derived by considering the contributions from each component $a = 1, 2, 3$ separately. The structure of the calculation closely follows the steps presented in Appendix~\ref{app:commutators}. For this reason, we do not provide all intermediate steps here.

We begin with the case $a = 1$. As in Eqs.~\eqref{app:product_paulis_1} and \eqref{app:product_paulis_2}, the quantity
\begin{equation}
    \sigma_1^{\alpha_1}\cdots \sigma_i^{\alpha_i}\sigma_i^{1}\cdots \sigma_j^{\alpha_j}\sigma_j^{1}\cdots \sigma_N^{\alpha_N}\, ,
\end{equation}
can be explicitly obtained as a function of the values of the indices $\alpha_i$ and $\alpha_j$. Once this is done, the double sum $\sum_{\substack{i,j=1\\i\neq j}}^N$ in Eqs.~\eqref{N_component_S2_transit} [see Eq.~\eqref{S2_to_Pauli}] can be decomposed into several distinct contributions, analogous to the decompositions in Eqs.~\eqref{app:sum_decomposition_1} and \eqref{app:sum_decomposition_2}. Each term in this decomposition, when treated separately, gives rise to boson super-operators, see for example Eqs.~\eqref{appendixC:transit2} and \eqref{appendixC:transit3}. For instance,
\begin{align}
    &\frac{1}{2^N \sqrt{c(\bm{N})}}\sum_{\bm{\alpha}\in[\bm{N}]}\sum_{i=1}^{N_1} \sum_{j=1}^{N_1-1}\Tr \sigma_1^{\alpha_1}\cdots \sigma_i^{0}\cdots \sigma_j^{0}\cdots \sigma_N^{\alpha_N} \Op\nonumber \\
    &= \frac{(N_0+1)(N_0+2)}{2^N \sqrt{c(\bm{N})}} \sum_{\bm{\alpha}\in[N_0+2,N_1-2,N_2,N_3]} \Tr \sigma_1^{\alpha_1}\cdots\sigma_N^{\alpha_N}\Op \nonumber \\
    &=\sqrt{(N_0+1)(N_0+2)N_1(N_1-1)}\nonumber \\
    & \quad \times \dbraket{N_0+2,N_1-2,N_2,N_3}{\Op}\nonumber \\
    &=\dmel{\bm{N}}{\big(\hat{B}_0\big)^2\big(\hat{B}^\dagger_1\big)^2}{\Op}\, .
\end{align}
The same procedure can be applied to the remaining terms, yielding contributions of the form
\begin{align}
    &\dmel{\bm{N}}{\big(\hat{B}^\dagger_0\big)^2 \big(\hat{B}_1\big)^2 }{\Op},\nonumber\\
    &\dmel{\bm{N}}{\big(\hat{B}^\dagger_2\big)^2 \big(\hat{B}_3\big)^2}{\Op} ,\quad \dmel{\bm{N}}{\big(\hat{B}_2\big)^2\big(\hat{B}^\dagger_3\big)^2}{\Op} ,\nonumber\\
    &\dmel{\bm{N}}{\hat{B}^\dagger_0\hat{B}_0\hat{B}^\dagger_1\hat{B}_1}{\Op},\quad \dmel{\bm{N}}{\hat{B}^\dagger_2\hat{B}_2\hat{B}^\dagger_3\hat{B}_3}{\Op},\nonumber \\ 
    &\dmel{\bm{N}}{\hat{B}^\dagger_0\hat{B}_1\hat{B}_2\hat{B}^\dagger_3 }{\Op},\quad  \dmel{\bm{N}}{\hat{B}_0\hat{B}^\dagger_1\hat{B}_2\hat{B}^\dagger_3}{\Op},\nonumber \\
    &\dmel{\bm{N}}{\hat{B}_0^\dagger\hat{B}_1\hat{B}^\dagger_2\hat{B}_3 }{\Op},\quad \dmel{\bm{N}}{\hat{B}_0\hat{B}^\dagger_1\hat{B}^\dagger_2\hat{B}_3}{\Op}.
\end{align}
Combining all these contributions yields Eq.~\eqref{a=1}. The cases $a=2$ and $a=3$ are identical and give Eqs.~\eqref{a=2} and \eqref{a=3},
\begin{widetext}
\begin{subequations}
\begin{alignat}{2}
    &\dket{( S^1)^2 \Op}&&=\frac{1}{4}\big[ \big(\hat{B}^\dagger_0\big)^2\big(\hat{B}_1 \big)^2+\big(\hat{B}_0 \big)^2 \big(\hat{B}^\dagger_1\big)^2-\big(\hat{B}^\dagger_2\big)^2\big(\hat{B}_3\big)^2-\big(\hat{B}_2\big)^2\big(\hat{B}^\dagger_3\big)^2+2\hat{B}^\dagger_0\hat{B}_0\hat{B}^\dagger_1\hat{B}_1+2\hat{B}^\dagger_2\hat{B}_2\hat{B}^\dagger_3\hat{B}_3\nonumber \\
    & &&\quad +2\imath\hat{B}^\dagger_0\hat{B}_1\hat{B}_2\hat{B}^\dagger_3+2\imath \hat{B}_0\hat{B}^\dagger_1\hat{B}_2\hat{B}^\dagger_3-2\imath \hat{B}_0^\dagger\hat{B}_1\hat{B}^\dagger_2\hat{B}_3-2\imath \hat{B}_0\hat{B}^\dagger_1\hat{B}^\dagger_2\hat{B}_3+N\big] \dket{\Op}, \label{a=1}\\
    &\dket{( S^2)^2 \Op}&&=\frac{1}{4}\big[ \big(\hat{B}^\dagger_0\big)^2\big(\hat{B}_2 \big)^2+\big(\hat{B}_0\big)^2\big(\hat{B}^\dagger_2\big)^2-\big(\hat{B}^\dagger_1 \big)^2 \big(\hat{B}_3\big)^2-\big(\hat{B}_1\big)^2\big(\hat{B}^\dagger_3\big)^2+2 \hat{B}^\dagger_0\hat{B}_0\hat{B}^\dagger_2\hat{B}_2+2 \hat{B}^\dagger_1\hat{B}_1\hat{B}^\dagger_3\hat{B}_3\nonumber \\
    & &&\quad +2\imath\hat{B}^\dagger_0\hat{B}^\dagger_1\hat{B}_2\hat{B}_3+2\imath \hat{B}_0\hat{B}^\dagger_1\hat{B}^\dagger_2\hat{B}_3-2\imath\hat{B}^\dagger_0\hat{B}_1\hat{B}_2\hat{B}^\dagger_3- 2\imath\hat{B}_0\hat{B}_1\hat{B}^\dagger_2\hat{B}^\dagger_3+N\big] \dket{\Op} ,\label{a=2}\\
    &\dket{( S^3)^2 \Op}&&=\frac{1}{4}\big[ \big(\hat{B}^\dagger_0\big)^2\big(\hat{B}_3 \big)^2+\big(\hat{B}_0\big)^2\big(\hat{B}^\dagger_3\big)^2-\big(\hat{B}^\dagger_1 \big)^2 \big(\hat{B}_2\big)^2-\big(\hat{B}_1\big)^2\big(\hat{B}^\dagger_2\big)^2+2\hat{B}^\dagger_0\hat{B}_0\hat{B}^\dagger_3\hat{B}_3+2 \hat{B}^\dagger_1\hat{B}_1\hat{B}^\dagger_2\hat{B}_2\nonumber \\
    & &&\quad +2\imath \hat{B}^\dagger_0\hat{B}_1\hat{B}^\dagger_2\hat{B}_3+ 2\imath\hat{B}_0\hat{B}_1\hat{B}^\dagger_2\hat{B}^\dagger_3-2\imath\hat{B}^\dagger_0\hat{B}^\dagger_1\hat{B}_2\hat{B}_3-2\imath \hat{B}_0\hat{B}^\dagger_1\hat{B}_2\hat{B}^\dagger_3+N\big] \dket{\Op} ,\label{a=3}\\
    &\hspace{0.95cm}\hat{\bm{S}}^2_+&&=\frac{1}{2}\big[\big(\hat{B}_0\big)^2\sum_{\alpha=1}^3\big(\hat{B}^\dagger_\alpha\big)^2 -\big(\hat{B}_1 \big)^2\sum_{\alpha=2}^3\big(\hat{B}^\dagger_\alpha\big)^2-\big(\hat{B}_2 \big)^2\big(\hat{B}^\dagger_3 \big)^2 +\hat{B}^\dagger_0 \hat{B}_0\sum_{\alpha=1}^3 \hat{B}_\alpha^\dagger \hat{B}_\alpha+\hat{B}^\dagger_1 \hat{B}_1\sum_{\alpha=2}^3 \hat{B}_\alpha^\dagger \hat{B}_\alpha\nonumber \\
    & && \quad+\hat{B}^\dagger_2 \hat{B}_2\hat{B}^\dagger_3 \hat{B}_3\, +\text{h.c.}\big]+\frac{3}{2}N .\label{app:S^2_bosonic}
\end{alignat}
\end{subequations}
\end{widetext}
Combining \eqref{a=1}-\eqref{a=3}, we conclude that $\hat{\bm{S}}^2_+$ is given by Eq.~\eqref{app:S^2_bosonic}, where the $3N/2$ term comes from the $3N/4$ term in Eq.~\eqref{S2_to_Pauli}.

We now turn to the bosonic expression of the $\hat{H}_+$ super-operator. The calculation is analogous to (and simpler than) that of the $\hat{\bm{S}}^2_+$ super-operator above. We recall that the action of $\hat{H}_+$ on an operator $\dket{O}$ is given by Eq.~\eqref{action_super_operator_E}. Hence, $\dmel{\bm{N}}{\hat{H}_+}{O}$ is equal to
\begin{equation}
    \dbraket{\bm{N}}{O H+H O}=\left(\Op H \right)_{\bm{N}}+\left(H\Op \right)_{\bm{N}}\, ,
\end{equation}
where $H$ is the LMG Hamiltonian \eqref{eq:LMG_collective}. The super-boson representation of the interacting part follows from Eq.~\eqref{a=1}. We only need to derive an expression for the free part. We find that
\begin{equation}\label{S^3_3}
    \dket{S^3 O}=\frac{1}{2}\big[ \hat{B}^\dagger_0 \hat{B}_3+\hat{B}_0 \hat{B}^\dagger_3+\imath \hat{B}_1\hat{B}^\dagger_2-\imath \hat{B}^\dagger_1 \hat{B}_2\big] \dket{O} ,
\end{equation}
and
\begin{equation}\label{S^3_4}
    \dket{O S^3}=\frac{1}{2}\big[ \hat{B}^\dagger_0 \hat{B}_3+\hat{B}_0 \hat{B}^\dagger_3-\imath  \hat{B}_1\hat{B}^\dagger_2+\imath  \hat{B}^\dagger_1 \hat{B}_2\big] \dket{O} .
\end{equation}

Combining \eqref{a=1}, \eqref{S^3_3} and \eqref{S^3_4}, we get
\begin{align}\label{app:E_bosonic}
    \hat{H}_+&=- 2J_N\big[\big(\hat{B}_0 \big)^2 \big(\hat{B}^\dagger_1\big)^2-\big(\hat{B}_2\big)^2\big(\hat{B}^\dagger_3\big)^2+\hat{B}^\dagger_0\hat{B}_0\hat{B}^\dagger_1\hat{B}_1\nonumber \\
    &\quad+\hat{B}^\dagger_2\hat{B}_2\hat{B}^\dagger_3\hat{B}_3\big]-2h \hat{B}^\dagger_0\hat{B}_3 +\text{h.c.}-2J_N N\, .
\end{align}

\section{Dimensionality reduction of the operator eigenspace}
\label{app:dimension_even_odd}

In this Appendix, we compute the dimensions of the two eigenspaces of the discrete symmetry in Eqs.~\eqref{discrete_symmetry}, which are left invariant by the super-Hamiltonian (and the Floquet super-operator). For a fixed number $N$ of super-bosons, we define the even and odd  subspaces $E_N$ and $O_N$ as the spans of the states  $\dket{\bm{N}}$ with $N_1+N_2$ even and odd, respectively. We show that
\begin{subequations}
\begin{align}
    \dim E_N&=(N+2)(N^2+4N+6)/12\,,\\
    \dim O_N&=N(N+2)(N+4)/12\, ,
\end{align}
\end{subequations}
 for even $N$, while  
\begin{equation}
    \dim E_N=\dim O_N={(N+3)(N+2)(N+1)} /{12}\, ,
\end{equation}
for odd $N$.

Assuming first that $N$ is even, let us calculate the dimension of $E_N$. If $\dket{\bm{N}}\in E_N$, then the sum $N_0+N_3$ is even, which implies that $N_0$ and $N_3$ are both even or both odd. Let us fix $N_1+N_2=\widetilde{N}$ which takes even values from $0$ to $N$. For each value of $\widetilde{N}$, there are $N-\widetilde{N}+1$ possible ways of splitting $N_0+N_3=N-\widetilde{N}$ into two non-negative integers, and $\widetilde{N}+1$ possible ways of splitting $N_1+N_2$ into two non-negative integers. Therefore, the dimension of $E_N$ is given by
\begin{align}
    \dim E_N&=\sum_{\substack{\widetilde{N}=0\\ \widetilde{N}\ \text{even}}}^{N} (\widetilde{N}+1)(N-\widetilde{N}+1)\nonumber \\
    &=\frac{(N+2)(N^2+4N+6)}{12}\, .
\end{align}
The dimension of the odd subspace $O_N$ is thus
\begin{equation}
    \dim O_N=\dim \mathrm{OTSS}-\dim E_N=\frac{N(N+2)(N+4)}{12}\, .
\end{equation}

For odd $N$, an even $N_1+N_2$ implies an odd $N_0+N_3$, i.e., $N_0$ and $N_3$ have opposite parities. The counting proceeds as above, except that the even values of $\widetilde{N}$ now range from $0$ to $N-1$:
\begin{align}
    \dim E_N=\sum_{\substack{\widetilde{N}=0\\ \widetilde{N}\ \text{even}}}^{N-1} (\widetilde{N}+1)(N-\widetilde{N}+1)&=\frac{1}{2}\dim \mathrm{OTSS}\nonumber \\
    &=\dim O_N\, .
\end{align}

\section{Numerical methodology for the short-time super-exponential growth}
\label{app:super_exp_growth}
 
The short-time super-exponential growth of the average Pauli weight for non-integrable (kicked) dynamics cannot be analytically predicted using the same semiclassical argument as in integrable dynamics~\cite{qi2023surprises}. To address this limitation, we propose a numerical extrapolation of the time-dependent average Pauli weight $w_O(t)$ for increasing system size $N$. In this Appendix, we provide a detailed description of our methodology.

We denote by $w_O(t; N)$ the explicit $N$-dependence of the average Pauli weight, and write $w_O(t;\infty)=\lim_{N\to \infty}w_O(t; N)$ for the semiclassical limit. To extract this value from finite-$N$ data, we fit the numerical results of $w_O(t; N)$ with the following asymptotic expansion,
\begin{equation}\label{app:expansion}
    w_O(t; N)=w_O(t; \infty)+\frac{a_1(t)}{N^{1/2}}+\frac{a_2(t)}{N}+\frac{a_3(t)}{N^{3/2}}+\mathcal{O}\left(N^{-2}\right),
\end{equation}
 motivated by semiclassical arguments, since the effective Planck constant of the problem is $\hbar_{\rm eff}=1/\sqrt{N}$. In the notation of Sec.~\ref{sec:average_support}, $a_1(t)=w_O'(t)$, $a_2(t)=w_O''(t)$, etc.

\begin{figure}[tb]
\centering
\includegraphics[scale=0.375]{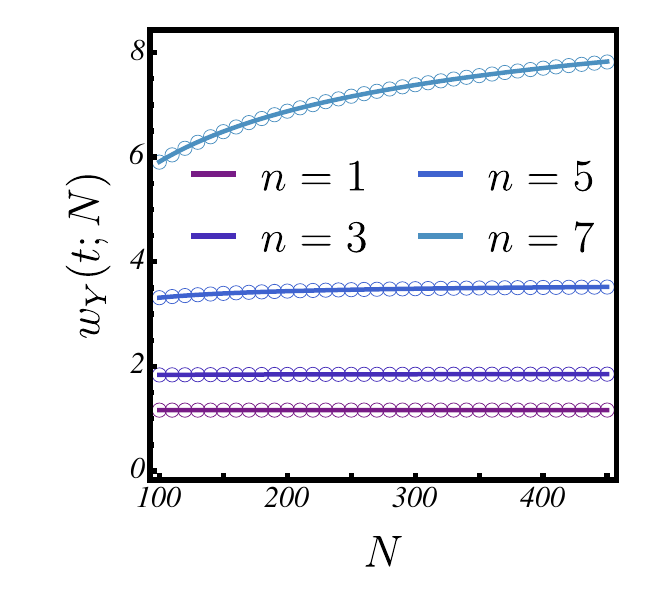}\quad
\includegraphics[scale=0.375]{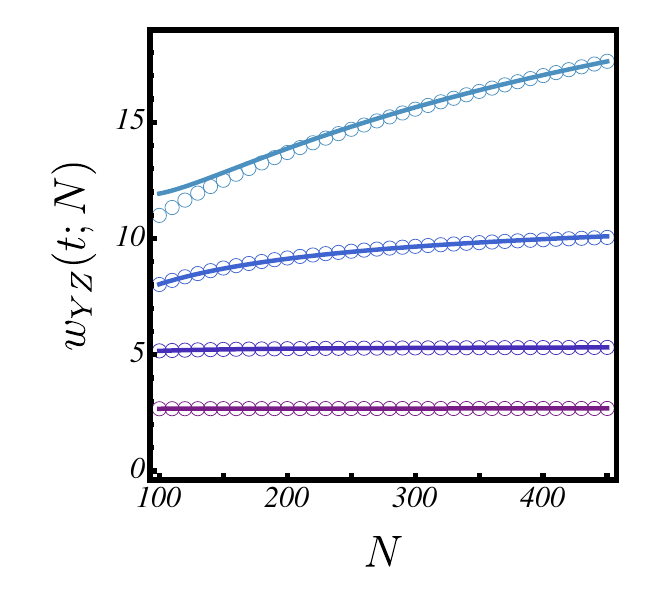}
\caption{Example fits for the $Y$ and $YZ$ operators used to produce the extrapolated values of $w_O(t)$ in Fig.~\ref{sec4:fig1} (both with parameters $h = 1.25$, $J = 0.67$ and $\tau=1/6$). The points are the numerically computed values of the average Pauli weight $w_O(t; N)$ as a function of the system size $N$ at various discrete times $n$. The solid lines are the fitting curves using the asymptotic expansion in Eq.~\eqref{app:expansion}. When the number of terms in the expansion is kept fixed, the quality of the fit eventually deteriorates with increasing $t$.}
\label{app:fit} 
\end{figure}

For each discrete time $t=n\tau$ ranging from $n=1$ to $n=10$, we have computed $w_O(t; N)$ for $N=10,20,\dots, 450$. The resulting data have been fitted using the above expansion up to the term proportional to $a_3$. Selected fitting results are shown in Fig.~\ref{app:fit}. For some initial operators $O$ and small values of $t$ (typically $n=1,2,3$),  two terms in the expansion are sufficient to achieve high-quality fits. In more demanding cases, such as $n=8,9$, inclusion of the fourth term is necessary.  From this fitting procedure, at least seven values of $w_O(t; \infty)$ could be reliably extracted,  with an associated error increasing with $t$, but remaining sufficiently small to allow fits in Fig.~\ref{sec4:fig1}. 

The convergence of $w_O(t; N)$ becomes significantly slower as the parameters $h\tau$ and $J\tau$ are increased. For $h\tau=1.25$, $J\tau=0.67$, for example,  semiclassical extrapolations can be reliably performed only for $n=1,2,3$ within the accessible system sizes. Thus, in our numerics, we have worked closer to the integrable regime, where convergence with $N$ is excellent at short times. Specifically, we considered fixed $h=1.25$ and $J=0.67$ with $\tau=1/2$, $1/4$, $1/6$, and $1/8$. In Fig.~\ref{sec4:fig1}, we chose $\tau=1/6$, which provides a favorable trade-off  between fast numerical convergence and sufficient distance from the integrable 
dynamics.

\section{Spin-resolved ergodic distribution}\label{app_q_distr}

Let $O \in \rm{OTSS}$ be a normalized permutation-invariant operator. Using the definition of the spin probability distribution $p_O(S)$ in Eq.~\eqref{distribution_S}, $O$ can be decomposed as 
\begin{equation}\label{app:decomposition_S}
    \dket{O}=\sum_{S=\left(N \,\text{mod}\,2 \right)/2}^{N/2}\sqrt{p_O(S)}\,\dket{O_S}\, ,
\end{equation}
where \begin{equation}
    \dket{O_S}=\frac{\sum_{M,M'} \dket{E^S_{M M'}} \dbraket{E^S_{M M'}}{O}}{\sqrt{p_O(S)}}\, ,
\end{equation} is the normalized projection of $O$ onto the spin-$S$ sector, with $p_O(S)=\sum_{M,M'}  |\dbraket{E^S_{M M'}}{O}|^2$ and $\dbraket{O_S}{O_{S'}}=\delta_{S S'}$. 

While the dynamics leaves the spin-sector probabilities $p_O(S)$ unchanged, it scrambles the direction of each $\dket{O_S}$ within its sector. We thus posit a refined ergodic distribution that keeps the probabilities $p_O(S)$ fixed and replaces each $\dket{O_S}$ by a random unit vector drawn uniformly on the unit sphere of the spin-$S$ sector, independently for each sector.

Let $\hat{\rho}_S^N=\mathbb{E}\left[\dket{O_S}\dbra{O_S}\right]$ be the average projection onto a random operator in the spin-$S$ sector. Since $\hat{\rho}_S^N$ is an average of unit-trace super-operators, it has unit trace. Within the super-operator formalism, it is convenient to think of $\dket{O_S}\dbra{O_S}$ as a pure super-state, and about $\hat{\rho}_S^N$ as a mixed super-state.  Since the uniform distribution on the sphere is invariant under every unitary transformation acting on the considered sector, $\hat{\rho}_S^N$ must commute with all of them, and hence it is proportional to the identity super-operator (Schur's lemma~\cite{Cornwell_GroupTheory}), i.e.,
\begin{equation}\label{app:def_rho_S^N}
    \hat{\rho}_S^N=\frac{1}{(2S+1)^2}\sum_{M,M'=-S}^S \dket{E_{M M'}^S}\dbra{E_{M M'}^S}\, .
\end{equation}

We now aim to compute the average Pauli-weight distribution over our ensemble. Inserting the decomposition~\eqref{app:decomposition_S} into Eq.~\eqref{sec3:support_prob_distri} gives a double sum over sectors, $\dmel{O}{\hat{\Pi}_w}{O}=\sum_{S,S'}\sqrt{p_O(S)}\sqrt{p_O(S')}\dmel{O_S}{\hat{\Pi}_w}{O_{S'}}$. Upon averaging, the cross terms with $S\neq S'$ vanish because the components of different sectors are independent and each has zero mean, i.e., $\mathbb{E}\left[ \dket{O_S}\right]=0$. Writing the remaining diagonal terms as $\dmel{O_S}{\hat\Pi_w}{O_S}=\Tr\big(\hat\Pi_w\dket{O_S}\dbra{O_S}\big)$, and using the linearity of the average, we obtain
\begin{align}\label{app:p_iso}
    p^{O,\rm max}(w)&\equiv\mathbb{E}\big[\dmel{O}{\hat\Pi_w}{O}\big]\nonumber\\
    &=\sum_{S=\left(N \,\text{mod}\,2 \right)/2}^{N/2} p_O(S)\,p^{S,\rm max}(w)\, ,
\end{align}
where $p^{S,\rm max}(w)\equiv \Tr\big(\hat\Pi_w\hat\rho_S^N\big)$. The distribution $p^{O,\rm max}(w)$ is a mixture of universal distributions $p^{S,\rm max}(w)$ associated with the various spin sectors, weighted by the operator's conserved spin distribution $p_O(S)$. As we discussed in Sec.~\ref{subsubsec_spin_distr}, for finite-weight operators $O$ these weights concentrate on the DHS sectors. In this Appendix, we will analytically derive an exact expression for $p^{S,\rm max}(w)$.

Let $\dket{\openone_k\otimes \bm{\alpha}}$ be a Pauli string that carries the identity on the first $k$ sites and arbitrary Pauli operators (identities included) on the remaining sites $k+1$ to $N$. Their mean total squared coefficient in a random spin-$S$ operator is obtained by summing over all $4^{N-k}$ Pauli strings $\bm{\alpha}$,
\begin{align}\label{app:g_k}
g_k(S)&=\mathbb E\big[\sum_{\bm{\alpha}}
\left|\dbraket{\openone_k\otimes \bm{\alpha}}{O_S}\right|^2\big]\nonumber\\
&=\dbra{\openone_k}\left(\sum_{\bm{\alpha}} \dmel{\bm{\alpha}}{\hat{\rho}_S^N}{\bm{\alpha}} \right)\dket{\openone_k}\nonumber\\
&=\dmel{\openone_k}{\Tr_{N-k}\hat{\rho}_S^N}{\openone_k}\, ,
\end{align}
where we have used the completeness of the Pauli basis on the remaining $N-k$ sites. The quantity $g_k(S)$ is the average probability that a Pauli string drawn from the random operator $\dket{O_S}$ carries the identity on all of the first $k$ sites, whatever it carries elsewhere: in other words, the probability that the support of the operator avoids a given set of $k$ sites. Since $\hat{\rho}_S^N$ is permutation-invariant by construction, any choice of $k$ sites gives the same $g_k(S)$. We will first detail the computation of $g_k(S)$; then, we will reduce the computation of the Pauli-weight distribution to knowledge of $g_k(S)$.

The reduced super-state $\Tr_{N-k}\hat\rho_S^N$ has two properties, which together determine its form. First, by global permutation invariance, the reduced super-state acting on $k$ fixed sites retains full permutation invariance among them, i.e., it is a super-operator acting on the $k$-site OTSS. Second, it is invariant under independent left and right  collective rotations, i.e., independent rotations of the $k$ row and column indices. Indeed, the  transformation $\hat{G}^{N}_{U,V}: A\mapsto U^{\otimes N}A\,(V^\dagger)^{\otimes N}$, with independent $U,V\in\mathrm{SU}(2)$, preserves the inner product in Eq.~\eqref{sec2:inner_product} and maps the spin-$S$ sector onto itself, since $U^{\otimes N}$ and $V^{\otimes N}$ rotate the kets and bras of the eigenoperators $\dket{E^S_{MM'}}$ within a fixed $S$ sector. As $\dket{O_S}$ is drawn uniformly on the unit sphere of the sector, $\hat{G}^{N}_{U,V}\dket{O_S}$ has the same distribution, so that $\hat{G}^{N}_{U,V}\,\hat\rho_S^N\,\hat{G}^{N\dagger}_{U,V}=\hat\rho_S^N$. Since $\hat{G}^{N}_{U,V}$ acts site by site, it factorizes into a part $\hat{G}^{k}_{U,V}$ acting on the first $k$ sites and a part $\hat{G}^{N-k}_{U,V}$ acting on the remaining $N-k$ sites, and the latter cancels in the partial trace. The reduced operator therefore commutes with the $k$-site transformations
\begin{equation}
\hat{G}^{k}_{U,V}: A\longmapsto U^{\otimes k}A\,(V^\dagger)^{\otimes k}\, .
\end{equation}
Note that this invariance is a property of the ensemble, not of the dynamics, and that the independence of $U$ and $V$ is essential for what follows.

The $k$-site $\mathrm{OTSS}$ decomposes into spin sectors $T$, with spin length $T=k/2,k/2-1,\dots,\left(k \,\text{mod}\,2 \right)/2$, and different sectors carry inequivalent representations. A super-operator on the $k$-site $\mathrm{OTSS}$ that commutes with all these transformations commutes with the left and right multiplication by $\bm{S}^2$, and hence commutes with the super-operator $\hat {\bm{S}}^2_+$ defined in Eq.~\eqref{action_super_operator_S^2}, with $\hat {\bm{S}}^2_+ \dket{E^T_{L L'}}=2T(T+1) \dket{E^T_{L L'}}$. Thus, $\Tr_{N-k}\hat\rho_S^N$ has no matrix elements connecting different $T$-sectors. Furthermore, by Schur's lemma~\cite{Cornwell_GroupTheory} applied separately to left and right rotations, it is proportional to the identity within each $T$-sector. Hence,
\begin{equation}\label{app:reduction}
\Tr_{N-k}\hat{\rho}_S^{N}=\sum_{T=\left(k \,\text{mod}\,2 \right)/2}^{k/2} a_k(T\mid S) \,  \hat{\rho}_T^{k}\,,
\end{equation}
where $\hat{\rho}_T^{k}$ is the normalized identity on the spin-$T$ sector of dimension $(2T+1)^2$, cf. Eq.~\eqref{app:def_rho_S^N}.
With reference to Eq.~\eqref{app:g_k}, since the computation of $\dmel{\openone_k}{\hat{\rho}_T^{k}}{\openone_k}$ is straightforward, the problem of computing $g_k(S)$ is reduced to extracting the coefficients $a_k(T\mid S)$ in the above decomposition.

Consider a matrix element of an operator on $k$ sites. Its row index labels the ket $(\mathrm L)$ and its column index labels the bra $(\mathrm R)$. Vectorizing
with respect to the inner product in Eq.~\eqref{sec2:inner_product} gives the mapping
\begin{equation}
|i\rangle\langle j|\quad\longmapsto\quad 2^{-k/2}|i\rangle_{\mathrm L}\otimes|\overline j\rangle_{\mathrm R}\, ,
\end{equation}
where the bar denotes complex conjugation in the computational basis. Applying this to Eq.~\eqref{eq_eigenbasis} on $k$ sites gives
\begin{equation}
\dket{E^T_{MM'}}
=\frac{1}{\sqrt{m_T^k}}
\sum_{\kappa=1}^{m_T^k}
\ket{T,\kappa;M}_{\mathrm L}
\otimes\ket{\overline{T,\kappa;M'}}_{\mathrm R}\,.
\end{equation}
Note that both factors have the same total spin $T$.

Let $P_T$ denote the projection onto total spin $T$ of the first $k$ spins, and $\hat{P}_T: A\mapsto P_T A$ the corresponding left-multiplication super-operator, which acts on the row factor only. Since every eigenoperator $\dket{E^{T'}_{MM'}}$ on $k$ sites has all its kets in spin $T'$, $\hat{P}_T \dket{E^{T'}_{MM'}}=\delta_{TT'}\,\dket{E^{T'}_{MM'}}$, and hence $\Tr\big(\hat{P}_T\,\hat\rho^{\,k}_{T'}\big)=\delta_{TT'}$. The coefficients in Eq.~\eqref{app:reduction} can therefore be extracted as
\begin{equation}
a_k(T\mid S)=\Tr_k\big(\hat{P}_T\,\Tr_{N-k}\hat\rho_S^N\big)=\Tr_N\big(\hat{P}_T\,\hat\rho_S^N\big)\, ,
\end{equation}
where in the last expression, $\hat{P}_T$ is trivially extended by the identity to the remaining sites. Since $\hat\rho_S^N$ is positive with unit trace, $a_k(T\mid S)$ can be interpreted as the probability that the first $k$ row spins have total spin $T$ in the $2N$-spin super-state $\hat\rho_S^N$. 

As $\hat{P}_T$ acts on the row factor only, the column factors of all $N$ sites can be traced out first, so that $a_k(T\mid S)=\Tr_{\mathrm L}\big[(P_T\otimes\openone_{N-k})\,\Tr_{\mathrm R}\hat\rho_S^N\big]$, where $\Tr_{\mathrm R}\hat\rho_S^N$ is an ordinary density matrix of $N$ spins-$1/2$ and the trace $\Tr_{\mathrm L}$ is now over their Hilbert space. Tracing out the column factor of $\dket{E^S_{MM'}}\dbra{E^S_{MM'}}$ on $N$ sites, the orthogonality $\braket{\overline{S,\kappa';M'}}{\overline{S,\kappa;M'}}=\delta_{\kappa\kappa'}$ forces the two copy labels to coincide, and the result no longer depends on $M'$. Summing over $M$ and $M'$ as in Eq.~\eqref{app:def_rho_S^N} then gives
\begin{align}
    \Tr_{\mathrm R}\hat{\rho}_S^N
    &=\frac{1}{(2S+1)^2\,m_S^N}\sum_{M,M'=-S}^{S}\sum_{\kappa=1}^{m_S^N}\ket{S,\kappa;M}\bra{S,\kappa;M}\nonumber\\
    &=\frac{1}{(2S+1)\,m_S^N}\sum_{M=-S}^{S}\sum_{\kappa=1}^{m_S^N}\ket{S,\kappa;M}\bra{S,\kappa;M} .
\end{align}
Thus all copies of spin $S$ are equally likely. 

Let $\mathcal{H}_{T|S}$ denote the subspace of $N$-spin states with total spin $S$ in which the first $k$ spins have total spin $T$. Then, $a_k(T\mid S)=\dim\mathcal{H}_{T|S}/((2S+1)m_S^N)$. The first $k$ spins contain $m_T^k$ copies of spin $T$, and the last $N-k$ spins contain $m_J^{N-k}$ copies of spin $J$. By the Clebsch--Gordan rule \cite{Cornwell_GroupTheory}, coupling one spin-$T$ copy with one spin-$J$ copy gives exactly one spin-$S$ copy, of dimension $2S+1$, whenever $|T-J|\le S\le T+J$. Hence $\dim\mathcal{H}_{T|S}=(2S+1)\,m_T^k\sum_J m_J^{N-k}$, with the sum restricted to such $J$, and
\begin{align}\label{eq:multiplicity}
&a_k(T\mid S)\nonumber \\
&=\frac{m_T^k}{m_S^N}\sum_{J=|S-T|}^{S+T}m_J^{N-k}\nonumber\\
&=\frac{m_T^k}{m_S^N}\left[\binom{N-k}{\frac{N-k}{2}-|S-T|}-\binom{N-k}{\frac{N-k}{2}-S-T-1}\right],
\end{align}
where the sum over $J$ telescopes due to the structure of $m_J^{n}$ [see Eq.~\eqref{eq:towerdegeneracy}], and binomial coefficients with a lower index outside $0,\dots,n$ vanish.

Finally, by Eq.~\eqref{eq_eigenbasis}, the overlap with the identity on $k$ sites is 
\begin{equation}
    \dbraket{\openone_k}{E_{M M'}^T}=\delta_{M M'}\sqrt{\frac{m_T^k}{2^k}}\, .
\end{equation}
Inserting Eq.~\eqref{app:reduction} into Eq.~\eqref{app:g_k} and using Eq.~\eqref{eq:multiplicity} then yields
\begin{align}\label{eq:identity}
g_k(S)&=\sum_{T=\left(k \,\text{mod}\,2 \right)/2}^{k/2} a_k(T\mid S)\frac{m_T^k}{2^k(2T+1)}\nonumber\\
 &=\frac{1}{2^k m_S^N}\sum_{T=\left(k \,\text{mod}\,2 \right)/2}^{k/2}\frac{(m_T^k)^2}{2T+1}\nonumber\\
 &\quad \times\left[\binom{N-k}{\frac{N-k}{2}-|S-T|}-\binom{N-k}{\frac{N-k}{2}-S-T-1}\right] .
\end{align}

It remains to relate $g_k(S)$ to $p^{S,\rm max}(w)$. Writing the projection onto Pauli weight $w$ as the sum over the individual Pauli strings $P$ with exactly $w$ non-identity sites, $\hat\Pi_w=\sum_{|P|=w}\dket{P}\dbra{P}$, we have
\begin{equation}
p^{S,\rm max}(w)=\mathbb{E}\big[\sum_{|P|=w}\big|\dbraket{P}{O_S}\big|^2\big].
\end{equation}
Each string of weight $w$ carries the identity on exactly $N-w$ sites. For a set $A$ of $N-w$ sites, let $h(A)$ be the mean total squared coefficient on the strings whose identity sites are exactly $A$, and $G(A)$ the same quantity for the strings whose identity sites include $A$, so that $G(A)=g_{|A|}(S)$ by permutation symmetry. Since every string counted in $G(A)$ has its identity sites on exactly one set $B\supseteq A$, $G(A)=\sum_{B\supseteq A}h(B)$, which is inverted by inclusion--exclusion (see for example Ref.~\cite{Stanley_EC1}),
\begin{align}
h(A)&=\sum_{B\supseteq A}(-1)^{|B|-|A|}\,G(B)\nonumber \\
&=\sum_{j=0}^{w}(-1)^j\binom{w}{j}\,g_{N-w+j}(S)\, ,
\end{align}
where $j=|B|-|A|$ counts the additional identity sites, chosen in $\binom{w}{j}$ ways among the $w$ sites outside $A$. Summing over the $\binom{N}{w}$ equivalent choices of $A$ with $|A|=N-w$ gives
\begin{equation}\label{eq:pSmax}
p^{S,\rm max}(w)=\binom{N}{w}\sum_{j=0}^{w}(-1)^j\binom{w}{j}\,g_{N-w+j}(S)\, ,
\end{equation}
and, by Eq.~\eqref{app:p_iso},
\begin{align}\label{eq:distribution}
&p^{O,\rm max}(w)\nonumber\\
&=\binom{N}{w}\sum_{S=\left(N \,\text{mod}\,2 \right)/2}^{N/2} p_O(S)\sum_{j=0}^{w}(-1)^j\binom{w}{j}\,g_{N-w+j}(S)\, .
\end{align}

\section{Long-time-averaged full counting statistics of the order parameter}
\label{app:X_data}

\begin{figure}
    \centering
    \includegraphics[scale=0.375]{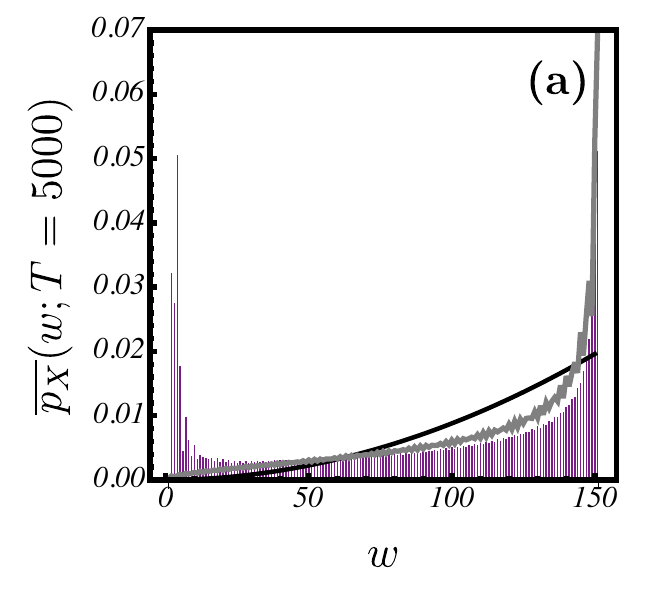}\quad
\includegraphics[scale=0.375]{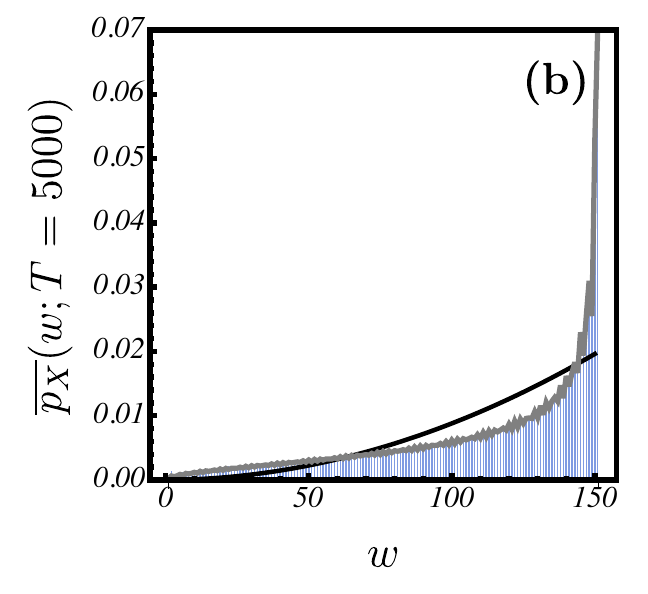}
    \caption{Long- (but finite-)time-averaged Pauli-weight full counting statistics across the integrability-chaos crossover for the initial operator $X$, associated with the order parameter for the spontaneous breaking of the Ising $\mathbb{Z}_2$ symmetry, and $N=150$. Panel (a): Hamiltonian dynamics with $h=1.25$, $J=0.67$. Panel (b): Floquet dynamics with $h\tau=0.7$, $J\tau=1.1$. Parameters are the same as in Fig.~\ref{sec4:fig3_nonint}.  Here the time average is taken over the long but finite time $T=5000$.}
    \label{fig:X_data}
\end{figure}

As we mentioned in footnote~\ref{footnote:degeneracy}, spontaneous symmetry breaking creates exponentially small energy gaps in sufficiently large spin sectors, and, hence, an exponentially long persistence of additional effective conservation laws. We illustrate this in Fig.~\ref{fig:X_data}, where we report the Pauli-weight full counting statistics averaged over a long but finite time (much smaller than the inverse quasi-degenerate gaps) for the order parameter $O=X$. Even though this operator has strictly zero projection onto the kernel, its exponentially long-lived finite-weight component yields a non-universal peak at and near integrability. 

\bibliography{refs_paper.bib}

\end{document}